%% file: main.tex
\documentclass[sigconf]{acmart}
\usepackage{popets}

\setcopyright{popets}
\copyrightyear{YYYY}

\acmYear{YYYY}
\acmVolume{YYYY}
\acmNumber{X}
\acmDOI{XXXXXXX.XXXXXXX}
\acmISBN{}
\acmConference{Proceedings on Privacy Enhancing Technologies}
\usepackage[T1]{fontenc}
\usepackage{cmap}
\usepackage{amsmath}
\usepackage{afterpage}
\graphicspath{{images/}}
\usepackage{mathtools}

\usepackage{amssymb}
\usepackage{amsthm}
\usepackage{algorithm}
\usepackage{algpseudocode}

\newtheorem{lemma}{Lemma}
\newtheorem{theorem}{Theorem}

\theoremstyle{remark}
\newtheorem{remark}{Remark}

\title[Private in Isolation, Revealing in Sequence]{Private in Isolation, Revealing in Sequence: Privacy Games for Multi-Turn LLM Prompts}

\author{Ahmad Mohammadi}
\affiliation{%
  \institution{Trustworthy Human Language Technologies}
  \institution{Research Center for Trustworthy AI}
  \institution{Faculty of Computer Science, Ruhr University Bochum}
  \city{}
  \state{}
  \country{Germany}
}
\email{ahmad.mohammadi@ruhr-uni-bochum.de}

\author{Ivan Habernal}
\affiliation{%
  \institution{Trustworthy Human Language Technologies}
  \institution{Research Center for Trustworthy AI}
  \institution{Faculty of Computer Science, Ruhr University Bochum}
  \city{}
  \state{}
  \country{Germany}
}
\email{ivan.habernal@ruhr-uni-bochum.de}

\begin{document}

\begin{abstract}
People interact with large language models (LLMs) across many turns about
sensitive topics such as medical conditions, legal disputes, and workplace
problems. Each prompt can look harmless on its own, but the prompts together
often reveal a fixed secret. Existing defenses, from sensitive-word removal
to formal single-turn privacy mechanisms, treat each prompt in isolation and
do not bound this sequence-level leakage. We ask how much a mechanism can
limit what a whole session reveals, and whether a mechanism that runs one
turn at a time can get close to that limit.

We formalize this setting as \emph{fixed-secret sequential obfuscation}. At
each turn a mechanism releases a prompt drawn from a public candidate set.
An adversary who knows the mechanism watches the whole sequence and
updates its guess about the secret. The goal is to bound the privacy leakage
of the whole session, not of any single prompt. We propose two mechanisms: a
globally optimal mechanism whose complexity grows exponentially with the
number of turns, and a sequential mechanism that optimizes one turn at
a time. It stays practically deployable but is only locally optimal.
We prove that its per-turn constraints still imply a lower bound
on the adversary's final error over the whole session.

We test our methods on biomedical and legal question-answering tasks.
The guarantee covers the mechanism's \emph{selection} among public
candidate prompts. The sequential mechanism keeps the Bayes-optimal
adversary close to the prior floor, improves the privacy-utility
tradeoff over simple rewrites and single-constraint mechanisms, and
stays within a few percent of the globally optimal mechanism's utility cost.
\end{abstract}


\maketitle

\section{Introduction}
\label{sec:intro}

Users increasingly send LLMs many prompts about medical,
legal, financial, workplace, and administrative problems.
Recent user studies show that they routinely disclose
sensitive personal information in these
conversations~\cite{zufferey2025aidevil,malki2025hoovered}.
Each individual prompt may appear harmless, but the full
sequence of prompts can reveal a secret such as a diagnosis, legal dispute, employer type,
immigration concern, or workplace conflict. From an adversary's perspective, modern LLMs can infer sensitive
attributes from free-form text~\cite{staab2024beyond,staab2025anonymizers}. Existing
prompt-rewriting and redaction
methods~\cite{roychowdhury2025preempt,zeng2025privacyrestore,lin2025emojiprompt}
are largely one-shot and heuristic, with no guarantee
against an adversary observing the full sequence of prompts.
In this paper, we address this problem and propose mechanisms
that bound what the whole session reveals.

\paragraph{Motivating Scenario.}
Consider a user whose secret $S$ is one of five categories:
\emph{HIV/STI}, \emph{pregnancy}, \emph{oncology},
\emph{employment termination}, or \emph{legal dispute}.
Over a single LLM session the user sends five prompts: ``insurance
options,'' ``time-off and leave policies,'' ``treatment follow-ups,''
``dietary or lifestyle restrictions,'' and ``how to phrase a difficult
conversation with family or colleagues.'' No single prompt reveals $S$: from each individual prompt one
could infer several of the five categories. A mechanism-aware
adversary observes the full sequence and updates its belief after every
prompt. After five turns, the posterior on the true category (here, \emph{oncology}) rises well above the prior. The leakage is \emph{cumulative}.

This cumulative leakage points to a basic gap: making each release
private does not make the whole sequence private. For example, if turn 1
leaks the first bit of a two-bit secret and turn 2 the second, each
prompt alone leaves the adversary guessing, yet together they reveal it
exactly. A defense with formal guarantees must therefore reason about
all released prompts together, not one at a time.
Section~\ref{sec:cdist} formalizes this.

Existing work (Section~\ref{sec:related}) covers parts of this problem
but not their combination: none of it bounds what a mechanism-aware
adversary infers about a \emph{fixed} secret across several prompts
(Table~\ref{tab:related}, Appendix~\ref{app:related}). We therefore ask three questions. How much
can a mechanism limit what a whole session reveals? Can a mechanism
that runs one turn at a time get close to that limit? Can we bound
the final leakage using simple per-turn budgets?

We model this sequence-level leakage as an instance of \emph{fixed-secret sequential
obfuscation}: a trusted local mechanism replaces each
private prompt, before release, with a less revealing prompt
chosen at random from a public candidate set. The user has a fixed
secret $S$. The mechanism releases a sequence of prompts
$O_1, \ldots, O_T$, and a strategic adversary updates its
posterior belief over $S$ after each release. The user
publicly commits to the mechanism. The adversary knows the
mechanism and the prior (it is \emph{mechanism-aware}), and at
the end makes its best guess of the secret. This
places the problem in the
Stackelberg~\cite{conitzer2006computing} privacy-game
framework of Shokri~\cite{shokri2015privacy}, extended from
one-shot release to a sequence.

\paragraph{Relevance to Real-World Privacy.}
Our defense protects a concrete
form of leakage: what a whole session of prompts reveals about a
user's secret, such as a diagnosis or a legal dispute.
It runs locally on the user's side, changes only the prompts the
user sends, and needs no cooperation from the LLM provider.

\paragraph{Contributions.}
The one-shot privacy game that selects a release under DP and a distortion
floor is known~\cite{shokri2015privacy}. Our contributions are the
multi-turn parts.
\begin{enumerate}
\item \textbf{The full-horizon LP.}
We propose a mechanism given by a single linear program (LP) over all
$T$ releases jointly, the \emph{full-horizon LP}. This mechanism is
exact, meaning that no mechanism with the same privacy guarantees
achieves better utility. But it grows exponentially with the number of
turns, so we use it only as a benchmark
(Section~\ref{sec:mech:fullhorizon}).

\item \textbf{The sequential LP.} For practical use we derive the
\emph{sequential LP}, which runs one turn at a time. After each release
it updates the posterior and solves a small LP for the next prompt
under two per-turn constraints: differential privacy and a distortion
floor (a minimum on the adversary's expected error). It is polynomial
per turn and deployable, but only locally
optimal (Section~\ref{sec:mech:sequential}).

\item \textbf{A guarantee that bounds leakage across the whole session.}
DP budgets compose by the standard composition
theorem~\cite{DBLP:conf/sigmod/McSherry09,dwork2014algorithmic}, but
per-turn floors on the adversary's error do not.
We prove that the per-turn privacy budgets imply a lower bound on the
adversary's final error. The user can set a privacy target in
advance and be sure it holds for sessions that run to the end. A weaker
floor holds for every session (Section~\ref{sec:cdist}).

\item \textbf{A working LLM system, evaluated on biomedical and legal tasks.}
We implement both mechanisms on biomedical (MedQA~\cite{jin2021disease}) and legal (CaseHOLD~\cite{zheng2021casehold}) questions, with public candidate prompt sets, answer-quality scoring, and mechanism-aware adversaries. Our guarantee is about which prompt the mechanism sends. The public candidates contain nothing private, so the released text can reveal the secret only through that choice, and the guarantee covers the text too. The sequential LP keeps the Bayes-optimal adversary near the prior floor on both domains and beats methods that use only one of the two constraints. Its utility cost stays within a few percent of the full-horizon LP's on small instances (Section~\ref{sec:eval}).
\end{enumerate}

\section{Related Work}
\label{sec:related}

\paragraph{Privacy Games and Metric Obfuscation.}
User-side obfuscation has long been studied as a
privacy-utility optimization problem.
Geo-indistinguishability extends differential privacy to metric
spaces~\cite{andres2013geo,chatzikokolakis2013broadening}, with optimal
release mechanisms computed by linear
programming~\cite{bordenabe2014optimal}.
Shokri~\cite{shokri2015privacy} introduces privacy games for
optimal user-centric data obfuscation. The mechanism is
optimized against a strategic adversary under joint
differential and distortion privacy (a floor on the adversary's
expected estimation error). Closer to our sequential setting, Shokri et
al.~\cite{shokri2017privacygames} extend the privacy-game formulation to
optimal mechanisms along location traces, Chatzikokolakis et
al.~\cite{DBLP:conf/pet/ChatzikokolakisPS14} spend a DP budget along
such traces, and Moraffah and
Sankar~\cite{moraffah2016twoagent} study two-agent information-theoretic
privacy across repeated rounds. Sequential query obfuscation for web
search hides a user's persistent interests across many
queries~\cite{DBLP:conf/pet/PeddintiS10,DBLP:conf/sp/BalsaTD12,DBLP:journals/tit/Rebollo-MonederoF10}. Gervais
et al.~\cite{DBLP:conf/ccs/GervaisSSCL14} show that an adversary who
sees the whole query stream can separate dummy queries from real ones.
Our mechanism adds no dummies. It replaces each private prompt by one
public candidate. None of
these works optimizes over candidate prompts or gives a sequence-level Bayes-error guarantee. We build on these ideas but
study a different regime: a fixed secret persists across multiple releases, the adversary updates a posterior
from the released prompts, and privacy must be guaranteed at the
sequence level. This motivates both the full-horizon LP and a
sequence-level guarantee on the final Bayes error.

\paragraph{Prompt Sanitization and Local/External LLM
Privacy.} Recent work has begun to address privacy risks in
prompts sent to external LLM services.
Pr$\varepsilon\varepsilon$mpt~\cite{roychowdhury2025preempt}
sanitizes sensitive prompt tokens with format-preserving
encryption and metric-DP noise,
PrivacyRestore~\cite{zeng2025privacyrestore} removes and
later restores private spans around a remote LLM
call, and EmojiPrompt~\cite{lin2025emojiprompt} encodes
sensitive spans as emoji.
SentDP~\cite{meehan2022sentence} gives sentence-level
local DP for document embeddings via a candidate-based
swap. These systems motivate our local/external threat model, but they
protect explicit spans or entities one prompt at a time. Nearest to our setting,
DP$^3$~\cite{zheng2026dp3} extends token-level local DP to multi-turn LLM
inference. Each distinct token is perturbed once and reused across turns,
so the cumulative budget grows with distinct tokens rather than turns.
This bounds token indistinguishability, but not what a mechanism-aware
adversary infers about a fixed secret across the session. That is what
our sequence-level guarantee gives. On the application
side, Ngong et al.~\cite{ngong2025contextual} study contextual
privacy in interactions with conversational agents and propose a local
framework that finds and rewrites out-of-context information in
individual prompts. Their focus is contextual relevance, not a
mechanism-aware adversary or a sequence-level guarantee. Yao et
al.~\cite{gtka2026} study the same local/external split
game-theoretically for single-query knowledge acquisition.
We connect these lines: a
game-theoretic selection mechanism over public candidates, with a
sequence-level bound on the adversary's final Bayes error.

\paragraph{Data Minimization and LLM Leakage Auditing.}
Other LLM privacy work studies how much a prompt
must reveal and how LLMs leak private information.
Zhou et al.~\cite{zhou2025dataminimization} make data
minimization concrete for LLM prompting: they search for a
least-revealing one-shot rewrite that preserves
utility. ProPILE~\cite{kim2023propile} probes LLM services
for personal-information leakage. Our setting is
complementary: minimization asks how much one prompt can be
stripped, whereas we ask how privacy degrades when many
individually protected prompts are released about the same
fixed secret. We also give a guaranteed lower bound on the final Bayes
error under a mechanism-aware adversary.

\paragraph{Composition and Information-Theoretic Privacy.}
A natural question is whether standard composition already gives our
sequence-level guarantee. It does not. DP composes additively through likelihood ratio
arguments~\cite{dwork2014algorithmic}, and
Pufferfish~\cite{kifer2014pufferfish} generalizes DP to arbitrary
secret pairs and priors. Both bound indistinguishability, not the
adversary's final error: they cap how much each release can shift the
adversary's beliefs, not how often its final guess is right. Bounds on the adversary's Bayes vulnerability
after one $\varepsilon$-DP release are
known~\cite{DBLP:conf/icalp/AlvimACP11,DBLP:conf/csfw/BartheK11}.
Composed over $T$ releases, they give the pure-DP part of our bound. Distortion privacy
bounds the adversary's error directly, but only for a single release:
it is a posterior Bayes-risk guarantee and does not compose additively. We close this gap with a guarantee that tracks the adversary's
confidence turn by turn and bounds the final Bayes error from the
per-turn budgets (Section~\ref{sec:cdist}).

\begin{figure*}[t]
\centering
\includegraphics[trim=60 55 80 50, clip, width=0.68\textwidth]{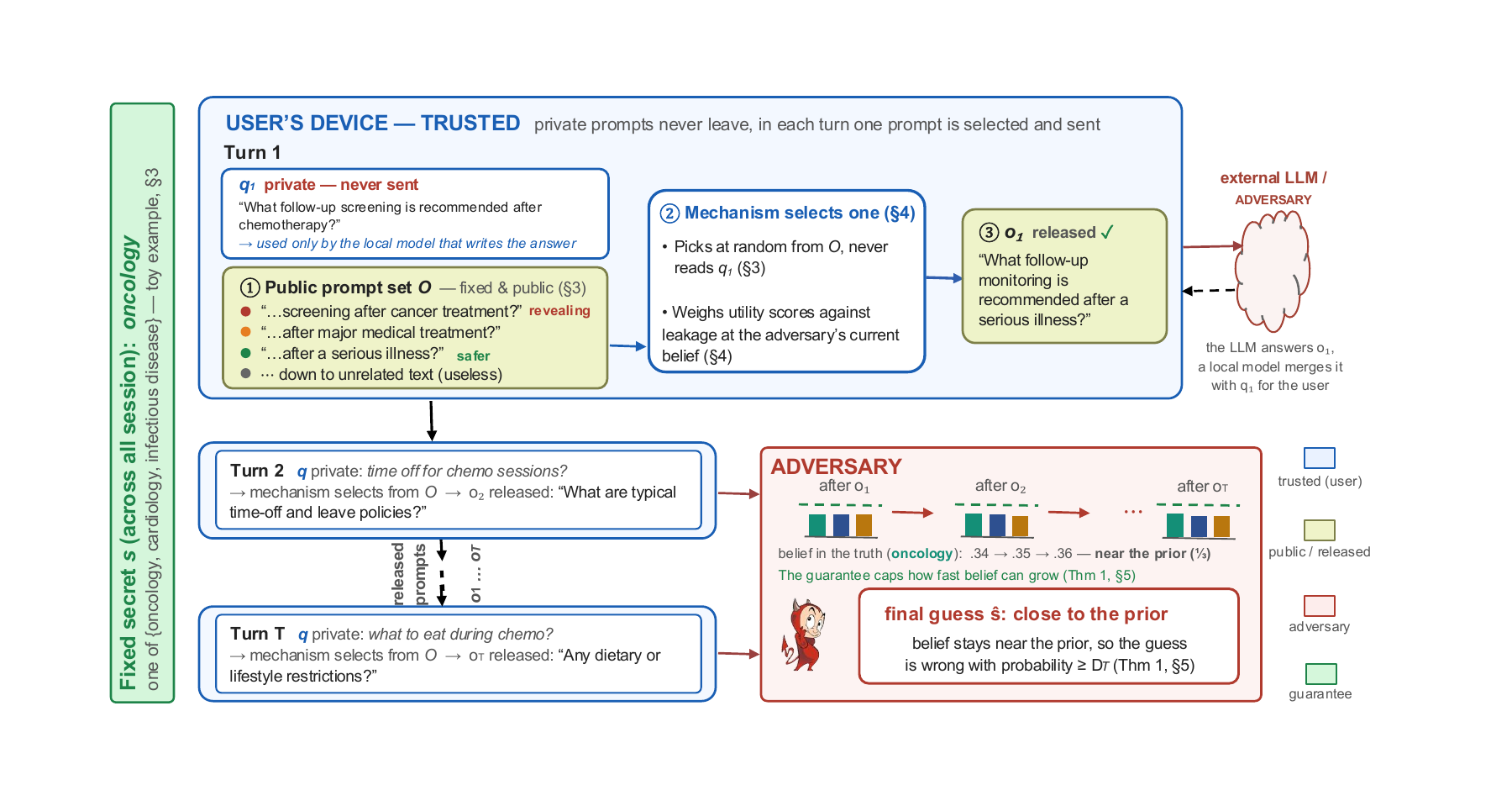}
\caption{Fixed-secret sequential prompt obfuscation on the toy example
of Section~\ref{sec:toy-example}. The secret (\emph{oncology}) stays
fixed. The private prompt $q_t$ never leaves the device and is not read
by the mechanism, which selects $o_t$ from the public set $\mathcal{O}$.
A local model combines the LLM's answer with $q_t$. The adversary sees
only $o_1, \ldots, o_T$, and Theorem~\ref{thm:capped-posterior-growth}
caps how fast its belief can grow, so its final guess is wrong with at
least the probability chosen by the user.}
\label{fig:problem-setting}
\Description{A flowchart. A vertical green banner on the left holds the fixed secret, oncology, one of three categories. A color legend on the right marks trusted, public or released, adversary, and guarantee. Top: a large blue region labeled user's device, trusted, with the note that private prompts never leave and each turn one prompt is selected and sent. Inside, turn 1 is shown in detail: a gray public prompt set with candidates ranging from a revealing cancer-treatment question, to a safer serious-illness question, down to unrelated useless text. The private chemotherapy question is marked private and never sent, and the mechanism does not read it. It is used only by a local model that merges the LLM's answer with it. A white mechanism box randomly selects one candidate from the public set, weighing utility scores against leakage at the adversary's current belief. The released prompt goes to an external LLM cloud that answers it. Two smaller boxes below repeat the same flow for turn 2 and turn T with their own private prompts and released prompts. Bottom right: a red adversary region shows small bar charts of the adversary's belief after each released prompt. The belief in the true category moves from 0.34 to 0.36 and stays near the prior, one third. A final box states the final guess is close to the prior: the belief stays near the prior, so the guess is wrong with at least the probability the user chose in advance.}
\end{figure*}

\section{Problem Setting and Threat Model}
\label{sec:problem}

Our setting is multi-turn LLM prompt obfuscation. A user sends several
obfuscated prompts about a medical, legal, workplace, or financial issue.
An adversary who sees the released prompts tries to infer the
secret behind them. The secret stays fixed across turns, but the
adversary's belief (its posterior) updates after each prompt. More generally, this is
\emph{fixed-secret sequential obfuscation}: a user makes a sequence
of releases about one secret.
\label{sec:problem:motivating}

This setting has a trusted local mechanism and an untrusted
external observer. At each turn the user holds a private prompt
$q_t$, and the mechanism releases a single prompt $o_t$ from a
fixed, secret-independent output space $\mathcal{O}$: the public set
of possible released prompts, ranging from prompts that state the
user's request almost word for word to text unrelated to it. The mechanism is a
randomized \emph{selection} over $\mathcal{O}$. The selection depends on the user's category $s$, the released history,
the candidate set and the cost table, not on the particular prompt
$q_t$. It picks a release that is useful for category-$s$ users in
general. In a deployment the cost table uses public data only. Our
oracle experiments build it from the correct answers of dataset
questions, one per category and including the user's own. They give
an upper bound on utility
(Section~\ref{sec:expsetup}). The private prompt stays on the user's side, and a local model uses it
to turn the external LLM's answer into the response the user sees. The external LLM, application provider,
logging service, or any other observer sees only the released prompts
$O_{1:T}$, never the private prompts.

By \emph{prompt obfuscation} we mean any such randomized release over
$\mathcal{O}$: the released prompt should preserve enough task
information for the LLM to answer well, while reducing evidence about
the fixed secret $S$. The mechanism must satisfy two constraints, both introduced
in Section~\ref{sec:problem:threat}: differential privacy, which keeps
the release distributions of different secrets close, and a distortion
floor, which keeps the adversary's expected error above a chosen
minimum. Redaction~\cite{roychowdhury2025preempt,zeng2025privacyrestore},
paraphrasing~\cite{ngong2025contextual}, and generalized
rewrites are ways to build the elements of $\mathcal{O}$. The
guarantee comes from the selection distribution, not from how the
candidates were written.

\paragraph{Running Toy Example.}
\label{sec:toy-example}
Before the formal model, here is a small example to fix intuition.
Suppose the user's secret is one of \emph{oncology}, \emph{cardiology},
or \emph{infectious disease}, and the true one is oncology. At the first
turn the user wants an answer to a real oncology question, taken from
the MedQA-USMLE dataset we use in Section~\ref{sec:eval:real}:
\emph{``What follow-up screening is recommended after chemotherapy?''}
The mechanism does not send this question. Instead it selects the
released prompt from the public set $\mathcal{O}$ of possible prompts,
which ranges from prompts close to the question to prompts unrelated to
it. Here the useful candidates run from \emph{``\ldots after cancer
treatment?''} through \emph{``\ldots after major medical treatment?''}
to \emph{``\ldots monitoring after a serious illness?''}, all the way
down to prompts with nothing to do with the question, such
as ``\emph{Lorem ipsum dolor sit amet}.'' These trade privacy against
utility. The cancer-treatment version keeps most of the medical
intent but still points at oncology. The serious-illness version hides
the category but loses detail the LLM needs to answer well. An unrelated
prompt hides everything but is useless. The mechanism releases one
prompt, and the adversary sees only that, never the original question.

Figure~\ref{fig:problem-setting} walks through this setting on the toy
example above: the private prompt never
leaves the device, the mechanism selects one prompt from the public
set, the external LLM answers it, and the adversary's belief about the
secret stays near the prior.

\subsection{Sequential Obfuscation Model}
\label{sec:problem:model}

The secret $S$ is a random variable taking values
in a finite set of $K$ categories,
\[
\mathcal{S} = \{s_1, \ldots, s_K\},
\]
and is fixed throughout the session. The session runs for a
fixed number of turns $T$, which we call the \emph{horizon}. At turn
$t \in \{1, \ldots, T\}$ the release $O_t \in \mathcal{O}$ is drawn
from the fixed, secret-independent output
space by a mechanism
\[
p_t\!\left(o_t \mid s,\, o_{<t}\right),
\]
where $o_{<t} = (o_1, \ldots, o_{t-1})$ is the history of past
releases. Throughout, capital letters ($S$, $O_t$) denote random
variables and lowercase letters ($s$, $o_t$) the values they take.
Calligraphic letters ($\mathcal{S}$, $\mathcal{O}$) are the sets of
possible values. So $O_t$ is the turn-$t$ release before it is drawn,
and $o_t$ is a released prompt the adversary actually sees.
The mechanism $p_t$ is general. In the LLM system
(Section~\ref{sec:eval}), $O_t$ is
the released prompt, and $\mathcal{O}$ is the public output space of
Section~\ref{sec:problem:motivating}, shared across all secrets.

\paragraph{What the Guarantee Covers.}
The release $o_t$ is not a rewrite of $q_t$. The adversary sees only the
sampled release. The
guarantee is on the mechanism's \emph{selection}: how it
chooses among the elements of $\mathcal{O}$ as a function of $S$,
given the history $o_{<t}$. The privacy constraints compare the mechanism's release
distributions across secrets. The comparison is meaningful because
the mechanism draws from the same public set $\mathcal{O}$ under
every secret.

\paragraph{Per-Turn Candidate Sets.}
The full public space $\mathcal{O}$ of all possible released prompts
is large, so a deployed system
works with a finite per-turn candidate set, a subset of
$\mathcal{O}$. This does not change the setting: $\mathcal{O}$ itself
stays fixed. Only the working subset varies from turn to turn. In our
experiments these subsets are assembled from a fixed,
secret-independent public pool built offline
(Section~\ref{sec:expsetup}). Restricting the choice to a subset only
limits the mechanism's options. The selection guarantee holds on
whatever finite candidate set is used, and $p_t(o_t \mid s, o_{<t})$
denotes the selection distribution over that set at turn $t$.
If no candidate represents the user's request well, privacy still
holds and only utility suffers (Section~\ref{sec:discussion}).

The joint probability of a full prompt
sequence $o_{1:T}$ given the secret is the product of per-turn
conditionals:
\[
p\!\left(o_{1:T} \mid s\right) = \prod_{t=1}^T
p_t\!\left(o_t \mid s,\, o_{<t}\right).
\]

The adversary's prior over $S$ at the start of turn $t$ is
$\pi_t(s \mid o_{<t})$. After seeing $o_t$, the prior is
updated by Bayes' rule:
\begin{equation}
\label{eq:bayes-update}
\pi_{t+1}\!\left(s \mid o_{1:t}\right)
\;=\;
\frac{\pi_t\!\left(s \mid o_{<t}\right)\,
p_t\!\left(o_t \mid s, o_{<t}\right)}
{\sum_{s'} \pi_t\!\left(s' \mid o_{<t}\right)\,
p_t\!\left(o_t \mid s', o_{<t}\right)}.
\end{equation}

The user pays a per-turn cost $c(o_t, s) \in \mathbb{R}_{\geq 0}$ for
releasing $o_t$ when the true category is $s$. The cumulative utility cost
over the full session is
\begin{equation}
\label{eq:ct}
C_T = \mathbb{E}_{S \sim \pi_1,\ O_{1:T}}\!\left[\,\sum_{t=1}^T c(O_t, S)\,\right],
\end{equation}
where the expectation is over the secret $S \sim \pi_1$ and the released
sequence $O_{1:T}$, with each release $O_t$ drawn from the mechanism
$p_t(\cdot \mid S, O_{<t})$. So $C_T$ charges each session the cost at
its own secret and averages over sessions. The cost is defined for every
secret, not only the true one: $c(o_t, s)$ says how costly releasing
$o_t$ would be if the secret were $s$. The mechanism needs this whole
matrix, because its privacy constraints compare its behavior across
secrets (Section~\ref{sec:mechanisms}). In the LLM system, $c(o_t, s)$
is the answer-quality loss from sending $o_t$ instead of the original
question of a category-$s$ user (Section~\ref{sec:expsetup},
Appendix~\ref{sec:appendix-exp:candidates}).

\paragraph{Definitions.}
A \emph{valid distortion} is any function $d(\hat s, s) \ge 0$ with
$d(s, s) = 0$. We use two. The $0/1$ distortion
$d(\hat s, s) = \mathbb{1}[\hat s \ne s]$ has expected value equal to the
adversary's error rate. The \emph{semantic distance} between categories is an
embedding distance scaled to $d_{\max} = 1$ (Section~\ref{sec:eval:real}). A \emph{per-turn floor}
$d_m^{(t)}$ is a lower bound on the adversary's expected distortion after
turn $t$, enforced at every history the session reaches
(Section~\ref{sec:mech:perturn}). A \emph{sequence floor} $d_m^{(T)}$ is
one bound on the whole session, used by the full-horizon LP
(Section~\ref{sec:mech:fullhorizon}). The \emph{final target} $\delta$ is
the lower bound on the final error that the user asks for and that the
guarantee of Section~\ref{sec:cdist} certifies. A floor is
\emph{feasible} at a history if at least one selection table meets it
there. When none does, the session stops (Section~\ref{sec:mech:sequential}).
Table~\ref{tab:notation} lists the notation and the metrics of
Section~\ref{sec:eval}.

\begin{table}[t]
\centering
\caption{Notation and metrics.}
\label{tab:notation}
\footnotesize
\setlength{\tabcolsep}{4pt}
\begin{tabular}{@{}lp{0.66\columnwidth}@{}}
\toprule
Symbol & Meaning \\
\midrule
$S \in \mathcal{S}$, $K$ & fixed secret, number of categories \\
$\pi_1$, $W_0$ & prior, prior floor $\max_s \pi_1(s)$ \\
$T$, $t$, $q_t$ & horizon, turn, private prompt (not read by the selection) \\
$\mathcal{O}$, $\mathcal{O}_{i,t}$, $M$ & public output space, candidate set, its size \\
$o_t$, $p_t(o \mid s, o_{<t})$ & released prompt, selection table (rows $s$) \\
$\pi_t(s \mid o_{<t})$ & adversary's posterior before turn $t$ \\
$c$, $Q$, $C_T$, $\widehat C_t$ & cost $1 - Q$, session cost (Eq.~\eqref{eq:ct}), its estimate \\
$d$, $d_{\max}$, $d_m^{(t)}$, $d_m^{\mathrm{sem}}$ & distortion, its maximum, per-turn and semantic floors \\
$\varepsilon_t$, $\varepsilon_T$ & per-turn and cumulative DP budgets \\
$D_T$, $B_{\mathrm{CPG}}$, $\delta$ & final Bayes error, term of Theorem~\ref{thm:capped-posterior-growth}, target \\
\midrule
Re-id, Text & accuracy of the Bayes-optimal and the text adversary \\
$\mathbb{E}[\mathrm{dist}]$, Bound & distance error of the Bayes-optimal guesser, lower bound on $D_T$ \\
Task accuracy & correct final answers over answered turns \\
Answer, stop rate & answered turns over $T$, sessions stopped before $T$ \\
\bottomrule
\end{tabular}
\end{table}

\subsection{Threat Model and Privacy Goals}
\label{sec:problem:threat}

\paragraph{Observer.}
The adversary is whoever holds the released prompts: the external LLM
provider, an application in between, a logging service, or a later
reader of stored logs. It observes $O_{1:T}$ and nothing else from the
user.

\paragraph{Knowledge.}
The adversary knows the mechanism (all per-turn distributions $p_1,
\ldots, p_T$), the public output space $\mathcal{O}$ and the per-turn
candidate sets, the privacy parameters, and the prior $\pi_1$. The adversary does not know the
secret $s$, the private prompts $q_{1:T}$, or the random bits the
mechanism draws. These stay on the user's side.

\paragraph{Goal.}
The adversary infers one fixed categorical attribute $S \in \mathcal{S}$
and makes its best guess of $S$ at the end of the session.

\paragraph{Why the Bayes-Optimal Adversary.}
Given the mechanism and the prior, Bayesian inference over $S$ from
$O_{1:T}$ has the lowest expected error of any guessing
rule~\cite{cover2006elements}. A bound on its error
therefore bounds every observer of the released prompts. This includes text classifiers and LLM-based attackers like those of
recent prompt-inference studies~\cite{staab2024beyond,lukas2023pii},
which we also run
(Section~\ref{sec:expsetup}). This is the strong privacy-game adversary
of Shokri's user-centric framework~\cite{shokri2015privacy}. Throughout,
\emph{adversary} means this observer.

\paragraph{LLM Responses.}
In our model the external LLM's response depends on the released prompts
and on the LLM itself, never on the user's secret or private prompts.
Given $O_{1:T}$, the responses add no information about $S$: the
posterior and the Bayes error are unchanged, and differential privacy is
preserved under post-processing~\cite{dwork2014algorithmic}. An observer
who sees both prompts and responses is therefore covered.

\paragraph{Final Bayes Error.}
We measure privacy by how often the adversary's best guess of the secret
is wrong. After seeing the released prompts, the adversary guesses the
most likely secret,
\[
\hat{s}_T = \arg\max_s \pi_{T+1}(s \mid o_{1:T}),
\]
and we count a wrong guess as one error and a correct guess as zero. The
privacy measure $D_T$ is the expected error rate, that is, the
probability that this guess is wrong:
\[
D_T = \mathbb{E}_{S,\, O_{1:T}}\!\left[\,1 - \max_s
      \pi_{T+1}(s \mid O_{1:T})\,\right].
\]
This is the multiclass Bayes error~\cite{cover2006elements}. We call
$D_T$ the \emph{final Bayes error}. A larger
$D_T$ means the released prompts reveal less about $S$. The largest of the $K$ posterior probabilities can never fall below
their average $1/K$, so $D_T$ lies in $[0, (K-1)/K]$. With no release
the adversary guesses the most likely prior category and is right with
probability $W_0 = \max_s \pi_1(s)$, which is $1/K$ under a uniform
prior. We call $W_0$ the \emph{prior floor} of re-identification: no
mechanism can push the adversary's accuracy below it, and the error
$D_T$ can never exceed $1 - W_0$. The maximum is reached when the
posterior stays at the prior.

While we use this $0/1$ error throughout the paper, our results are
more general. In particular, the optimization holds for any
distortion $d(\hat{s}, s) \ge 0$ with $d(s,s)=0$, where the adversary
picks $\hat{s}_T \in \arg\min_{\hat{s}} \sum_s
\pi_{T+1}(s \mid o_{1:T})\, d(\hat{s}, s)$ and pays the expected
distortion of its final guess, $D_T = \mathbb{E}[d(\hat{s}_T, S)]$. This lets a deployment count some
wrong guesses as worse than others. A floor on the distance error also
gives a floor on the $0/1$ error (Lemma~\ref{lem:dist-cap}).

\paragraph{Cumulative Differential Privacy.}
The mechanism also satisfies $\varepsilon_T$-differential
privacy~\cite{DBLP:conf/tcc/DworkMNS06}, where $\varepsilon_T$ is a
single privacy budget that covers the whole $T$-turn sequence.
For all secrets $s, s'$ and all released prompts $o_{1:T}$ in the output
space,
\begin{equation}
\label{eq:cumdp}
p(o_{1:T} \mid s) \;\le\; e^{\varepsilon_T}\, p(o_{1:T} \mid s'),
\end{equation}
where $s$ and $s'$ play the role of neighboring datasets in standard
DP, and $p$ is the randomized mechanism. This bounds the likelihood ratio between any two secrets: no secret is
much more consistent with the released prompts than any other, whoever
reads them.

Everything below is stated for this plain $\varepsilon$-DP, which
protects every pair of secrets equally and is what our experiments use.
The definition can also be generalized to \emph{metric
DP}~\cite{chatzikokolakis2013broadening,andres2013geo}: replacing
$e^{\varepsilon_T}$ with $e^{\varepsilon_T\, d_\varepsilon(s,s')}$ for a
distance $d_\varepsilon$ on secrets lets a deployment make some pairs
more indistinguishable than others (Remark~\ref{rem:metric-dp},
Appendix~\ref{app:thm-cpg}).

\section{Multi-Turn Obfuscation Mechanisms}
\label{sec:mechanisms}

The toy example illustrates the central tradeoff: a more
specific release may preserve the user's task better, but it
can also make the adversary more confident about the secret. This
section turns the tradeoff into three LPs.

\begin{itemize}
\item The \emph{per-turn LP} (Section~\ref{sec:mech:perturn}) is the
one-shot privacy game of Shokri~\cite{shokri2015privacy}. It is not
ours. We run it at every posterior state.
\item The \emph{full-horizon LP} (Section~\ref{sec:mech:fullhorizon})
optimizes all $T$ releases jointly and enforces the cumulative
constraints directly, so it needs no composition result. It is exact but grows exponentially in $T$, so it
serves as a benchmark.
\item The \emph{sequential LP} (Section~\ref{sec:mech:sequential}) is
the deployable mechanism: the per-turn LP solved turn by turn at the
current posterior. Per-turn constraints are enough for DP but not for the
distortion floor (Section~\ref{sec:related}), so its budgets come from
the guarantee of Section~\ref{sec:cdist}.
\end{itemize}

Throughout this section $\mathcal{O}_t \subseteq \mathcal{O}$ is the
finite per-turn candidate set of Section~\ref{sec:problem:model}
($\mathcal{O}_{i,t}$ for session $i$ in Section~\ref{sec:eval}), and
$o_t$ ranges over $\mathcal{O}_t$.

\subsection{Per-Turn LP: The One-Shot Game at a Posterior State}
\label{sec:mech:perturn}

The one-shot privacy game picks a conditional probability table
$p(o \mid s)$: one row per secret $s$, one column per candidate $o$,
each row a distribution over candidates. If the rows look alike, the
released prompt says little about which row produced it. The LP chooses
the table that keeps the expected utility cost low, keeps a Bayes-optimal
adversary's expected distortion above a floor, and meets a DP bound. The
adversary's best response enters through constraints that are linear in
$p$, so the problem is a linear program. This game is standard in the
user-centric obfuscation
line~\cite{shokri2011quantifying,shokri2012protecting,shokri2017privacygames,harsanyi1967games,kamenica2011bayesian,alvim2022information,ryu2024noise}.
Prior work solves it once, under a fixed prior. We solve it at every
turn, with the current posterior as the prior.

Write $\pi_t(s) := \pi_t(s \mid o_{<t})$ for the posterior at the start
of turn $t$ and $p_t(o_t \mid s) := p_t(o_t \mid s, o_{<t})$ for the
turn-$t$ table at the current history. The LP optimizes over the
table $p_t \in [0,1]^{\mathcal{S} \times \mathcal{O}_t}$ and an auxiliary
vector $x_t \in \mathbb{R}_{\ge 0}^{\mathcal{O}_t}$ that represents the
adversary's best response. Each $x_t(o_t)$ is at most
the expected distortion of any fixed guess $\hat s$ when $o_t$ is
released, so $\sum_{o_t} x_t(o_t)$ is at most the adversary's expected
distortion at this turn. Each turn uses a budget pair, a DP budget
$\varepsilon_t$ and a distortion floor $d_m^{(t)}$, fixed before the
session by the allocation of Section~\ref{sec:mech:sequential}. The
per-turn LP is
\begin{align*}
\min_{p_t,\, x_t}\;\; & \sum_{s \in \mathcal{S}} \sum_{o_t \in \mathcal{O}_t}
  \pi_t(s)\, p_t(o_t \mid s)\, c(o_t, s) \\
\text{s.t.}\;\; & \sum_{s} \pi_t(s)\, p_t(o_t \mid s)\, d(\hat{s}, s)
              \ge x_t(o_t), \quad \forall o_t \in \mathcal{O}_t,\ \hat{s} \in \mathcal{S}, \\
& \sum_{o_t \in \mathcal{O}_t} x_t(o_t) \ge d_m^{(t)}, \\
& p_t(o_t \mid s) \le e^{\varepsilon_t}\, p_t(o_t \mid s'),
              \quad \forall s, s' \in \mathcal{S},\ o_t \in \mathcal{O}_t, \\
& \sum_{o_t \in \mathcal{O}_t} p_t(o_t \mid s) = 1, \quad p_t(o_t \mid s) \ge 0,
  \quad x_t(o_t) \ge 0.
\end{align*}
The first two constraints enforce the distortion floor at the current
posterior. The third is $\varepsilon_t$-DP across secrets on this turn.
Appendix~\ref{app:per-turn-lp} proves the equivalence with the one-shot
game.

Two points make this LP work across secrets. First, the DP and
distortion constraints compare the rows of $p_t$, so the LP fills in
every row, using the full cost matrix of Section~\ref{sec:problem:model}.
Second, the LP must not depend on the
user's actual secret. The objective therefore averages the cost over
secrets under the posterior, and in deployment the cost matrix is built from public data only (Section~\ref{sec:expsetup}). Every user with
the same released history and the same candidate set then solves the
same LP and commits to the same table. Without this, users with
different secrets would solve different LPs, and no DP relation would
hold between their behaviors.

This LP is tractable but not globally optimal: the
choice of $p_t$ shifts the posterior $\pi_{t+1}$, and a
mechanism optimal at the current posterior is generally not
optimal across the full horizon.

\subsection{Full-Horizon LP: The Exact Benchmark}
\label{sec:mech:fullhorizon}

The exact multi-turn optimum chooses all per-turn tables
$p_t(o_t \mid s, o_{<t})$ together. With these tables as the unknowns, the
cumulative DP constraint~\eqref{eq:cumdp} multiplies the per-turn
tables, so it is not linear. The fix is to optimize over the joint
distribution of the whole released sequence instead. Let
$r(o_{1:T} \mid s)$ be a distribution over sequences
$o_{1:T} \in \mathcal{O}_1 \times \cdots \times \mathcal{O}_T$, one row
per secret. In $r$ the cumulative DP and distortion constraints are
linear, and the multi-turn problem becomes a one-shot LP over the
larger output space. The joint form $r$ and the per-turn tables
$\{p_t\}$ convert into each other (Appendix~\ref{app:full-horizon-lp}),
so nothing is lost. We write $r$, not $p$, to mark the joint form.

\begin{lemma}[Full-horizon LP]
\label{lemma:fullhorizon}
The globally optimal $T$-turn mechanism under cumulative
utility, cumulative $\varepsilon_T$-DP,
and cumulative distortion target $d_m^{(T)}$ is the solution
of the following LP over joint tables
$r \in [0,1]^{\mathcal{S} \times (\mathcal{O}_1 \times \cdots \times \mathcal{O}_T)}$ and auxiliaries
$x \in \mathbb{R}_{\ge 0}^{\mathcal{O}_1 \times \cdots \times \mathcal{O}_T}$:
\begin{align*}
\min_{r,\, x}\;\; & \sum_{s,\, o_{1:T}} \pi(s)\, r(o_{1:T} \mid s)\,
              \sum_{t=1}^{T} c(o_t, s) \\
\text{s.t.}\;\; & \sum_{s} \pi(s)\, r(o_{1:T} \mid s)\, d(\hat{s}, s)
              \ge x(o_{1:T}), \quad \forall o_{1:T}, \hat{s}, \\
& \sum_{o_{1:T}} x(o_{1:T}) \ge d_m^{(T)}, \\
& r(o_{1:T} \mid s) \le e^{\varepsilon_T}\,
                   r(o_{1:T} \mid s'),
              \quad \forall s, s', o_{1:T}, \\
& \sum_{o_{1:T}} r(o_{1:T} \mid s) = 1, \quad r(o_{1:T} \mid s) \ge 0,
  \quad x(o_{1:T}) \ge 0.
\end{align*}
\end{lemma}

Here $d_m^{(T)}$ is a single sequence floor on the whole session, not the
turn-$T$ per-turn floor of Section~\ref{sec:mech:perturn}. The cost is
size: $r$ has $|\mathcal{S}| \cdot \prod_t |\mathcal{O}_t|$ entries and
about $|\mathcal{S}|^2 \prod_t |\mathcal{O}_t|$ DP constraints. The LP
also needs every turn's cost matrix in advance, so we use it only at
small horizons and candidate sets, as the reference for the sequential
LP (Section~\ref{sec:eval:tractability}).

\subsection{Sequential LP: The Deployable Mechanism}
\label{sec:mech:sequential}

At turn $t$,
the previous releases $o_{<t}$ are fixed, so the adversary
has a current posterior $\pi_t(s \mid o_{<t})$. We treat
this posterior as the new prior, solve the per-turn LP over
the current candidate set, sample one released prompt from the row of the
user's secret, and
then update the posterior for the next turn.

\paragraph{From Global Budgets to Per-Turn Budgets.}
The user sets two global targets: cumulative $\varepsilon_T$-DP and a
final Bayes-error target $D_T \ge \delta$, with
$\delta \in [0, (K-1)/K]$. The per-turn LP needs a budget pair
$(\varepsilon_t, d_m^{(t)})$ at every turn. We call the list of these
pairs a \emph{split} of the global targets. For DP any split with $\sum_t \varepsilon_t \le \varepsilon_T$
works, since DP composes additively. For the error target we use
Theorem~\ref{thm:capped-posterior-growth} of Section~\ref{sec:cdist}.
It gives $D_T \ge 1 - B_{\mathrm{CPG}}$, where $B_{\mathrm{CPG}}$ is an
upper bound on the final MAP success the adversary can reach under the
per-turn budgets. It is computed from the budgets alone. It is the smaller of two
values: the growth the DP budgets allow from the prior, and the growth the later DP
budgets allow from each per-turn floor (Equation~\eqref{eq:cpg-bound}).
A split is feasible if $1 - B_{\mathrm{CPG}} \ge \delta$.

\paragraph{Allocating the Per-Turn Budgets.}
Among the feasible splits the mechanism picks the one with the lowest
predicted utility cost:
\begin{align*}
\min_{\{(\varepsilon_t,\, d_m^{(t)})\}_{t=1}^{T}}\;\;
& \sum_{t=1}^{T} \widehat C_t\!\left(\varepsilon_t, d_m^{(t)}\right) \\
\text{s.t.}\;\;
& \sum_{t} \varepsilon_t \le \varepsilon_T, \qquad
  1 - B_{\mathrm{CPG}} \ge \delta, \\
& \varepsilon_t \ge 0, \qquad
  0 \le d_m^{(t)} \le \tfrac{K-1}{K}, \qquad t = 1, \ldots, T.
\end{align*}
Here $\widehat C_t(\varepsilon_t, d_m^{(t)})$ is the optimal value of the
per-turn LP as a function of its budget pair. Tighter budgets leave fewer
feasible tables, so the optimal value cannot decrease. Summing these
values over turns predicts the session cost $C_T$ of a candidate split.
The exact value depends on the turn's cost matrix, which is not known
before the session. We estimate $\widehat C_t$ on a calibration set of
sessions and solve the allocation once, before deployment (Appendix~\ref{sec:appendix-exp:lp}). A poor
estimate costs utility but not privacy. Any split the allocation returns
satisfies both global constraints. Corollary~\ref{cor:seqfeas}
(Appendix~\ref{app:cor-seqfeas}) then gives cumulative DP, and the error
target when the per-turn LP stays feasible.
Algorithm~\ref{alg:sequential-lp} (Appendix~\ref{app:cor-seqfeas}) lists
the mechanism.

\paragraph{Early Stopping.}
The guarantee bounds the adversary's error averaged over the mechanism's
random draws. Within one session the draws can land on revealing
candidates several turns in a row. The
local client therefore monitors its posterior after each release and
stops the session if it becomes too concentrated, or if the per-turn
LP can no longer meet the floor.
Both stop rules read only the released history and the public candidate
set, so within the
model it reveals nothing about the secret (Remark~\ref{rem:early-stop}).
An external observer can see that the session ended. It cannot
learn the secret from this, because the stop rule
would have fired for every secret with the same history. In the
experiments only the second rule is on, and stopping is a utility
event: we count answered turns.
Section~\ref{sec:cdist} also gives a per-session error floor that holds
for stopped sessions.

The next section proves the guarantee that bounds the sequential LP's
final Bayes error $D_T$.

\section{Bounding the Sequence-Level Bayes Error}
\label{sec:cdist}

The per-turn LP bounds privacy one turn at a time, but the adversary never
attacks a single turn: it combines all released prompts $O_{1:T}$, and small
per-turn leaks can add up. We measure sequence-level privacy by the final Bayes
error $D_T$, the smallest error any adversary (even the Bayes-optimal one) must
make when inferring $S$ from $O_{1:T}$. We therefore need a \emph{guarantee}: a
lower bound on $D_T$ from the per-turn budgets. One route goes through mutual
information and Fano's inequality (Appendix~\ref{app:fano-cdist}). In the main
text we use a more direct guarantee that stays in $D_T$ itself.

\subsection{Posterior Confidence and Final Bayes Error}
\label{sec:cdist:defs}

Let
\[
W_t = \mathbb{E}_{O_{1:t}}\!\left[ \max_{s} \pi_{t+1}(s \mid O_{1:t}) \right]
\]
be the adversary's expected maximum a posteriori (MAP) success (its
expected posterior vulnerability) after $t$ releases, and let
$W_0 = \max_s \pi_1(s)$ ($=1/K$ for a uniform prior over $K$ categories). The
final Bayes error after $T$ turns is
\[
D_T = 1 - W_T.
\]
Lower-bounding $D_T$ is the same as upper-bounding $W_T$.

\subsection{Capped Posterior Growth}
\label{sec:cdist:main}

\begin{theorem}[Capped posterior growth]
\label{thm:capped-posterior-growth}
Fix a prior $\pi_1$ over $\mathcal{S}$ and let $W_0 = \max_s \pi_1(s)$. Suppose
that at each turn $t$ the selection satisfies $\varepsilon_t$-DP, with growth
factor
\[
\gamma_t = e^{\varepsilon_t},
\]
and that the per-turn Bayes-error constraint holds at every reached history:
\begin{equation}
\label{eq:cap}
\mathbb{E}_{O_t}\!\bigl[\, \bigl(1 - \max_{s} \pi_{t+1}(s \mid O_{1:t})\bigr) \mid O_{<t} = o_{<t} \bigr]
\;\ge\; d_m^{(t)}.
\end{equation}
Here the expectation is over the turn-$t$ release $O_t$ given the history
$o_{<t}$, drawn from $\sum_s \pi_t(s \mid o_{<t})\, p_t(O_t \mid s, o_{<t})$.
For $\Gamma_{a:b}=\prod_{j=a}^{b}\gamma_j$ (an empty product equal to $1$), define
the odds-growth map
\begin{equation}
\label{eq:oddsmap}
g_{\Gamma}(v)=\frac{\Gamma \cdot v}{1-v+\Gamma \cdot v},
\end{equation}
where $\Gamma \cdot v$ is the product of the growth factor $\Gamma$ and the
probability $v$. The map $g_\Gamma$ multiplies the odds $v/(1-v)$ by
$\Gamma$ and returns a probability. Then the final Bayes error satisfies
\begin{equation}
\label{eq:cpg-bound}
D_T \;\ge\; 1 - \min\!\left\{
g_{\Gamma_{1:T}}(W_0),\;
\min_{1 \le \tau \le T} g_{\Gamma_{\tau+1:T}}\!\left(1 - d_m^{(\tau)}\right)
\right\}.
\end{equation}
\end{theorem}

\begin{proof}[Proof idea]
Fix a reached history. DP bounds every likelihood ratio by
$e^{\varepsilon_t}$, so one Bayes update multiplies the posterior odds
of any secret by at most $\gamma_t$. Averaging over releases gives
$W_t \le g_{\gamma_t}(W_{t-1})$. The per-turn constraint gives the cap
$W_t \le 1 - d_m^{(t)}$. The odds maps compose,
$g_\alpha \circ g_\beta = g_{\alpha\beta}$, so unrolling the recursion
from the prior, or from any capped turn $\tau$, gives the two families
of bounds, and $D_T = 1 - W_T$. The full proof is in
Appendix~\ref{app:thm-cpg}.
\end{proof}

\paragraph{Known and New.}
The one-turn step, $W_t \le g_{\gamma_t}(W_{t-1})$ for an
$\varepsilon_t$-DP release, follows from the known bounds on Bayes vulnerability under differential
privacy~\cite{DBLP:conf/icalp/AlvimACP11,DBLP:conf/csfw/BartheK11}.
Applied alone over $T$ turns it gives the pure-DP term
$g_{\Gamma_{1:T}}(W_0)$. The theorem adds the composition of
the per-turn floors with the DP budgets. Each floor caps the
adversary's confidence at its turn, and only the DP budgets of the
later turns can raise it again.
In short, DP limits how \emph{fast} the
adversary's confidence can grow, and the Bayes-error constraint limits how
\emph{high} it can get.

\paragraph{Constant Floors.}
When every turn uses the same floor $d_m$, the strongest floor term is
the last one, and the bound reduces to
\[
D_T \;\ge\; \max\bigl\{\, d_m,\; 1 - g_{\Gamma_{1:T}}(W_0) \,\bigr\},
\]
the larger of the final-turn floor and the pure-DP term. This is the
setting of our main experiment (Section~\ref{sec:eval:real}).

\paragraph{Worked Example.}
Take $T = 5$, $\varepsilon_t = 0.5$ at every turn, a uniform prior over
$K = 5$ ($W_0 = 0.2$), floors $0.58$ on turns $1$ to $4$ and $0.2$ on
turn $5$. The pure-DP term gives $1 - g_{e^{2.5}}(0.2) = 0.247$: the
total budget $2.5$ lets the adversary's success grow from $0.2$ to at
most $0.753$. The final-turn floor gives $0.2$. The turn-$4$ floor caps
the success at $1 - 0.58 = 0.42$, and the one remaining DP step raises
it to at most $g_{e^{0.5}}(0.42) = 0.544$, so it gives $0.456$. So the
theorem certifies $D_5 \ge 0.456$ where the two standard pieces
certify $0.247$. The budget allocation of
Section~\ref{sec:mech:sequential} searches over such splits.

Theorem~\ref{thm:capped-posterior-growth} asks for per-turn floors on
the $0/1$ Bayes error, but the per-turn LP often enforces its distortion constraint with a different
metric, such as the semantic distance of
Section~\ref{sec:eval:real}. The next lemma says this is enough.

\begin{lemma}[Distortion floors give Bayes-error floors]
\label{lem:dist-cap}
Fix a turn $t$ and a reached history $o_{<t}$. Let $d$ be any distortion
with $d(s,s) = 0$ and largest value
$d_{\max} = \max_{s \ne s'} d(s, s')$. If the distortion constraint of the
per-turn LP (Section~\ref{sec:mech:perturn}) holds at this history with
floor $d_m$, then the per-turn Bayes-error constraint~\eqref{eq:cap} holds with
\[
d_m^{(t)} \;=\; \frac{d_m}{d_{\max}}.
\]
\end{lemma}

Why this holds: a correct guess has distance zero, so a distance error
above $d_m$ forces a wrong guess with probability at least
$d_m / d_{\max}$ (proof in Appendix~\ref{app:dist-cap}). Our semantic distances are normalized to
$d_{\max} = 1$ (Section~\ref{sec:eval:real}), so the floor passes through
with no loss.

\begin{remark}[Early stopping]
\label{rem:early-stop}
A stopped turn releases nothing. This empty release is the same for
every secret, so it is $0$-DP ($\gamma_t = 1$) and leaves the posterior
unchanged. The DP terms of the bound therefore hold for every session.
The floor terms do not cover stopped sessions: a session that stops
after turn $\tau$ never reaches the later floors, and it stops because
its posterior has become revealing. The next lemma covers them.
\end{remark}

\begin{lemma}[Per-session floor]
\label{lem:session-floor}
Fix any session and let $\tau$ be its last answered turn. Suppose the
per-turn LP at turn $\tau$ was feasible with distortion floor $d_m$
(largest distortion $d_{\max}$) and DP budget $\varepsilon_\tau$. Then,
for the realized releases $o_{1:\tau}$,
\[
1 - \max_s \pi_{\tau+1}(s \mid o_{1:\tau})
\;\ge\;
1 - g_{e^{\varepsilon_\tau}}\!\left(1 - \tfrac{d_m}{d_{\max}}\right).
\]
The bound holds for every realization, whether the session stops after
turn $\tau$ or runs to $\tau = T$.
\end{lemma}

Why this holds: by the argument of Lemma~\ref{lem:dist-cap}, the LP at
turn $\tau$ is feasible only if $1 - \max_s \pi_\tau(s) \ge d_m / d_{\max}$
at the start of that turn. One $\varepsilon_\tau$-DP release then
multiplies the posterior odds of any secret by at most
$e^{\varepsilon_\tau}$, for every realized release (proof in
Appendix~\ref{app:session-floor}). The largest per-turn budget
$\varepsilon_{\max} = \max_t \varepsilon_t$ gives a floor for every
session, $0.456$ at the floor of Section~\ref{sec:eval:real}
($d_m^{\mathrm{sem}} = 0.58$, $d_{\max} = 1$) and the uniform split
($\varepsilon_t = 0.5$).

\paragraph{Mechanism-Specific Tightening.}
The theorem fills the one-turn step with the worst case the DP budget
allows. If the deployed selection is known, its own one-turn growth
gives a tighter bound by the same recursion
(Corollary~\ref{cor:mechanism-specific-cpg},
Appendix~\ref{app:cor-mech}). Section~\ref{sec:eval:bounds} uses it for
the randomized-response mechanisms, where that growth has a closed
form.

\subsection{Using the Guarantee for Budget Allocation}
\label{sec:cdist:alloc}

The budget allocation of Section~\ref{sec:mech:sequential} accepts a
split when $1 - B_{\mathrm{CPG}} \ge \delta$. The minimum in
$B_{\mathrm{CPG}}$ runs over the pure-DP term $g_{\Gamma_{1:T}}(W_0)$ and
one cap term $g_{\Gamma_{\tau+1:T}}(1 - d_m^{(\tau)})$ per turn. The
smallest term says where the protection comes from: growth control alone,
an intermediate cap that stays protective through the later turns'
growth, or the final-turn cap. The final-turn cap meets the target
only when the final-turn floor is at least $\delta$. In our LLM system the floors are
semantic-distance floors, which enter $B_{\mathrm{CPG}}$ through
Lemma~\ref{lem:dist-cap}.

\paragraph{Scope.}
Theorem~\ref{thm:capped-posterior-growth}'s guarantee assumes finitely
many categories ($K\ge 2$), the $0/1$ Bayes error, and the modeled prior
for the floor terms. The DP terms hold for every prior. Its strength
depends on four things. The floors help only on turns where the LP
enforces them. A prior that already favors one category ($W_0$ large)
weakens the DP term: at $\varepsilon_T = 2.5$ it gives $D_T \ge 0.25$
at $W_0 = 0.2$ but only $D_T \ge 0.08$ at $W_0 = 0.5$. A loose DP budget
pushes the pure-DP term toward $1$, so the bound falls back to
the final-turn floor. Larger $K$ helps the DP term: at a uniform prior
with $K = 100$ and $\varepsilon_T = 2.5$, the adversary's certified
success is at most $g_{\Gamma}(W_0) = 0.11$, against $0.01$ for
guessing.

\begin{figure}[t]
\centering
\includegraphics[width=0.85\columnwidth]{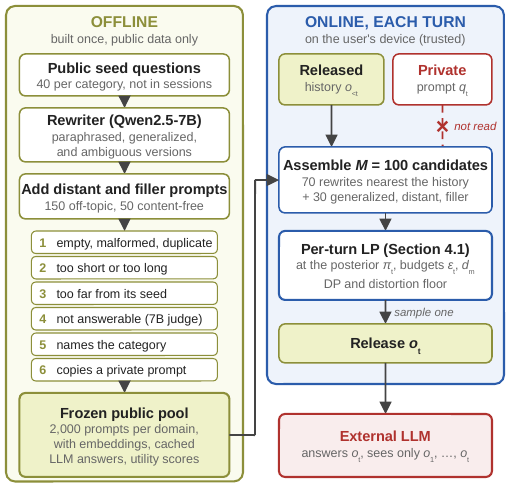}
\caption{From public pool to per-turn candidate set. The pool is
built once, offline (left). Each turn the client assembles $M$
candidates from it using only the released history, solves the
per-turn LP, and samples one release (right). The private prompt is
never read on this path.}
\label{fig:candidate-pipeline}
\Description{Two-part flowchart. Left, offline: seed questions flow into a rewriting model, join distant and filler prompts, pass through a column of six filter boxes, and land in a frozen pool with embeddings and scores. Right, online: a released-history box feeds an assembly box that picks seventy nearest rewrites and thirty quota prompts, which feed the LP box, which samples one release to the external LLM. A crossed-out arrow shows the private prompt does not enter the assembly or the LP.}
\end{figure}

\section{Experiments}
\label{sec:eval}

\subsection{Setup}
\label{sec:expsetup}

We now move from theory to real tasks: the secret $S$ is a topic
category, the private prompts are real medical and legal questions,
and the mechanisms are the LPs of Section~\ref{sec:mechanisms}. All
mechanisms use the same
public pool, assembly rule, priors, cost definition, and random seeds.
Only the selection mechanism differs.

\paragraph{Tasks and Data.}
\label{sec:expsetup:data}
We evaluate on two domains: biomedical question answering
(QA) and legal QA. Biomedical sessions are built from
MedQA-USMLE, with $S$ taking one of
$K = 5$ medical categories: oncology, cardiology,
neurology, infectious disease, and endocrinology. The legal
domain uses CaseHOLD, with $S$ one of
$K = 5$ legal categories (criminal, civil procedure,
contracts, torts, and constitutional law). In each domain a
session is a group of $T = 5$ turns that share the same
secret. We sample $N = 300$ sessions per domain, with $60$
sessions from each of the $K = 5$ categories. Because every
category is equally represented, the prior $\pi_1$ over $S$
is uniform with $\pi_1(s) = 1/K$. Task accuracy is
later graded on the final answer of the local integrator, a small
local model that merges the external LLM's answer with the
original private prompt into the response the user sees. This step is
the same for every mechanism, and it is why raw accuracy lands
slightly below $1$ (Appendix~\ref{sec:appendix-exp:candidates}).

\paragraph{Candidates and Utility.}
Each turn the per-turn LP selects from a finite \emph{public} candidate
set $\mathcal{O}_{i,t} \subseteq \mathcal{O}$ of $M$ prompts (session $i$,
turn $t$, Section~\ref{sec:problem:model}).
The candidate pool is built offline and is secret-independent: no candidate
is generated from the private prompts of the session in which it is used. For
simplicity we approximate the public space with generated text:
\texttt{Qwen2.5-\allowbreak 7B-\allowbreak Instruct}~\cite{qwen2024qwen25}
rewrites many diverse seed prompts spanning all $K$ categories into
paraphrased, generalized, and ambiguous versions. We add distant off-category
prompts and uninformative filler prompts, so each set covers the whole range of
$\mathcal{O}$, from task-specific to useless (see the toy example of
Section~\ref{sec:toy-example}). Six filters (Figure~\ref{fig:candidate-pipeline})
remove duplicate, malformed and unanswerable rewrites and any rewrite
that names the category or copies a private prompt. This leaves a pool of
about
{$2{,}000$} candidates per domain. Each turn the mechanism considers
$M = 100$ of them, assembled by a rule fixed in advance that reads only
public context (the turn index, the domain, and the released history so
far), never the private prompts. If the rule read the private
prompts, the sets themselves would leak them. The first turn, with nothing released yet, uses a broad mix of topics.
Later turns pick the pool entries most similar to the released history,
plus a fixed share of distant and filler prompts. The distant options
give the mechanism vague choices. The LP does not need them to be
feasible: it can always release with the same probability for every
secret (Appendix~\ref{sec:appendix-exp:candidates}).
For each candidate $o$ and secret $s$ the cost is $c(o, s) = 1 - Q(o, s)$.
We use two scorings. \emph{Oracle} scoring ($Q \in \{0, 1\}$) scores
the external LLM's answer to $o$ against the task reference of the
category-$s$ session paired with this one (the correct option for
MedQA-USMLE, the correct holding for CaseHOLD). For the user's own
category this is the user's own question. The pairing is described in
Appendix~\ref{sec:appendix-exp:candidates}.
It uses gold answers that a deployed client does not have, so it is an
upper bound on the utility a deployment reaches, and we label it as such.
\emph{Public-reference} scoring ($Q \in [0, 1]$) grades $o$ by the similarity of its answer
to the external LLM's answers to public reference questions of category
$s$. It uses no private item and no gold answer, and it is the scoring a
deployment can compute. We report both. A worked
rewrite example, prompt templates, filtering rules, and
caching details are in
Appendix~\ref{sec:appendix-exp:candidates}. Dataset and
session construction are in
Appendix~\ref{sec:appendix-exp:datasets}.

\paragraph{Models.}
{\sloppy
The candidate generator, the answer judge, and the local integrator use
\texttt{Qwen2.5-\allowbreak 7B-\allowbreak Instruct}, and the external LLM is
\texttt{Qwen2.5-\allowbreak 72B-\allowbreak Instruct}~\cite{qwen2024qwen25}. Adversaries infer
$S$ from the released prompts alone: the Bayes-optimal adversary of
Section~\ref{sec:problem:threat}, computed exactly from the mechanism's
tables, a zero-shot natural
language inference (NLI) classifier~\cite{yin2019benchmarking}
(DeBERTa-v3~\cite{he2023debertav3}, following Laurer et
al.~\cite{laurer2023universal}), and three Llama-3
text-adversary tiers~\cite{grattafiori2024llama3}. Model identifiers, decoding settings,
and attack prompts are in
Appendix~\ref{sec:appendix-exp:models}. An adversary-tier
robustness check is in
Appendix~\ref{sec:appendix-exp:robustness}.\par}

\paragraph{Baselines.}
We compare twelve mechanisms, introduced here and used by name below:
(i) \emph{No protection}: the raw prompt,
(ii) \emph{Local only}: the local integrator answers without calling the
external LLM, so nothing is released,
(iii) \emph{Generic} ($\varepsilon = 0$): the per-turn LP with
$\varepsilon_t = 0$, so the release cannot depend on the secret and the
mechanism always sends the candidate with the lowest prior-averaged cost,
(iv) \emph{Uniform random}: uniform selection from $\mathcal{O}_{i,t}$,
(v) \emph{Utility-only}: the per-turn LP with no privacy constraint,
(vi) \emph{DP-only LP}: per-turn LP, DP constraint only,
(vii) \emph{Distortion-only LP}: distortion constraint only,
(viii) \emph{Sequential LP (uniform split)}: both constraints, uniform budgets
($\varepsilon_t = \varepsilon_T/T$, constant $d_m^{\mathrm{uni}}$
meeting the guarantee),
(ix) \emph{Sequential LP (ours)}: the deployable mechanism of
Section~\ref{sec:mech:sequential} with the optimized split, run with
oracle scores and with public-reference scores,
(x) \emph{Full-horizon LP}: Section~\ref{sec:mech:fullhorizon},
run only at short horizons with few candidates per turn
(Section~\ref{sec:eval:tractability}),
(xi) \emph{Redaction}: sensitive-word removal from a fixed vocabulary,
and (xii) \emph{Paraphrasing}: LLM paraphrase, no mechanism.
Mechanisms (ii) and (iii) leak nothing, so the gap from them to the
others is the utility the privacy budget buys. Mechanism (viii) is used
in the ablation of Appendix~\ref{app:def-ablation}. The per-turn LP mechanisms, (iii) and (v) to (ix), share the same posterior
update and differ only in which constraints are active and how the
budget is split across turns.

\paragraph{Metrics.}
\textbf{Utility:} task accuracy over answered turns. For mechanisms with
a floor, we also report the stop rate and the mean
number of answered turns. The LP cost $C_T$ of Eq.~\eqref{eq:ct}, summed
over answered turns at the true secret, is reported in
Appendix~\ref{app:deferred} together with its relation to task accuracy.
\textbf{Privacy:} formal Bayes error $D_T$, reported as the
Bayes-optimal adversary's accuracy (Re-id $= 1-D_T$),
semantic-distance privacy $\mathbb{E}[\mathrm{dist}]$ (the Bayes-optimal
guesser's expected distance error), the guaranteed lower bound on $D_T$,
and empirical adversary accuracy.
Some sessions stop early (Section~\ref{sec:mech:sequential}). A stopped
session releases nothing more, so the adversary's belief stays where it
stopped, and every final metric counts the session at that belief.
Unless stated otherwise, real-data numbers are means over the $240$ evaluation sessions ($60$
per domain are held out to calibrate the budget allocation,
Appendix~\ref{sec:appendix-exp:lp}). We use three release seeds for the
main runs and one for the sweeps, the public-reference runs and
$K = 10$. The $95\%$ margin of error is at most $\pm0.06$ for
adversary accuracies and $\pm0.03$ for task accuracy.
We flag differences smaller than these margins, since they may be noise.

\begin{figure}[t]
\centering
\includegraphics[width=\columnwidth]{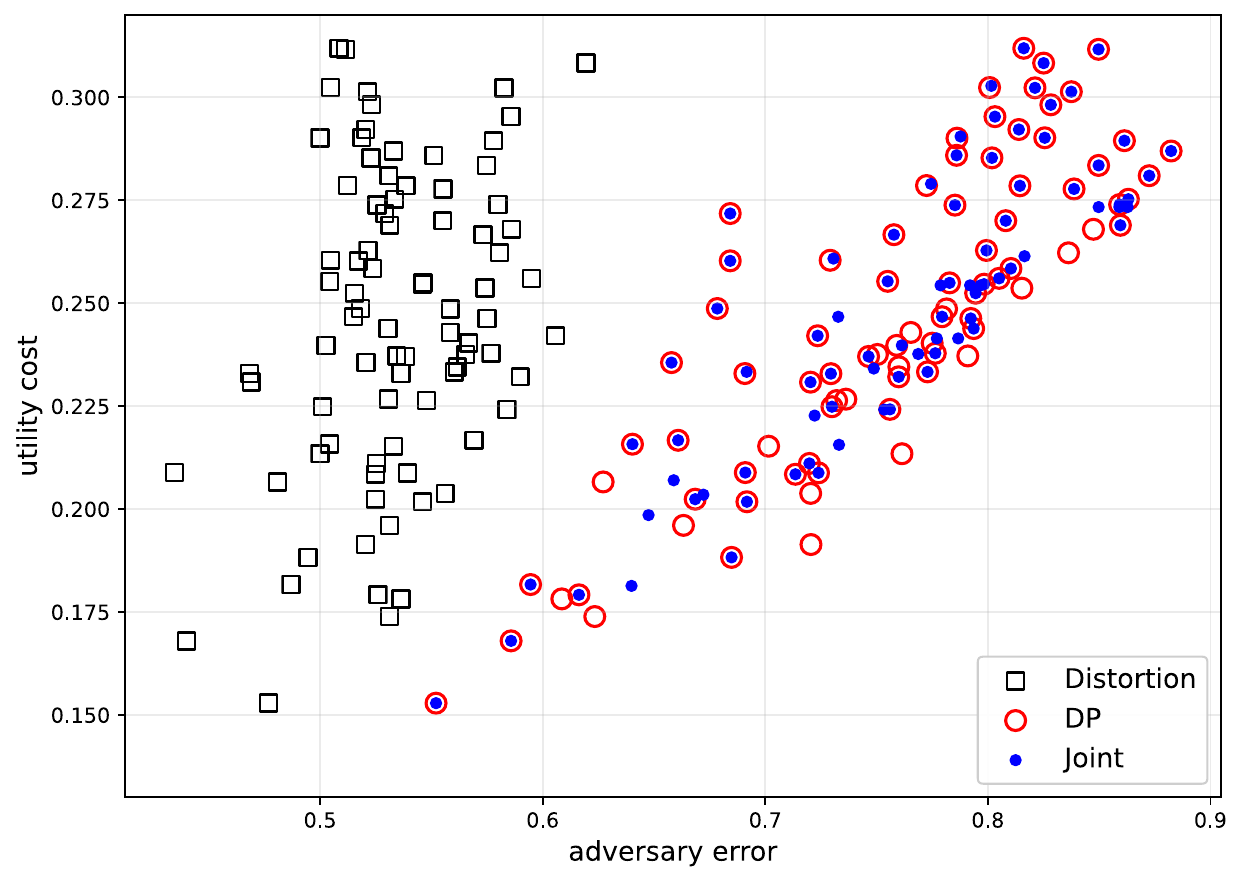}
\caption{Privacy and utility of DP-only, Distortion-only and Joint
on synthetic single-turn instances ($K = 25$, one Dirichlet prior per
user). $y$: utility cost (lower is better). $x$: re-identification
Bayes error (higher is more private). DP and Joint overlap.
Distortion-only has the same cost but far less privacy.}
\label{fig:privacy-utility-frontier}
\Description{A scatter plot with re-identification adversary error on the horizontal axis, about 0.43 to 0.88, and utility cost on the vertical axis, about 0.15 to 0.31. On the left is a cloud of black open squares, the Distortion-only points, between about 0.43 and 0.61 adversary error and spanning the full range of utility cost. On the right, the red open circles (DP) and small blue filled dots (Joint) overlap almost exactly, spread from about 0.55 to 0.88 adversary error and rising to the upper right (higher adversary error, higher utility cost). The two groups overlap only between about 0.55 and 0.61. At the same utility cost, Distortion-only gives a much lower adversary error than DP and Joint.}
\end{figure}

\begin{figure}[t]
\centering
\includegraphics[width=\columnwidth]{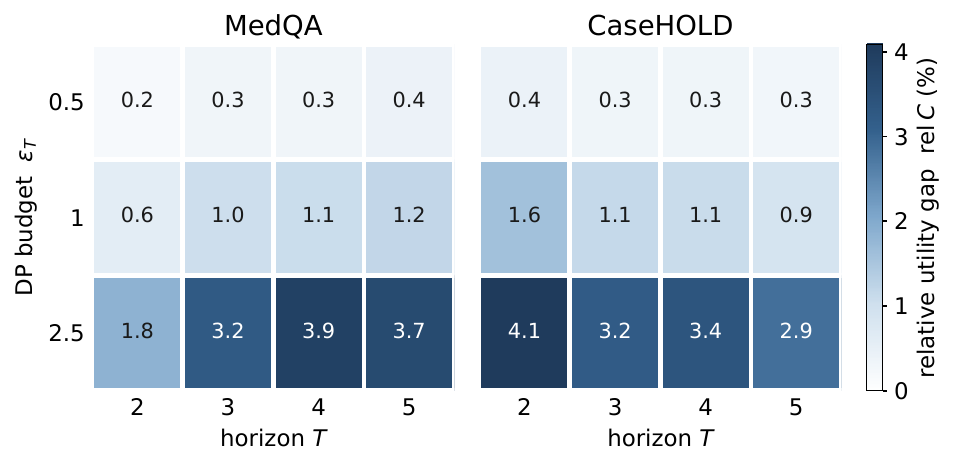}
\caption{Mean relative gap in utility cost between the sequential LP and
the full-horizon LP on real MedQA and CaseHOLD instances, by budget
$\varepsilon_T$ (rows) and horizon $T$ (columns). The gap stays at or
below about $4\%$ ($0.3\%$ at tight budgets), and no single instance
exceeds $5\%$.}
\label{fig:optimality-gap}
\Description{Two side-by-side heatmaps, MedQA on the left and Legal CaseHOLD on the right, sharing one color scale from 0 to about 4 percent (light to dark blue) shown by a colorbar on the right. Each grid has three rows for DP budget 0.5, 1, and 2.5 from top to bottom and four columns for horizon 2, 3, 4, 5 from left to right, and every cell prints its percentage. The top rows are very light: MedQA reads 0.2, 0.3, 0.3, 0.4 and Legal reads 0.4, 0.3, 0.3, 0.3. The middle rows are pale blue, roughly 0.6 to 1.6. The bottom row, budget 2.5, is the darkest: MedQA reads 1.8, 3.2, 3.9, 3.7 and Legal reads 4.1, 3.2, 3.4, 2.9. Color deepens from top to bottom, the largest values are in the bottom row, and no cell exceeds 4.1 percent. The two panels look broadly similar.}
\end{figure}

\begin{figure*}[t]
\centering
\begin{minipage}[t]{0.48\textwidth}
\centering
\includegraphics[width=0.75\linewidth]{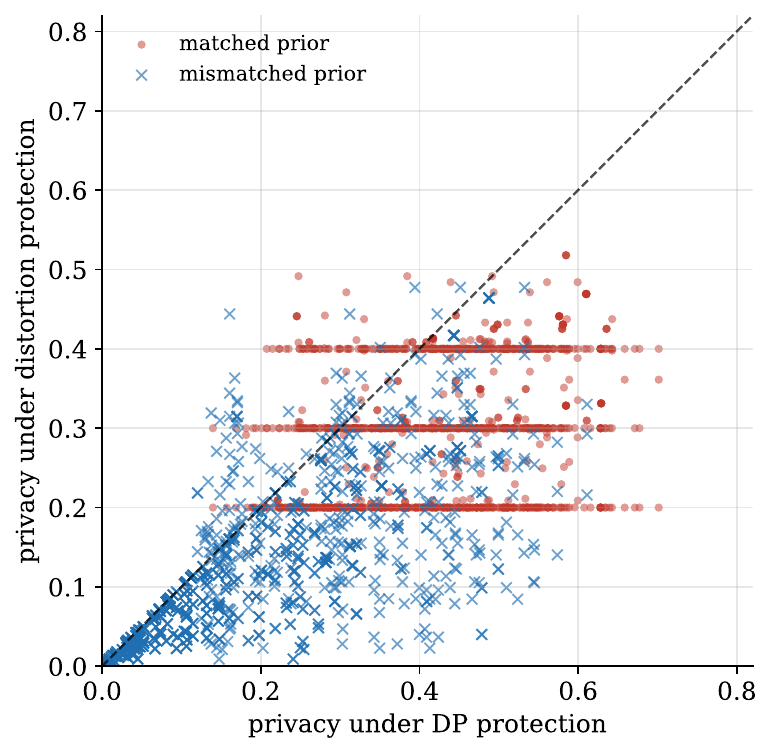}
\caption{Prior sensitivity on single-turn MedQA instances:
Bayes error under DP-only ($\varepsilon = 0.5$, $x$) versus
Distortion-only ($y$). Red: adversary at the design prior
(Distortion-only on its floors $0.2$, $0.3$, $0.4$). Blue: mismatched
prior.}
\label{fig:medical-dp-distortion}
\Description{A square scatter plot comparing privacy under DP protection on the horizontal axis with privacy under distortion protection on the vertical axis, both from 0 to about 0.8, with a dashed diagonal where the two are equal. Red dots, the matched-prior points, line up in three flat horizontal bands at vertical values 0.2, 0.3, and 0.4 and extend rightward to DP privacy near 0.6 to 0.7. The bands are flat, so the red points sit further below the diagonal as DP privacy grows. Blue crosses, the mismatched-prior points, form a large cloud in the lower-left, near the bottom and well below the diagonal, with vertical values mostly under 0.2 even where DP privacy reaches 0.4 to 0.6. So distortion privacy stays at the low floor values and drops under a mismatched prior, while DP privacy reaches much further right.}
\end{minipage}
\hfill
\begin{minipage}[t]{0.48\textwidth}
\centering
\includegraphics[width=0.75\linewidth]{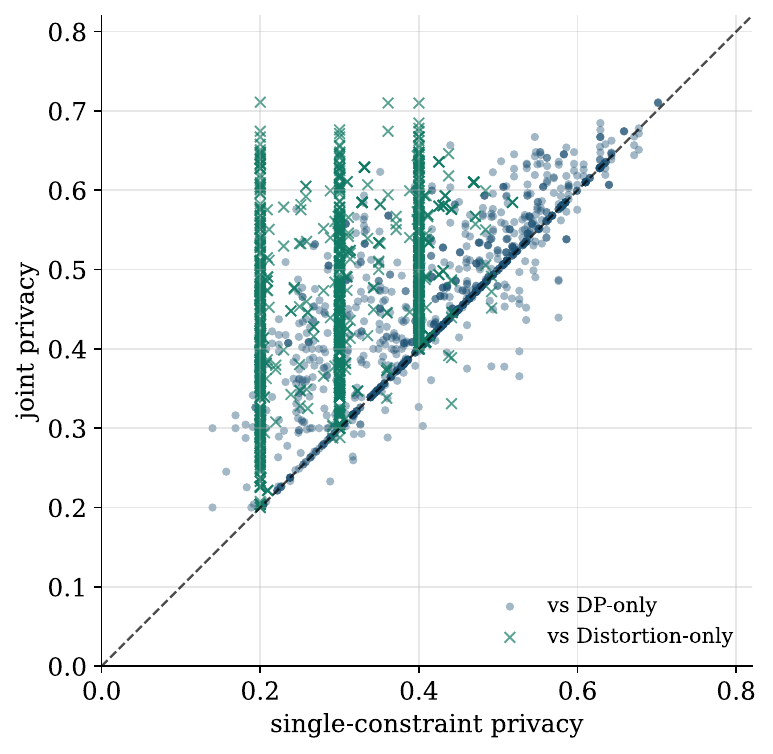}
\caption{Joint versus single-constraint privacy on the same
instances: green against Distortion-only (pinned at its floors), blue
against DP-only. On or above the diagonal, joint is at least as private.
The few points below are LP ties.}
\label{fig:medical-joint-single}
\Description{A square scatter plot with single-constraint privacy on the horizontal axis and joint privacy on the vertical axis, both 0 to about 0.8, with a dashed diagonal where the two are equal. Green crosses, the comparison versus Distortion-only, form three tight vertical stripes at horizontal values 0.2, 0.3, and 0.4 and rise far above the diagonal, reaching joint privacy of about 0.5 to 0.7. Faint blue-gray dots, the comparison versus DP-only, cluster in a band that follows the diagonal from about 0.2 to 0.65, sitting mostly on or slightly above it. Almost every marker lies on or above the diagonal, and only a few dots fall just below. So joint privacy stays close to DP-only and far above distortion-only wherever distortion sits at its floor.}
\end{minipage}
\end{figure*}

\subsection{Synthetic Studies: Validation and Constraint Tradeoff}
\label{sec:eval:bounds}
\label{sec:eval:tradeoff}

Theorem~\ref{thm:capped-posterior-growth} promises a lower bound on the
true Bayes error, so we test it where that error is computable exactly:
synthetic randomized-response mechanisms with known release
probabilities, for \(K\in\{10,20\}\), \(\varepsilon\in\{0.25,0.5,1.0\}\),
\(d_m=0.3\), and \(T=50\). We do not generate any text. A synthetic
instance is just categories, priors, distances, and release
probabilities. Both guarantees hold at every turn in every
setting (Figure~\ref{fig:cpg-validation}): the general bound decays to
the floor \(d_m\), and the
mechanism-specific count-based curve
(Corollary~\ref{cor:mechanism-specific-cpg}) tracks the empirical error
closely. Part of the gap is the extra privacy of this
particular mechanism
(details in Appendix~\ref{app:def-validation}).

On controlled synthetic instances ($K = 25$ categories as points on a
plane, point distance standing in for semantic distance, one Dirichlet
prior per user), the two constraints defend against
different adversaries. Calibrated to the same distance privacy,
Distortion-only costs the same utility as DP-only but is far more
exposed to re-identification (Bayes error $0.43$ to $0.61$ versus
$0.55$ to $0.88$, Figure~\ref{fig:privacy-utility-frontier}). The
reason: DP bounds the likelihood ratio for every prior.
A distortion floor caps exact-category accuracy only through the
scaled bound of Lemma~\ref{lem:dist-cap}, and only at the design prior.
Joint keeps both protections at DP's cost: the double shield. The
guarantee of Section~\ref{sec:cdist} composes this per-turn advantage
across a session (details in Appendix~\ref{app:def-tradeoff}).

\subsection{Cost of Local Optimality}
\label{sec:eval:tractability}

We measure what the sequential LP's local optimality costs on the real MedQA and
CaseHOLD instances. We hold both LPs to the
same cumulative $\varepsilon_T$-DP budget and compare them on small
candidate subsets, where the full-horizon optimum is still computable
(full protocol in Appendix~\ref{app:def-gap}).
Figure~\ref{fig:optimality-gap} shows the relative gap in utility cost: about
{$0.3\%$} at a tight budget ($\varepsilon_T = 0.5$), never above
{$5\%$} on any single instance, and about {$3\%$} as the budget loosens to
$\varepsilon_T = 2.5$. The loose-budget gap also overstates what a
deployment would see: there the full-horizon LP wins partly by being
more revealing.

\begin{table*}[t]
\centering
\caption{Main results. \textbf{Re-id}: Bayes-optimal adversary accuracy
(lower better, prior floor $0.20$). $\mathbb{E}[\mathrm{dist}]$:
semantic-distance privacy (higher better, ceiling about $0.61$).
\textbf{Bound}: guaranteed lower bound on the final Bayes error for every
session (see text). $\dagger$: only for sessions that answer all turns. Seq.\ LP rows also carry a $\dagger$ bound, at their floor.
For Local only and Generic the bound is exact ($1 - W_0$).
LP rows use oracle scores, except the row marked public-reference.
\textbf{Acc}: task accuracy over answered turns. \textbf{Turns}: answered
turns out of $5$. \textbf{Text}: Llama-3.2-3B text adversary (more in
Appendix~\ref{sec:appendix-exp:robustness}). Means over $240$ sessions,
$95\%$ margins $\le \pm0.06$. ``--'': not computed (release
likelihood not modeled), or nothing released.}
\label{tab:main-results}
\small
\setlength{\tabcolsep}{3.5pt}
\begin{tabular}{l cccccc c cccccc}
\toprule
& \multicolumn{6}{c}{\textbf{MedQA}} & & \multicolumn{6}{c}{\textbf{Legal (CaseHOLD)}} \\
\cmidrule(lr){2-7}\cmidrule(lr){9-14}
Mechanism
 & Re-id$\downarrow$ & $\mathbb{E}[\mathrm{dist}]\uparrow$ & Bound$\uparrow$ & Acc$\uparrow$ & Turns & Text$\downarrow$
 & & Re-id$\downarrow$ & $\mathbb{E}[\mathrm{dist}]\uparrow$ & Bound$\uparrow$ & Acc$\uparrow$ & Turns & Text$\downarrow$ \\
\midrule
No protection (raw) & -- & -- & -- & 0.99 & 5.0 & 0.93 & & -- & -- & -- & 0.95 & 5.0 & 0.79 \\
Redaction           & -- & -- & -- & 0.95 & 5.0 & 0.90 & & -- & -- & -- & 0.90 & 5.0 & 0.75 \\
Paraphrasing        & -- & -- & -- & 0.80 & 5.0 & 0.87 & & -- & -- & -- & 0.76 & 5.0 & 0.78 \\
Local only          & 0.20 & 0.61 & 0.80 & 0.63 & 5.0 & -- & & 0.20 & 0.60 & 0.80 & 0.58 & 5.0 & -- \\
Generic ($\varepsilon{=}0$) & 0.20 & 0.61 & 0.80 & 0.65 & 5.0 & 0.21 & & 0.20 & 0.60 & 0.80 & 0.61 & 5.0 & 0.21 \\
Distortion-only     & 0.38 & 0.45 & $0.58^\dagger$ & 0.70 & 4.0 & 0.42 & & 0.40 & 0.53 & $0.58^\dagger$ & 0.65 & 3.8 & 0.44 \\
DP-only             & 0.30 & 0.46 & 0.25 & 0.71 & 5.0 & 0.33 & & 0.32 & 0.55 & 0.25 & 0.67 & 5.0 & 0.35 \\
Seq.\ LP, floor $0.53$ & 0.30 & 0.53 & 0.40 & 0.71 & 5.0 & 0.31 & & 0.32 & 0.53 & 0.40 & 0.67 & 4.9 & 0.33 \\
Seq.\ LP, public-reference scores & 0.25 & 0.57 & 0.53 & 0.66 & 4.8 & 0.26 & & 0.28 & 0.56 & 0.53 & 0.61 & 4.6 & 0.29 \\
\textbf{Seq.\ LP (ours, oracle scores)} & 0.25 & 0.58 & 0.53 & 0.70 & 4.9 & 0.26 & & 0.28 & 0.57 & 0.53 & 0.66 & 4.7 & 0.29 \\
\bottomrule
\end{tabular}
\end{table*}

\subsection{Real-World Prompt Obfuscation}
\label{sec:eval:real}

\paragraph{Setup.}
We now evaluate the mechanisms end to end, with full candidate sets
and whole sessions. The
main experiment uses biomedical MedQA sessions, and
we repeat the same study on the legal CaseHOLD
domain in Appendix~\ref{app:legal-results}.
Under the uniform prior, blind guessing gives MAP accuracy $1/K = 0.20$. We
compare the mechanisms of Table~\ref{tab:main-results}, with
uniform-random and utility-only selection as reference points. For the
main comparison we match per-turn
budgets at $\varepsilon=0.5$ and a \emph{semantic-distance floor}
$d_m^{\mathrm{sem}}=0.58$, so the cumulative budget is $\varepsilon_T = 2.5$.
All LP mechanisms face the same totals: DP-only and Distortion-only use the
per-turn values directly. The sequential LP splits the same
$\varepsilon_T$ across turns with the allocation of
Section~\ref{sec:mech:sequential}, keeping the same floor at every turn. We
picked $\varepsilon = 0.5$ from the middle of the synthetic sweep
(Section~\ref{sec:eval:bounds}) and
$d_m^{\mathrm{sem}} = 0.58$ near the ceiling of about $0.61$, so the
distortion shield binds. Table~\ref{tab:distance}
(Appendix~\ref{app:deferred}) sweeps this floor. The distance between two
categories is the normalized cosine distance of their
\texttt{all-\allowbreak MiniLM-\allowbreak L6-\allowbreak v2} sentence
embeddings~\cite{DBLP:conf/emnlp/ReimersG19}. The Bound column has three parts. The DP budget gives
$D_T \ge 1 - g_\Gamma(W_0)$ for every prior, $0.25$ at the uniform prior. The per-session floor of
Lemma~\ref{lem:session-floor} gives $0.53$ for every single session
at the modeled prior, stopped or not, using the distance matrix
(Appendix~\ref{app:session-floor}). The floor gives $D_T \ge 0.58$ at
the modeled prior (Lemma~\ref{lem:dist-cap}) for sessions that answer all five turns. DP-only
carries only the first part. Distortion-only carries only the third: it has no
DP budget, so one release can move the posterior by any amount. The
sequential LP carries all three.

\begin{figure*}[t]
\centering
\includegraphics[width=\textwidth]{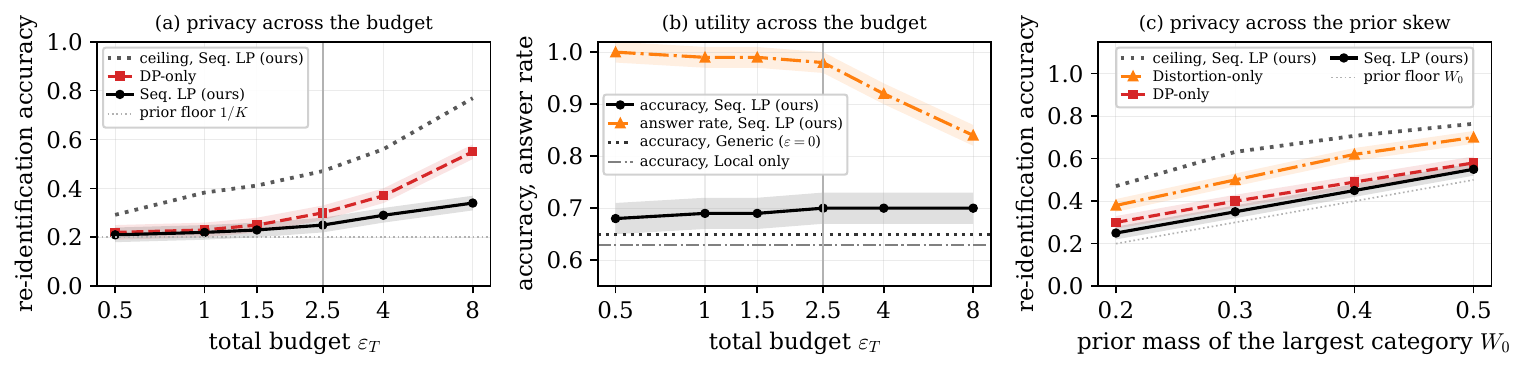}
\caption{Budget and prior sweeps on MedQA (bands: $95\%$ margins).
(a) Re-id across $\varepsilon_T$, with the ceiling certified for every
session (Lemma~\ref{lem:session-floor}, DP term) and the prior floor.
(b) Task accuracy and answer rate of the sequential LP, with the
leak-nothing baselines. The vertical line marks $\varepsilon_T = 2.5$.
(c) Re-id under skewed priors, with the prior floor $W_0$ and the
same ceiling.}
\label{fig:budget-prior}
\Description{Three panels. Left: budget on a log axis from 0.5 to 8; the sequential LP re-identification curve rises slowly from 0.21 to 0.34, DP-only runs above it from 0.22 to 0.55, a dotted ceiling rises from 0.29 to 0.77. Middle: the accuracy curve rises from about 0.68 to 0.70 and then stays flat; the answer rate falls from 1 to about 0.84; two horizontal reference lines sit near 0.65 and 0.63. Right: four prior settings on the horizontal axis; three re-identification lines start together near 0.2 to 0.4 and separate, the sequential LP line hugging the dotted prior-floor diagonal, DP-only above it, Distortion-only rising steeply to about 0.7, all under a dotted ceiling that rises from 0.47 to 0.76.}
\end{figure*}

\paragraph{Medical-Domain Results.}
Figure~\ref{fig:medical-dp-distortion} shows why a distortion floor
alone is not enough. It zooms in from whole sessions to single-turn LP
instances built from the real per-turn cost matrices (the whole-session
results return in Table~\ref{tab:main-results}). When the adversary uses
the prior the mechanism was designed for (red), the distortion floor
does its job. When its prior differs (blue), Distortion-only's
re-identification privacy collapses below the diagonal, while DP-only
barely moves: the floor is enforced at the design prior, but DP's
likelihood-ratio bound holds for every prior. Distortion adds the other
half (Table~\ref{tab:distance}): a semantic-distance floor that can be
set and guaranteed, which by Lemma~\ref{lem:dist-cap} is also a
re-identification floor at the modeled prior. Figure~\ref{fig:budget-prior}(c)
shows the whole-session version of the first effect.

Figure~\ref{fig:medical-joint-single} plots the joint per-turn LP's
privacy against the single-constraint mechanisms' on the same instances
(above the diagonal, joint is more private). Joint is far more private
than Distortion-only, whose privacy equals its floor (green columns), and
about as private as DP-only, while adding the semantic-distance floor
and the sequence-level guarantee.

Table~\ref{tab:main-results} gives the main numbers. The sequential
LP holds re-identification accuracy at $0.25$, close to
the prior floor of $0.20$. The gap
to DP-only ($0.30$) is significant: $0.05$ lower on the
same sessions, with the $95\%$ confidence interval below zero. It
also keeps high distance privacy, $\mathbb{E}[\mathrm{dist}]=0.58$, close to the
ceiling of about $0.61$ and far above the $0.46$ that DP-only reaches
as a side effect. Distortion-only has no
all-session bound. It stops $40\%$ of sessions, and the stopped
sessions sit at revealing posteriors (smallest per-session Bayes error
$0.03$). The sequential LP's smallest is $0.60$, above its
per-session floor.
Two reference mechanisms put the floor in context. Uniform-random selection
ignores the secret, so it sits at the floor
($0.20$), but its answers are worse: task accuracy $0.62$,
versus our $0.70$. Utility-only selection answers better
($0.90$) but leaks (re-id $0.93$): without the constraints,
the extra accuracy costs privacy.

\paragraph{Utility, Baselines, and Early Stopping.}
Utility has two parts: how good the answered turns are, and how many turns
get answered. The two leak-nothing baselines show where utility starts.
The local model alone answers $0.63$ of the questions, and the
generic mechanism, which always sends the best secret-independent
candidate, reaches $0.65$. On answered turns, task accuracy is
$0.70$ for the sequential LP, against $0.99$ for raw prompts,
$0.71$ for DP-only, and $0.80$ for paraphrasing. The external
call with a secret-independent prompt adds $2$ points over the local
model, and the sequential LP $5$ more (paired $95\%$ interval
above zero). A release
helps a user more than a secret-independent one only if it depends on
the secret, and then the adversary learns from it
(Lemma~\ref{lem:utility-leakage}, Appendix~\ref{app:utility-leakage}).
DP-only's $1$ extra point (within noise) comes with its
higher re-identification.
The generic mechanism is the sequential LP with a zero budget. A
looser floor moves the LP away from it under a bound.
Against raw prompts the LP loses $29$ points, $9$ of them to
the pool (Utility-only reaches $0.90$), whose candidates answer
questions like the user's. For the sequential LP stopping is rare: the DP
constraint keeps the posterior diffuse, so the per-turn floor stays
feasible. It stops $8\%$ of MedQA
sessions before the last turn, answering $4.9$ of $5$ turns on average. On the
harder legal domain it stops $14\%$ of sessions ($4.7$ of $5$ turns).
With stopped turns answered by the local model, accuracy over all
five turns is $0.70$ ($0.66$ on CaseHOLD), against
$0.65$ ($0.61$) for the generic release.
Distortion-only is different. Without DP, one revealing draw can
collapse the posterior, and no candidate can then meet the floor, so it
stops $40\%$ of MedQA sessions and $46\%$ of legal sessions.
The stop also flags privacy-sensitive
sessions, which DP-only never does.

The text adversary tests the guarantee end to end. Because the candidate sets
are public and secret-independent, the released text carries category evidence
only through which candidate the mechanism selects, so no reader of the
released prompts should beat the Bayes-optimal re-identification adversary
beyond sampling noise.
The numbers agree: against the sequential LP the text adversary reaches
$0.26$ on MedQA, at its re-identification level ($0.25$) and far below
its $0.93$ on raw prompts. The same holds for DP-only
($0.33$, at its re-identification level $0.30$) and
Distortion-only ($0.42$ at $0.38$).

Table~\ref{tab:distance} isolates the distortion shield by sweeping the per-turn
semantic-distance floor $d_m^{\mathrm{sem}}$ from the setup above.
Distortion-only tracks its floor at the
lower settings ($0.16$ at $d_m^{\mathrm{sem}}=0.15$, $0.46$ at $0.45$).
At the highest floor it stops $40\%$ of sessions, and stopped sessions
freeze at revealing posteriors (mean distance error $0.23$), so its
all-session mean falls to $0.45$. The sequential LP follows its
floor. At $0.53$ it matches DP-only's Re-id and accuracy
(Table~\ref{tab:main-results}) with a distance error of $0.53$
against $0.46$.

\paragraph{Oracle Versus Public-Reference Scores.}
{\sloppy
With public-reference scores Re-id and the bound are unchanged
(Re-id $0.25$, bound $0.53$, $\mathbb{E}[\mathrm{dist}]$ $0.57$ against $0.58$): the
guarantee does not depend on the cost table. Task accuracy is
$0.66$, against $0.70$ with oracle scores, $0.63$ for the
local model and $0.62$ for the generic mechanism with
public-reference scores, and stopping rises to $10\%$. Public
scores know the user's category but not the
user's question, so they cannot find the candidates that answer it.
So $0.66$ is what a real client can reach. The oracle rows use
gold answers, so they are only an upper bound.\par}

\paragraph{Privacy and Utility Across the Budget.}
Figure~\ref{fig:budget-prior}(a) and (b) sweep the total budget
$\varepsilon_T$ from $0.5$ to $8$ with the floor fixed. Up to
$\varepsilon_T = 2.5$ the sequential LP's Re-id stays within $0.05$
of the prior floor, with at most $8\%$ stops. Beyond that it climbs
to $0.29$ and $0.34$ at $\varepsilon_T = 4$ and $8$, and stops
rise to $15\%$ and $30\%$. Accuracy stays at $0.70$.
With little DP left it behaves more like Distortion-only.
DP-only climbs faster, from
$0.22$ at $\varepsilon_T = 0.5$ to $0.30$ at $2.5$ and
$0.55$ at $8$, with accuracy $0.69$ to $0.79$.
DP-only's bound $1 - g_\Gamma(W_0)$ falls to $0.07$ at
$\varepsilon_T = 4$. The sequential LP's Re-id stays below its certified
ceiling at every budget (Figure~\ref{fig:budget-prior}(a)).
CaseHOLD follows the same shape (Table~\ref{tab:budget-curve},
Appendix~\ref{app:deferred}).

\paragraph{Skewed Priors.}
Figure~\ref{fig:budget-prior}(c) replaces the uniform prior by priors
with $W_0 = 0.3$, $0.4$, $0.5$ on one category, for the LP, the
adversary, and the metrics (sessions are reweighted,
Appendix~\ref{app:deferred}). The floor must stay below the semantic-distance ceiling at that prior,
which falls as $W_0$ grows. We set it to $0.95$ times that ceiling,
as $0.58$ is at the uniform prior (Table~\ref{tab:prior-sweep}). The sequential LP tracks the prior floor: Re-id $0.35$,
$0.45$, $0.55$ at $W_0 = 0.3$, $0.4$, $0.5$, about
$0.05$ above the adversary's prior success, with accuracy rising ($0.73$ to $0.79$). The DP part of the bound weakens as
Theorem~\ref{thm:capped-posterior-growth} predicts,
$1 - g_\Gamma(W_0) = 0.16$, $0.11$, $0.08$. Distortion-only degrades
fastest (Re-id $0.50$, $0.62$, $0.70$): its floor is
enforced at the posterior but gives no likelihood-ratio bound, so a
skewed prior exposes it.

\paragraph{Candidate Sets.}
Figure~\ref{fig:ablation-grid} (Appendix~\ref{app:deferred}) varies
the per-turn set size $M$ over $\{25, 50, 100, 200\}$ and the pool
size over $\{500, 1{,}000, 2{,}000\}$ on MedQA. Re-identification is
$0.25$ to $0.26$ in every cell. The DP and floor
constraints hold whatever the set contains, and the LP enforces the floor on
every answered turn in every cell. Smaller sets stop more sessions
early: from $8\%$ at the main setting to $20\%$ at
$M = 25$ and $11\%$ at a pool of $500$. The set changes
which releases the LP picks, and so the beliefs that later turns start
from. Accuracy on answered turns moves by at most $2$ points, as
expected near the prior floor. Coverage falls.
The best cosine similarity between the private question
and any candidate in the set is $0.72$ at the main setting,
$0.67$ at $M = 25$, and $0.68$ at a pool of $500$.

\paragraph{Finer Secrets.}
We repeat the MedQA study with $K = 10$ subspecialties, two per
specialty, on $480$ sessions from the same labeled items (same floor, one
release seed, Appendix~\ref{sec:appendix-exp:datasets}).
The prior floor is now $0.10$. The sequential LP reaches Re-id
$0.13$ and text-adversary accuracy $0.14$, with
$\mathbb{E}[\mathrm{dist}] = 0.60$, task accuracy $0.66$ and
$4.7$ answered turns (Table~\ref{tab:k10-results},
Appendix~\ref{app:deferred}). DP-only reaches $0.21$ and
Distortion-only $0.30$. The DP part of the bound improves with
$K$, $1 - g_\Gamma(W_0) = 0.42$ at $W_0 = 0.1$, and the per-session
floor is $0.53$. Accuracy is $4$ points below $K = 5$: a
secret-independent release now fits one user in ten. The per-turn LP solves in
$40$\,ms against $15$\,ms at $K = 5$. A whole turn on the
client, without the model calls, takes $0.12$\,s against
$0.08$\,s (Appendix~\ref{sec:appendix-exp:lp}).

\paragraph{Cost and Task Accuracy.}
On answered turns the integrator is right $93\%$ of the time when
the released candidate had cost $0$. At cost $1$ it is right $62\%$
of the time, the local model's level (session-level correlation $-0.30$,
Appendix~\ref{app:deferred}). A lower LP cost does buy accuracy, but a
cost-$1$ turn is not lost: it keeps the local model's accuracy.

\paragraph{Legal-Domain Replication.}
The legal columns of Tables~\ref{tab:main-results} and~\ref{tab:distance}
and Appendix~\ref{app:legal-results} give the CaseHOLD results, and the
pattern repeats. One difference
from MedQA: the gap to DP-only ($0.32$) is within noise
($0.04$ lower on the same sessions, the $95\%$ confidence interval
includes zero). The stop fires in $14\%$ of sessions on this harder
domain, and public-reference scores cost $5$ points of accuracy. In
the distance sweep Distortion-only falls to $0.53$ at the largest
floor, where it stops $46\%$ of sessions.

\paragraph{Ablation.}
Ablating the sequential LP's two ingredients
(Appendix~\ref{app:def-ablation}) shows that posterior updating matters
most. In this ablation the mechanism stops tracking the adversary: it
keeps defending at the starting prior, while the adversary keeps
updating after every release. Re-identification accuracy then
rises from $0.25$ to $0.34$ on MedQA and from
$0.28$ to $0.36$ on CaseHOLD. The optimized budget
split leaves privacy and accuracy within noise of the uniform split
(re-id $0.25$ versus $0.26$ on MedQA, accuracy $0.70$
for both). By design its predicted cost is never higher.

\paragraph{Summary.}
The sequential LP keeps track of what the adversary has learned,
holds the adversary's expected error at or above the floor at every turn, and
stops when it cannot.
On real data it keeps re-identification near the prior
floor ($0.25$ on MedQA, $0.28$ on CaseHOLD), keeps
semantic-distance privacy high, and carries the full sequence-level
guarantee. It does so at about DP-only's accuracy. Each single-constraint
baseline misses at least one of these. A release can be more useful
than the generic one only by leaking
(Lemma~\ref{lem:utility-leakage}). Near the prior floor the sequential LP
is about $5$ points of accuracy above it. At a looser floor it reaches DP-only's
accuracy and Re-id, on MedQA with more distance privacy ($0.53$ against
$0.46$). Privacy does not
depend on the size of the candidate set or the pool. The stop rate does. The
text adversaries land at each mechanism's re-identification level, so
what we prove and what we measure coincide.

\section{Discussion and Limitations}
\label{sec:discussion}

\paragraph{What the Guarantee Says.}
One-shot rewriting, or protecting each turn in isolation, does
not bound what the whole sequence reveals. The capped posterior growth guarantee
provides a conservative lower bound on the deployed sequential LP's
final Bayes error.
As classical privacy results show, no mechanism can preserve
both utility and privacy for arbitrary priors~\cite{kifer2011nofreelunch},
so our guarantees are conditional on the modeled
secret space, prior, mechanism, output space, and the discrete
metric used in the main theorem. Within these assumptions, and because
the candidate sets are public and secret-independent, the guarantee
covers what any observer of the released prompts can infer about the
secret. Its DP part holds for every prior.

\paragraph{What the Guarantee Does Not Say.}
Side information about the user, from an account, a device, or earlier
conversations, is outside the model. So is private context the
user sends to the LLM outside the mechanism. The secret is one
attribute with $K$ values fixed in advance, or the mechanism does not
apply. Several correlated attributes (a
diagnosis, an age, an employer) would form one secret over their
product space, which we have not evaluated. Secrets that change
during a session~\cite{shokri2017privacygames} are out of scope. Our
benchmarks measure \emph{topic} inference: whether an adversary can tell
that a session is about oncology, not whether a person has cancer.

\paragraph{Deployment.}
Offline, the operator fixes the protected attribute and its $K$
values, the prior (from statistics or a cautious assumption), the
privacy targets $\varepsilon_T$ and $\delta$, the
horizon $T$, and the floor. It builds the pool from public question
banks, scores it with public data, and runs the budget allocation once.
Online, the trusted client holds the pool, a small embedding model, an
LP solver, and a 7B local model. Each turn it assembles the candidate
set, solves one LP, calls the external LLM, and composes the answer locally. The
LP adds milliseconds to a turn dominated by the two model calls, and
the pool takes a few megabytes. A stop reveals nothing within the model
but is observable (Section~\ref{sec:mech:sequential}). Our evaluation
caches the external answer to every pool entry. A small static pool
could ship these answers and release nothing.

\paragraph{Pools for Open-Ended Use.}
Our pools cover one domain each. An open-ended assistant needs a pool
that covers its question space. Public question banks, forums, and
documentation are sources. An update reruns the offline steps, reads no
user's prompt, and keeps the guarantee
(Appendix~\ref{sec:appendix-exp:candidates}).
In our ablation a pool four times smaller raises stops from $8\%$
to $11\%$ at about the same accuracy. How large an open-domain pool
must be is open.
With no close candidate, privacy still holds but
utility drops (Section~\ref{sec:eval:real}). Checking coverage would
mean reading $q_t$, which needs its own privacy analysis.

\paragraph{Interactive Sessions.}
The model treats the private prompts as a fixed list. Real sessions are
interactive: the next question depends on the last answer. The
mechanism applies turn by turn there too, since it reads only the
released history, but our evaluation does not cover it. For an unknown
horizon, cumulative DP, Theorem~\ref{thm:capped-posterior-growth}, and
the per-session floor hold for every prefix, but the budget allocation
needs $T$. The provider may link later sessions of the same user, so
sessions about the same secret must continue the posterior and the
budget accounting.

\paragraph{Larger Secret Spaces.}
The guarantee holds for any finite $K$, and its DP term improves with
$K$ (Section~\ref{sec:cdist:alloc}). Three things scale worse. The
per-turn LP has $K^2 M$ DP constraints ($2{,}500$ at $K = 5$, about
$10^{10}$ at $K = 10{,}000$). At fixed $M$, finer categories leave fewer
candidates per category, so utility falls. Structured secrets,
such as a hierarchy of categories, would allow metric DP and smaller
LPs, which we have not developed.

\paragraph{Embedding Choice and Baselines.}
The semantic distance, the floor, and the assembly rule depend on the
embedding model. Lemma~\ref{lem:dist-cap} keeps the guarantee for any
enforced floor, but the numbers would change. We have not measured
this. We also do not compare with dummy-query
tools~\cite{DBLP:conf/ccs/GervaisSSCL14}, which hide the real query
among fake ones at the cost of extra calls. A fair comparison needs a
common threat model.

\paragraph{Safety in Sensitive Domains.}
The mechanism sends a question close to the user's, not the user's
question, so details that decide a treatment or a legal outcome can be
lost. Our metric scores correctness, not how bad a wrong answer is.
A deployment should show the user the released prompt and not be used
where a wrong answer is dangerous (see the Ethics section).

\section{Conclusion}

Prompt privacy in LLM systems is inherently sequential: a
user's secret may remain implicit in any single
prompt, yet become apparent after several related prompts.
This paper introduced fixed-secret sequential obfuscation as
the abstract problem behind this risk, characterized the globally optimal
mechanism as an exact but exponential full-horizon LP, and derived a
practical sequential LP that updates the adversary's posterior turn by
turn.

Because per-turn Bayes-error guarantees do not compose
additively, we proved a capped posterior growth theorem:
DP bounds how fast the adversary's confidence can grow, and the
per-turn Bayes-error constraint caps how high it can get.
On biomedical and legal tasks, the sequential LP drives the strongest
possible adversary to or near the prior floor, keeps
semantic-distance privacy high at the same time, and stops
rather than leaks when it cannot protect the next turn. All of this
comes at about DP-only's accuracy. These findings support a
sequence-level view of prompt privacy: effective defenses
must account for how evidence accumulates over a
session, not only how individual prompts are rewritten.

\appendix

\begin{acks}
This work has been partly supported by the Research Center for Trustworthy AI
(\url{https://rc-trust.ai}), one of the Research Alliance centers within the
\url{https://uaruhr.de}.
\end{acks}

\begin{ethics}
This work raises no human-subjects concerns. All experiments use
public benchmarks (MedQA-USMLE and CaseHOLD), we collect no new data
or personal information, and the ``secrets'' are coarse topic labels,
not attributes of real people. No IRB or ethics-panel review was
required.

The work is defensive: it reduces what a sequence of prompts reveals
about a user's secret, a leakage recent user studies show is
real~\cite{zufferey2025aidevil,malki2025hoovered}. Our adversaries
only reproduce inference abilities documented in prior
work~\cite{staab2024beyond,lukas2023pii} and run only on public data,
so they add no new offensive capability.

We are careful not to overstate protection. The guarantee holds for the
modeled secret space and prior, and it needs the candidate sets to be
public and secret-independent: a deployment that builds candidates from
the user's private prompts would leak through the text itself, which
the guarantee does not bound (Section~\ref{sec:eval:real}). Side
information about the user is also not covered. We state this so the
mechanism is not mistaken for unconditional end-to-end privacy.

The mechanism changes the question the LLM answers. In healthcare and
legal settings this can remove details that matter and produce an
answer that is wrong for the user's real situation. Our evaluation
measures correctness on multiple-choice benchmarks, not the harm of a
wrong answer. A deployment must show the change to the
user and must not be used where a wrong answer can cause harm
(Section~\ref{sec:discussion}).
\end{ethics}

\begin{openscience}
We release our code under an open-source license as a public artifact of this
paper.\footnote{\url{https://github.com/trusthlt/multi-turn-privacy-games}} All datasets and models used in our experiments are public.
\end{openscience}

\begin{ai}
We used AI-based writing assistants for grammar, punctuation, and spelling corrections. Our experiments also use AI models, all described in Section~\ref{sec:expsetup} and Appendix~\ref{sec:appendix-exp}. A language model writes the candidate prompts, an external language model answers the released prompts to score utility, and the adversaries are an NLI classifier and Llama-3 models. An embedding model measures semantic distance. 
The research contributions (problem formulation, mechanisms, theorems and proofs, experiments, and analysis) are our own. We manually checked the output of every AI-based tool and take full responsibility for its accuracy, originality, and integrity, and for the paper as a whole.
\end{ai}

\bibliographystyle{ACM-Reference-Format}
\bibliography{main}

\input{appendix}

\end{document}

%% file: appendix.tex
\section{Full Proofs and Deferred Derivations}
\label{sec:appendix-proofs}

\subsection{Per-Turn LP Equivalence}
\label{app:per-turn-lp}

\begin{theorem}[Per-turn LP equivalence]
\label{thm:appendix-perturn-equiv}
Fix a turn $t$ and a realized history $o_{<t}$. The user's
per-turn Stackelberg problem with posterior
$\pi_t = \pi_t(\cdot \mid o_{<t})$, mechanism
$p_t(o_t \mid s)$, DP budget $\varepsilon_t$, and distortion
target $d_m^{(t)}$ admits the same optimal mechanism
$p_t^\star$ as the one-shot LP of user-centric privacy
games~\cite{shokri2015privacy} under the substitutions
$\pi \mapsto \pi_t$, $p \mapsto p_t$,
$\varepsilon \mapsto \varepsilon_t$,
$d_m \mapsto d_m^{(t)}$.
\end{theorem}

\begin{proof}
\emph{Step 1 (best-responding adversary).} For any fixed
mechanism $p_t$ and release $o_t$ with positive
marginal
\[
m(o_t) := \sum_s \pi_t(s)\, p_t(o_t \mid s),
\]
the adversary's posterior is
$\Pr(S = s \mid o_t) = \pi_t(s)\, p_t(o_t \mid s) / m(o_t)$,
so its expected distortion under estimate $\hat{s}$ is
\[
\mathbb{E}_{S}\!\left[d(\hat{s}, S) \mid o_t\right]
\;=\;
\frac{1}{m(o_t)} \sum_s \pi_t(s)\, p_t(o_t \mid s)\,
d(\hat{s}, s).
\]
The optimal adversary picks
$\hat{s}_t^\star(o_t) \in \arg\min_{\hat{s} \in \mathcal{S}}
\mathbb{E}_{S}[d(\hat{s}, S) \mid o_t]$. Since $\mathcal{S}$ is
finite a minimizer exists, so no randomization over
estimates is needed.

\emph{Step 2 (user objective).} The user's marginal
expected distortion against this best-responding adversary
is
\begin{align*}
\mathbb{E}_{S, O_t}\!\left[d(\hat{s}_t^\star(O_t), S)\right]
&= \sum_{o_t} m(o_t)\, \min_{\hat{s} \in \mathcal{S}}
\mathbb{E}_{S}[d(\hat{s}, S) \mid o_t] \\
&= \sum_{o_t} \min_{\hat{s} \in \mathcal{S}}
\sum_s \pi_t(s)\, p_t(o_t \mid s)\, d(\hat{s}, s),
\end{align*}
where the second equality clears the $1/m(o_t)$ factor.
The user requires this quantity to be at least
$d_m^{(t)}$:
\begin{equation}
\sum_{o_t} \min_{\hat{s} \in \mathcal{S}}
\sum_s \pi_t(s)\, p_t(o_t \mid s)\, d(\hat{s}, s)
\;\ge\; d_m^{(t)}.
\label{eq:appendix-distortion-min}
\end{equation}

\emph{Step 3 (LP linearization).} The minimum over
$\hat{s}$ in \eqref{eq:appendix-distortion-min} is
nonlinear in $p_t$. Introduce auxiliary variables
$\{x_t(o_t) \ge 0\}_{o_t \in \mathcal{O}}$ and replace
\eqref{eq:appendix-distortion-min} by
\begin{align}
\sum_s \pi_t(s)\, p_t(o_t \mid s)\, d(\hat{s}, s)
&\;\ge\; x_t(o_t),
\quad \forall o_t, \hat{s},
\label{eq:appendix-xupper} \\
\sum_{o_t} x_t(o_t) &\;\ge\; d_m^{(t)}.
\label{eq:appendix-xsum}
\end{align}
We claim \eqref{eq:appendix-xupper} and \eqref{eq:appendix-xsum}
and \eqref{eq:appendix-distortion-min} define the same set
of feasible $p_t$. ($\Rightarrow$) Constraint
\eqref{eq:appendix-xupper} implies
$x_t(o_t) \le \min_{\hat{s}} \sum_s \pi_t(s)\, p_t(o_t \mid s)\,
d(\hat{s}, s)$ for every $o_t$, hence
\[
\sum_{o_t} \min_{\hat{s}}
\sum_s \pi_t(s)\, p_t(o_t \mid s)\, d(\hat{s}, s)
\ge \sum_{o_t} x_t(o_t) \ge d_m^{(t)}.
\]
($\Leftarrow$) If $p_t$ satisfies
\eqref{eq:appendix-distortion-min}, set
$x_t(o_t) = \min_{\hat{s}} \sum_s \pi_t(s)\, p_t(o_t \mid s)\,
d(\hat{s}, s)$. This $x_t$ satisfies
\eqref{eq:appendix-xupper} and \eqref{eq:appendix-xsum} by
construction.

\emph{Step 4 (assemble).} Combining the LP relaxation
\eqref{eq:appendix-xupper} and \eqref{eq:appendix-xsum} with
the DP constraint
$p_t(o_t \mid s) \le e^{\varepsilon_t}
p_t(o_t \mid s')$ for all $s, s', o_t$, the simplex
constraints $\sum_{o_t} p_t(o_t \mid s) = 1$ and
$p_t(o_t \mid s) \ge 0$, and the linear objective
$\sum_{s, o_t} \pi_t(s)\, p_t(o_t \mid s)\, c(o_t, s)$
yields the per-turn LP of
Section~\ref{sec:mech:perturn}. The structure is identical
to the Shokri one-shot LP under the substitutions
$\pi \mapsto \pi_t$, $p \mapsto p_t$,
$\varepsilon \mapsto \varepsilon_t$,
$d_m \mapsto d_m^{(t)}$.
\end{proof}

\subsection{Full-Horizon LP Equivalence}
\label{app:full-horizon-lp}

We show that the full-horizon LP over joint distributions
$r(o_{1:T} \mid s)$ is globally optimal over the class of
causal $T$-turn policies.

\paragraph{Direction 1: Causal Policy $\to$ Joint Sequence
Distribution.} Given a causal policy
$p_t(o_t \mid s, o_{<t})$, define
\[
r(o_{1:T} \mid s) \;=\; \prod_{t=1}^{T} p_t(o_t \mid s, o_{<t}).
\]
Each $p_t(\cdot \mid s, o_{<t})$ is a probability distribution
over $\mathcal{O}$, so $r(o_{1:T} \mid s) \ge 0$ and
\[
\sum_{o_{1:T}} r(o_{1:T} \mid s)
\;=\;
\prod_{t=1}^{T} \sum_{o_t} p_t(o_t \mid s, o_{<t})
\;=\; 1.
\]
The expected cumulative utility cost becomes
\[
\mathbb{E}_{S, O_{1:T}}\!\left[\sum_{t=1}^{T} c(O_t, S)\right]
\;=\;
\sum_{s, o_{1:T}} \pi(s)\, r(o_{1:T} \mid s)
\sum_{t=1}^{T} c(o_t, s),
\]
which is linear in $r$. The cumulative DP constraint
$p(o_{1:T} \mid s) \le e^{\varepsilon_T}
p(o_{1:T} \mid s')$ is linear in $r$ by construction. The
cumulative distortion target uses the same auxiliary-variable
trick as in Appendix~\ref{app:per-turn-lp}, applied at the
sequence level: introduce $x(o_{1:T}) \ge 0$ with
\[
\sum_s \pi(s)\, r(o_{1:T} \mid s)\, d(\hat{s}, s) \ge x(o_{1:T})
\quad \text{for all } o_{1:T}, \hat{s},
\]
and $\sum_{o_{1:T}} x(o_{1:T}) \ge d_m^{(T)}$.

\paragraph{Direction 2: Joint Sequence Distribution $\to$ Causal
Policy.} Given any feasible $r(o_{1:T} \mid s)$, define
marginals
\[
r(o_{1:t} \mid s)
\;=\; \sum_{o_{t+1:T}} r(o_{1:T} \mid s),
\quad
r(o_{<t} \mid s) = \sum_{o_t} r(o_{1:t} \mid s).
\]
For histories with $r(o_{<t} \mid s) > 0$, set
\[
p_t(o_t \mid s, o_{<t})
\;=\;
\frac{r(o_{1:t} \mid s)}{r(o_{<t} \mid s)},
\]
for zero-probability histories define
$p_t(\cdot \mid s, o_{<t})$ arbitrarily. Induction on $t$
gives
\[
\prod_{t=1}^{T} p_t(o_t \mid s, o_{<t})
\;=\;
r(o_{1:T} \mid s)
\]
on the support of $r$. The arbitrary choice on
zero-probability histories does not change the joint
distribution.

\paragraph{Conclusion.} The two directions show that the
feasible sets of causal policies and joint distributions
coincide once translated through these maps, and the
objective values agree. Hence the full-horizon LP achieves
the global optimum over all causal $T$-turn policies under
cumulative DP and cumulative distortion. \qed

\subsection{Proof of Theorem~\ref{thm:capped-posterior-growth} (Capped
Posterior Growth)}
\label{app:thm-cpg}

We first derive a one-step growth-and-cap recursion for the adversary's expected
MAP success, then unroll it. Fix a reached history $o_{<t}$, and recall
\[
V_t(o_{<t}) = \max_s \pi_t(s \mid o_{<t}),
\]
the adversary's MAP success probability before the turn-$t$ release. After
observing an output $o_t$, Bayes' rule gives
\[
\pi_{t+1}(s \mid o_{1:t})
= \frac{\pi_t(s \mid o_{<t})\, p_t(o_t \mid s, o_{<t})}
       {\sum_{s'} \pi_t(s' \mid o_{<t})\, p_t(o_t \mid s', o_{<t})}.
\]
DP, $p_t(o_t \mid s, o_{<t}) \le e^{\varepsilon_t}
p_t(o_t \mid s', o_{<t})$, with
$\gamma_t = e^{\varepsilon_t}$, implies
$p_t(o_t \mid s', o_{<t}) \ge \gamma_t^{-1} p_t(o_t \mid s, o_{<t})$ for every
$s, s'$. Keeping the $s'=s$ term of the denominator exactly and lower-bounding
each $s'\neq s$ term gives
\[
\begin{aligned}
& \sum_{s'} \pi_t(s' \mid o_{<t})\, p_t(o_t \mid s', o_{<t}) \\
&\quad \ge\; p_t(o_t \mid s, o_{<t})
\Big[\pi_t(s\mid o_{<t}) + \gamma_t^{-1}\big(1-\pi_t(s\mid o_{<t})\big)\Big].
\end{aligned}
\]
Writing $v=\pi_t(s\mid o_{<t})$ and substituting into Bayes' rule gives the
pointwise \emph{odds-growth} bound
\[
\begin{aligned}
\pi_{t+1}(s \mid o_{1:t})
&\;\le\;
\frac{v}{v+\gamma_t^{-1}(1-v)}
=\frac{\gamma_t v}{1-v+\gamma_t v}\\
&= g_{\gamma_t}\!\big(\pi_t(s\mid o_{<t})\big),
\end{aligned}
\]
i.e.\ DP multiplies the \emph{odds} of each secret by at most $\gamma_t$.
Since $g_{\gamma_t}$ is nondecreasing, taking the maximum over $s$ gives, for
every output,
\[
V_{t+1}(o_{1:t}) = \max_s \pi_{t+1}(s \mid o_{1:t})
\;\le\; g_{\gamma_t}\!\big(V_t(o_{<t})\big).
\]
The map $g_{\gamma_t}$ is concave on $[0,1]$ (its second derivative is
$-2\gamma_t(\gamma_t-1)\,(1+(\gamma_t-1)v)^{-3}\le 0$). Averaging over
$O_t\mid O_{<t}$ and then applying Jensen's inequality over $O_{<t}$,
\[
\begin{aligned}
W_t = \mathbb{E}_{O_{1:t}}[V_{t+1}(O_{1:t})]
&\;\le\; \mathbb{E}_{O_{<t}}\!\big[g_{\gamma_t}(V_t)\big]\\
&\;\le\; g_{\gamma_t}\!\big(\mathbb{E}_{O_{<t}}[V_t]\big)
= g_{\gamma_t}(W_{t-1}).
\end{aligned}
\]
This is the growth part: DP limits how much expected MAP success can rise
in one turn, through the saturating odds map rather than a raw product.

The per-turn Bayes-error constraint~\eqref{eq:cap} gives the cap. Since
\[
\mathbb{E}_{O_t}\!\bigl[\, \bigl(1 - \max_s \pi_{t+1}(s \mid O_{1:t})\bigr) \mid O_{<t} = o_{<t} \bigr]
\;\ge\; d_m^{(t)}
\]
at every reached history, equivalently
$\mathbb{E}_{O_t}[V_{t+1}(O_{1:t}) \mid O_{<t} = o_{<t}] \le 1 - d_m^{(t)}$. Averaging
over $O_{<t}$ gives $W_t \le 1 - d_m^{(t)}$. Combining the growth bound and the
cap gives the one-step recursion
\[
W_t \;\le\; \min\{\, g_{\gamma_t}(W_{t-1}),\; 1 - d_m^{(t)} \,\}.
\]
It remains to unroll this. A direct computation shows the odds maps compose,
$g_{\alpha}\circ g_{\beta} = g_{\alpha\beta}$, so applying only the growth part
from turn $1$ to $T$,
\[
W_T \;\le\; g_{\Gamma_{1:T}}(W_0).
\]
Alternatively, fix any turn $\tau$. The cap at $\tau$ gives
$W_\tau \le 1 - d_m^{(\tau)}$, and composing the growth maps over turns
$\tau+1, \ldots, T$ gives
\[
W_T \;\le\; g_{\Gamma_{\tau+1:T}}\!\left(1 - d_m^{(\tau)}\right).
\]
This holds for every $\tau$, and $g_{\Gamma}(v) \le 1$ automatically.
Combining the bounds,
\[
W_T \;\le\; \min\!\left\{\,
g_{\Gamma_{1:T}}(W_0),\;
\min_{1 \le \tau \le T} g_{\Gamma_{\tau+1:T}}\!\left(1 - d_m^{(\tau)}\right) \,\right\}.
\]
Since the best MAP adversary succeeds with probability $W_T$, the final Bayes
error is $D_T = 1 - W_T$, and substituting the bound on $W_T$ gives the claimed
lower bound on $D_T$. \qed

Written out, the bound~\eqref{eq:cpg-bound} reads
\[
\begin{aligned}
D_T \;\ge\; 1 - \min\Biggl\{
&\frac{W_0\, e^{\sum_{t}\varepsilon_t}}{1 - W_0 + W_0\, e^{\sum_{t}\varepsilon_t}},\\
&\min_{1 \le \tau \le T}
\frac{(1 - d_m^{(\tau)})\, e^{\sum_{j>\tau}\varepsilon_j}}
{d_m^{(\tau)} + (1 - d_m^{(\tau)})\, e^{\sum_{j>\tau}\varepsilon_j}}
\Biggr\}.
\end{aligned}
\]

\begin{remark}[Metric DP]
\label{rem:metric-dp}
Under metric DP~\cite{chatzikokolakis2013broadening,andres2013geo}, set
\[
\gamma_t = \max_{s, s'}
\exp\!\big(\varepsilon_t\, d_\varepsilon(s, s')\big).
\]
Theorem~\ref{thm:capped-posterior-growth} and the LPs of
Section~\ref{sec:mechanisms} carry over unchanged.
\end{remark}

\subsection{Proof of Lemma~\ref{lem:dist-cap} (Distortion Floors Transfer
to Bayes-Error Floors)}
\label{app:dist-cap}

Fix the turn $t$ and the history $o_{<t}$. Write
$\pi(\cdot) = \pi_t(\cdot \mid o_{<t})$ for the current posterior,
$p(\cdot \mid s)$ for the turn's selection distribution, and
$P(o) = \sum_s \pi(s)\, p(o \mid s)$ for the marginal probability of
releasing $o$.

\paragraph{What the LP Enforces.} The distortion constraint of the
per-turn LP requires $\sum_o x(o) \ge d_m$, where each $x(o)$ is at most
$\sum_s \pi(s)\, p(o \mid s)\, d(\hat s, s)$ for every guess $\hat s$. So
the constraint can only be met if
\[
\sum_o \min_{\hat s} \sum_s \pi(s)\, p(o \mid s)\, d(\hat s, s)
\;\ge\; d_m .
\]
By Bayes' rule, $\sum_s \pi(s)\, p(o \mid s)\, d(\hat s, s) =
P(o) \sum_s \pi_{t+1}(s \mid o)\, d(\hat s, s)$, so the left side is the
expected distance error of the distance-optimal adversary: for each release
$o$ it picks the guess with the smallest expected distance.

\paragraph{The MAP Guess Is One Such Guess.}
{\sloppy
Let
$\hat s_{\mathrm{MAP}}(o) \in \arg\max_s \pi_{t+1}(s \mid o)$ be the most
probable secret after seeing $o$. Its expected distance is
\[
\begin{aligned}
\sum_s \pi_{t+1}(s \mid o)\, d(\hat s_{\mathrm{MAP}}, s)
&\;\le\; d_{\max} \sum_{s \ne \hat s_{\mathrm{MAP}}} \pi_{t+1}(s \mid o) \\
&\;=\; d_{\max}\bigl(1 - \max_s \pi_{t+1}(s \mid o)\bigr),
\end{aligned}
\]}%
using $d(s, s) = 0$ for the correct guess and $d(\hat s, s) \le d_{\max}$
for the wrong ones. The best distance guess can only do better, so for
every release $o$,
\[
\min_{\hat s} \sum_s \pi_{t+1}(s \mid o)\, d(\hat s, s)
\;\le\; d_{\max}\bigl(1 - \max_s \pi_{t+1}(s \mid o)\bigr).
\]

\paragraph{Average and Divide.} Averaging over the release $O_t$ at this
history and combining the two displays,
\[
d_m
\;\le\; d_{\max}\,
\mathbb{E}_{O_t}\!\bigl[\, 1 - \max_s \pi_{t+1}(s \mid O_{1:t})
\,\big|\, O_{<t} = o_{<t} \bigr].
\]
Dividing by $d_{\max}$ gives the per-turn Bayes-error constraint~\eqref{eq:cap} with
$d_m^{(t)} = d_m / d_{\max}$. \qed

\paragraph{Early Stopping (Remark~\ref{rem:early-stop}).} If the session
stops after turn $\tau$, model each later turn as releasing a fixed
symbol $\bot$ with $p_t(\bot \mid s, o_{<t}) = 1$ for every $s$. All
likelihood ratios equal $1$, so these turns satisfy $\varepsilon_t = 0$
and leave the posterior unchanged. The DP terms of
Theorem~\ref{thm:capped-posterior-growth} therefore hold for every
session. The floor terms are expectations over the turn-$\tau$ release
before the stop decision, so they cover sessions that answer turn
$\tau$, not the stopped subset. Lemma~\ref{lem:session-floor} covers
every session. The stop decision is a function of the released history
and the public candidate sets, so the stop event carries no information
about the secret.

\subsection{Proof of Lemma~\ref{lem:session-floor} (Per-Session Floor)}
\label{app:session-floor}

Fix the session and its last answered turn $\tau$. Write
$\pi = \pi_\tau(\cdot \mid o_{<\tau})$ for the posterior at the start of
turn $\tau$ and $p(\cdot \mid s)$ for the table the LP returned.

\paragraph{Feasibility Bounds the Posterior Before the Turn.}
{\sloppy
The distortion constraint requires $\sum_o x(o) \ge d_m$ with
$x(o) \le \sum_s \pi(s)\, p(o \mid s)\, d(\hat s, s)$ for every guess
$\hat s$. So a feasible table satisfies
\[
d_m \;\le\; \sum_o \min_{\hat s} \sum_s \pi(s)\, p(o \mid s)\, d(\hat s, s)
\;\le\; \min_{\hat s} \sum_s \pi(s)\, d(\hat s, s),
\]}%
where the second step moves the minimum outside the sum over $o$ and
uses $\sum_o p(o \mid s) = 1$. The right side is the distortion-optimal
guesser's expected distortion at $\pi$. By the MAP-guess argument in the
proof of Lemma~\ref{lem:dist-cap}, it is at most
$d_{\max}\,(1 - \max_s \pi(s))$. Hence
$1 - \max_s \pi(s) \ge d_m / d_{\max}$.

\paragraph{One DP Release Moves the Odds by at Most $e^{\varepsilon_\tau}$.}
Let $o$ be the realized release and $s^\star$ the most likely secret
after it. By Bayes' rule and the DP constraint
$p(o \mid s) \ge e^{-\varepsilon_\tau} p(o \mid s^\star)$,
\begin{align*}
\frac{\pi_{\tau+1}(s^\star \mid o)}{1 - \pi_{\tau+1}(s^\star \mid o)}
&= \frac{\pi(s^\star)\, p(o \mid s^\star)}{\sum_{s \ne s^\star} \pi(s)\, p(o \mid s)}
\;\le\; e^{\varepsilon_\tau}\, \frac{\pi(s^\star)}{1 - \pi(s^\star)} \\
&\le e^{\varepsilon_\tau}\, \frac{\max_s \pi(s)}{1 - \max_s \pi(s)}.
\end{align*}
The odds map $g_\gamma$ is increasing. Hence
$\max_s \pi_{\tau+1}(s \mid o)$ is at most
$g_{e^{\varepsilon_\tau}}(\max_s \pi(s))$, and by the first step at most
$g_{e^{\varepsilon_\tau}}(1 - d_m / d_{\max})$. This holds for the
realized $o$, not only in expectation. If the session stops after
turn $\tau$, the posterior does not move again
(Remark~\ref{rem:early-stop}), so the bound is the session's final
Bayes error. \qed

\paragraph{A Sharper Floor from the Distance Matrix.}
The first step uses only the largest distance. The full matrix gives
more. Let $\Pi(d_m)$ be the set of beliefs $\mu$ that meet the floor,
$\min_{\hat s} \sum_s \mu(s)\, d(\hat s, s) \ge d_m$, and let
\[
\beta(d_m) \;=\; \min_{\mu \in \Pi(d_m)} \bigl(1 - \max_s \mu(s)\bigr)
\]
be the smallest Bayes error among them. The display of the first step
says that $\pi \in \Pi(d_m)$, so $1 - \max_s \pi(s) \ge \beta(d_m)$. The
MAP-guess argument, applied to every $\mu \in \Pi(d_m)$, gives
$\beta(d_m) \ge d_m / d_{\max}$. The second step does not change. So
Lemma~\ref{lem:session-floor} holds with $\beta(d_m)$ in place of
$d_m / d_{\max}$:
\[
1 - \max_s \pi_{\tau+1}(s \mid o_{1:\tau}) \;\ge\;
1 - g_{e^{\varepsilon_\tau}}\bigl(1 - \beta(d_m)\bigr).
\]
The value $\beta(d_m)$ depends only on the public distance matrix and
the floor. We compute it with $K$ linear programs, one for each secret
$s$: maximize $\mu(s)$ over $\Pi(d_m)$. At the floor of
Section~\ref{sec:eval:real} it is $0.67$ on MedQA and $0.67$
on CaseHOLD. The Bound column of Table~\ref{tab:main-results} uses it,
with the largest allocated per-turn budget $\varepsilon_{\max} = 0.6$ on both
domains.

\subsection{Proof of Corollary~\ref{cor:mechanism-specific-cpg}
(Mechanism-Specific Posterior Growth)}
\label{app:cor-mech}
\begin{corollary}[Mechanism-specific posterior growth]
\label{cor:mechanism-specific-cpg}
Fix a sequence of selection distributions $p_t(o\mid s,o_{<t})$. For each turn $t$, let
$G_t^{\mathcal M}$ be any concave nondecreasing function such that, for every prior
$\pi$,
\[
\mathbb{E}_{O\sim\sum_s \pi(s)\,p_t(\cdot\mid s)}
\left[
\max_s
\frac{\pi(s)\,p_t(O\mid s)}{\sum_{s'}\pi(s')\,p_t(O\mid s')}
\right]
\;\le\;
G_t^{\mathcal M}\!\left(\max_s\pi(s)\right).
\]
If the per-turn Bayes-error constraint~\eqref{eq:cap} holds at every reached history, then
$W_t \le \min\{ G_t^{\mathcal M}(W_{t-1}),\; 1-d_m^{(t)}\}$.
Iterating this recursion gives a valid mechanism-specific lower bound on
$D_T = 1-W_T$. Theorem~\ref{thm:capped-posterior-growth} is recovered by taking
$G_t^{\mathcal M}(v) = \gamma_t v / (1-v+\gamma_t v)$, which is valid for every
$\varepsilon_t$-DP selection distribution.
\end{corollary}

At a reached history $o_{<t}$, the turn-$t$ release Bayes-updates the posterior
$\pi_t(\cdot\mid o_{<t})$. Applying the hypothesis with this posterior as the
prior gives
$\mathbb{E}_{O_t}[V_{t+1}\mid o_{<t}]\le G_t^{\mathcal M}(V_t(o_{<t}))$.
Averaging over $O_{<t}$ and applying Jensen's inequality (valid because
$G_t^{\mathcal M}$ is concave and nondecreasing) gives
$W_t\le \mathbb{E}[G_t^{\mathcal M}(V_t)]\le G_t^{\mathcal M}(W_{t-1})$. The
per-turn Bayes-error constraint gives $W_t\le 1-d_m^{(t)}$ as in
Theorem~\ref{thm:capped-posterior-growth}, and combining the two yields the
recursion. The special case $G_t^{\mathcal M}=g_{\gamma_t}$ is exactly the odds
bound proved there, since DP forces the one-turn expectation to be at most
$g_{\gamma_t}(\max_s\pi)$. \qed

\subsection{The Sequential LP Guarantee}
\label{app:cor-seqfeas}

\begin{algorithm}[t]
\caption{Sequential LP mechanism}
\label{alg:sequential-lp}
\begin{algorithmic}[1]
\Require prior $\pi_1$; user's secret $S$; per-turn budgets $\{(\varepsilon_t,d_m^{(t)})\}_{t=1}^{T}$ allocated offline (Section~\ref{sec:mech:sequential}); cost $c$; horizon $T$
\Ensure released prompts $o_{1:T}$
\For{$t=1$ \textbf{to} $T$}
  \If{$t>1$}
    \State $\pi_t(s)\;\propto\;\pi_{t-1}(s)\,p_{t-1}^{\star}(o_{t-1}\mid s)$ \Comment{Bayes update~\eqref{eq:bayes-update} on $o_{t-1}$}
  \EndIf
  \State load per-turn candidate set $\mathcal{O}_{i,t} \subseteq \mathcal{O}$ for the current session $i$ (public pool, Section~\ref{sec:expsetup})
  \State $p_t^{\star}\gets$ per-turn LP at $(\pi_t,\varepsilon_t,d_m^{(t)},\mathcal{O}_{i,t})$ \Comment{Section~\ref{sec:mech:perturn}}
  \If{the LP is infeasible}
    \State stop the session and \Return $o_{1:t-1}$ \Comment{early stopping, Section~\ref{sec:mech:sequential}}
  \EndIf
  \State sample and release $o_t\sim p_t^{\star}(\cdot\mid S)$
\EndFor
\State \Return $o_{1:T}$
\end{algorithmic}
\end{algorithm}

\begin{corollary}[Sequential LP guarantee]
\label{cor:seqfeas}
Fix per-turn budgets $\{(\varepsilon_t,d_m^{(t)})\}_{t=1}^{T}$ with
$\sum_t \varepsilon_t \le \varepsilon_T$ and $1-B_{\mathrm{CPG}}\ge\delta$.
Then the sequential LP of Algorithm~\ref{alg:sequential-lp} satisfies
cumulative $\varepsilon_T$-DP and, if the per-turn LP is feasible at
every reached history, final Bayes error $D_T \ge \delta$.
\end{corollary}

\begin{proof}[Proof sketch]
The per-turn LP enforces $\varepsilon_t$-DP at the current posterior,
uniformly over the history, so the chain rule and standard DP composition
give cumulative DP with budget $\sum_t\varepsilon_t\le\varepsilon_T$.
Theorem~\ref{thm:capped-posterior-growth} turns the per-turn budgets into the
bound $D_T \ge 1-B_{\mathrm{CPG}}\ge\delta$.
\end{proof}

\subsection{Entropy-Based Sequence Guarantee}
\label{app:fano-cdist}

This appendix gives an entropy-based alternative to
Theorem~\ref{thm:capped-posterior-growth}. It turns per-turn constraints into
mutual information and applies Fano's inequality. This view is useful for
comparison with standard information-theoretic privacy analyses, but it passes
through Shannon entropy and is not our main sequence-level guarantee.

\paragraph{Per-Turn Leakage.}
Fix a turn $t$ and a realized history $o_{<t}$, and let
\[
D_t(o_{<t}) = \mathbb{E}_{O_t}\!\left[\, 1 - \max_s \pi_{t+1}(s \mid o_{<t}, O_t) \;\big|\; o_{<t} \right]
\]
be the conditional per-turn Bayes error. There are two routes to an upper bound
on the conditional mutual information $I(S; O_t \mid o_{<t})$. If the per-turn
mechanism is $\varepsilon_t$-DP, standard
DP-to-information bounds (Appendix~\ref{app:dp-info}) give
\[
I(S; O_t \mid o_{<t}) \;\le\; \varepsilon_t(e^{\varepsilon_t} - 1),
\]
with the sharper symmetric form $\varepsilon_t \tanh(\varepsilon_t/2)$. The
per-turn distortion constraint gives a complementary bound: with the chord lower
bound on posterior entropy (Appendix~\ref{app:entropy-bayes}) and
$H(S \mid o_{<t}) \le \ln K$,
\[
I(S; O_t \mid o_{<t}) \;\le\; \ln K - \frac{K\, d_m^{(t)}}{K - 1}\, H_b(1/K),
\]
where $H_b(p) = -p \ln p - (1 - p)\ln(1 - p)$ is the binary entropy in nats.
Taking the smaller of the two gives $I(S; O_t \mid O_{<t}) \le m_t$, with
\[
m_t = \min\!\Big\{\, \varepsilon_t(e^{\varepsilon_t} - 1),\;
\ln K - \tfrac{K d_m^{(t)}}{K - 1} H_b(1/K) \,\Big\},
\]
and $M_T = \sum_{t=1}^{T} m_t$.

\begin{theorem}[Entropy-based sequence guarantee]
\label{thm:cdist}
Let $K \ge 3$. Suppose that for each turn $t$ and every reached history the
per-turn mechanism is $\varepsilon_t$-DP and satisfies
$D_t(o_{<t}) \ge d_m^{(t)}$. Then
\[
D_T \;\ge\; \left[\, \frac{H(S) - M_T - \ln 2}{\ln(K - 1)} \,\right]_+.
\]
\end{theorem}

A sharper version uses the bound
$\mathrm{KL}(P \| Q) \le \varepsilon\tanh(\varepsilon/2)$
(Appendix~\ref{app:dp-info}) and inverts the multiclass Fano function directly.
Define
\[
\widetilde{M}_T = \sum_{t=1}^{T} \min\!\Big\{\,
\varepsilon_t \tanh(\varepsilon_t/2),\;
\ln K - \tfrac{K d_m^{(t)}}{K - 1} H_b(1/K) \,\Big\},
\]
and the Fano function $F_K(p) = H_b(p) + p \ln(K - 1)$, which is increasing on
$[0, (K-1)/K]$ and so invertible.

\begin{theorem}[Entropy-based guarantee, inverse-Fano form]
\label{thm:cdist-tight}
Under the assumptions of Theorem~\ref{thm:cdist},
\[
D_T \;\ge\; F_K^{-1}\!\left( [\, H(S) - \widetilde{M}_T \,]_+ \right).
\]
\end{theorem}

Proofs of both statements are in Appendices~\ref{app:cdist}
and~\ref{app:inverse-fano}.

\subsection{DP-to-Information Bound}
\label{app:dp-info}

For a fixed history $o_{<t}$ let $P_s = p_t(\cdot \mid s, o_{<t})$
denote the per-turn release distribution under secret $s$.
We bound the conditional mutual information
$I(S; O_t \mid o_{<t})$ by the per-turn DP budget
$\varepsilon_t$.

\paragraph{DP to Pairwise KL.} For an $\varepsilon_t$-DP
mechanism, the likelihood-ratio
bound~\cite{dwork2014algorithmic} gives, for all
pairs $s, s'$,
\[
\mathrm{KL}(P_s \,\|\, P_{s'})
\;\le\; \varepsilon_t (e^{\varepsilon_t} - 1).
\]

\paragraph{Pairwise KL to Mutual Information.} Let
$P_\pi$ denote the marginal release distribution under the
current posterior, $P_\pi = \sum_{s'} \pi_t(s')\, P_{s'}$.
The conditional mutual information at history $o_{<t}$ is
\[
I(S; O_t \mid o_{<t})
\;=\;
\sum_s \pi_t(s)\, \mathrm{KL}(P_s \,\|\, P_\pi).
\]
Convexity of KL in the second argument
(log-sum inequality~\cite{cover2006elements}) gives
\[
\mathrm{KL}(P_s \,\|\, P_\pi)
\;\le\;
\sum_{s'} \pi_t(s')\, \mathrm{KL}(P_s \,\|\, P_{s'}).
\]
Combining,
\begin{align*}
I(S; O_t \mid o_{<t})
&\;\le\;
\sum_{s, s'} \pi_t(s)\, \pi_t(s')\,
\mathrm{KL}(P_s \,\|\, P_{s'}) \\
&\;\le\;
\varepsilon_t (e^{\varepsilon_t} - 1).
\end{align*}

\paragraph{Sharper DP-to-KL Bound.}
Let $P$ and $Q$ be two distributions satisfying
$e^{-\varepsilon} \le P(o) / Q(o) \le e^{\varepsilon}$ for
every output $o$. Pure $\varepsilon$-DP imposes the constraint
for every ordered pair of secrets, so both $P(o) \le
e^\varepsilon Q(o)$ and $Q(o) \le e^\varepsilon P(o)$ hold,
which is exactly the symmetric likelihood-ratio condition
above. Define $Z(o) = P(o) / Q(o)$. Then
\[
\mathrm{KL}(P \,\|\, Q) = \mathbb{E}_Q[Z \log Z],
\quad
\mathbb{E}_Q[Z] = 1,
\quad
Z \in [e^{-\varepsilon}, e^{\varepsilon}].
\]
The function $z \mapsto z \log z$ is convex. Among all random
variables $Z$ supported on $[e^{-\varepsilon}, e^{\varepsilon}]$
with $\mathbb{E}[Z] = 1$, the maximum of $\mathbb{E}[Z \log Z]$
is attained by a two-point distribution on the endpoints
$a = e^{-\varepsilon}$ and $b = e^{\varepsilon}$. The mixture
weights enforcing $\mathbb{E}[Z] = 1$ assign mass
$\lambda = (1 - a) / (b - a)$ to $b$ and $1 - \lambda$ to
$a$. Substituting $\log a = -\varepsilon$, $\log b = \varepsilon$
yields
\[
\lambda\, b \log b + (1 - \lambda)\, a \log a
\;=\;
\varepsilon \cdot \frac{e^\varepsilon - 1}{e^\varepsilon + 1}
\;=\;
\varepsilon \tanh(\varepsilon / 2).
\]
Hence
\[
\mathrm{KL}(P \,\|\, Q)
\;\le\; \varepsilon \tanh(\varepsilon / 2).
\]
Substituting this sharper pairwise KL bound into the
convexity argument above gives
$I(S; O_t \mid o_{<t}) \le \varepsilon_t \tanh(\varepsilon_t / 2)$,
which is the per-turn bound used in the inverse-Fano form
of the entropy guarantee (Theorem~\ref{thm:cdist-tight}). \qed

\subsection{Entropy Lower Bound from Bayes Error}
\label{app:entropy-bayes}

We prove the chord lower bound on the posterior entropy that
appears in the distortion-derived leakage bound.

\paragraph{Entropy as a Function of Bayes Error.}
For any distribution $q \in \Delta_K$, let
$s^\star \in \arg\max_s q_s$ and
$P_e(q) = 1 - q_{s^\star}$ be its Bayes error.
Coarse-graining the alphabet into the event
$\{S = s^\star\}$ and its complement gives a binary random
variable with probabilities $1 - P_e(q)$ and $P_e(q)$.
Since deterministic coarse-graining cannot increase entropy,
\[
H(q) \;\ge\; H_b(P_e(q)),
\]
where $H_b(p) = -p \ln p - (1 - p) \ln(1 - p)$ is the binary
entropy in nats.

\paragraph{Chord Bound on $H_b$.} The binary entropy
$H_b$ is concave on $[0, (K - 1)/K]$ with $H_b(0) = 0$ and
$H_b((K - 1)/K) = H_b(1/K)$. Concavity therefore gives the
chord lower bound
\[
H_b(p) \;\ge\;
\frac{K p}{K - 1}\, H_b(1/K),
\quad p \in [0, (K - 1)/K].
\]
Since $P_e(q) \le (K - 1)/K$ for any $q \in \Delta_K$,
combining the two inequalities gives
\[
H(q) \;\ge\;
\frac{K\, P_e(q)}{K - 1}\, H_b(1/K).
\]

\paragraph{Distortion-Derived Leakage Bound.} Apply the
bound to the posterior $q = \pi_{t+1}(\cdot \mid o_{<t}, O_t)$
and average over $O_t$ at history $o_{<t}$. The Bayes error
of $q$ averaged over $O_t$ is the per-turn distortion
$D_t(o_{<t})$, so
\[
H(S \mid O_t, o_{<t})
\;\ge\;
\frac{K\, D_t(o_{<t})}{K - 1}\, H_b(1/K).
\]
Using $H(S \mid o_{<t}) \le \ln K$ and writing
$I(S; O_t \mid o_{<t}) = H(S \mid o_{<t}) -
H(S \mid O_t, o_{<t})$, we obtain
\[
I(S; O_t \mid o_{<t})
\;\le\;
\ln K \;-\; \frac{K\, d_m^{(t)}}{K - 1}\, H_b(1/K),
\]
where the per-turn distortion target $d_m^{(t)}$ replaces
$D_t(o_{<t})$ because the constraint requires the bound to
hold at the target value. \qed

\subsection{Proof of the Entropy-Based Guarantee (Theorem~\ref{thm:cdist})}
\label{app:cdist}

By Appendices~\ref{app:dp-info} and~\ref{app:entropy-bayes},
for each turn $t$,
\[
I(S; O_t \mid O_{<t}) \;\le\; m_t,
\]
where
\[
m_t \;=\;
\min\!\left\{
\varepsilon_t (e^{\varepsilon_t} - 1),\;
\ln K - \frac{K\, d_m^{(t)}}{K - 1}\, H_b(1/K)
\right\}.
\]

By the chain rule of mutual
information~\cite{cover2006elements},
\[
I(S; O_{1:T})
\;=\; \sum_{t=1}^{T} I(S; O_t \mid O_{<t})
\;\le\; \sum_{t=1}^{T} m_t
\;=\; M_T.
\]
Hence
\[
H(S \mid O_{1:T}) \;=\; H(S) - I(S; O_{1:T})
\;\ge\; H(S) - M_T.
\]

Under discrete loss the sequence-level distortion $D_T$ equals
the Bayes error of the optimal adversary over the full
sequence. Fano's inequality~\cite{cover2006elements} gives
\[
H(S \mid O_{1:T})
\;\le\;
H_b(D_T) + D_T \ln(K - 1),
\]
and $H_b(D_T) \le \ln 2$. Combining,
\[
H(S) - M_T \;\le\; \ln 2 + D_T \ln(K - 1),
\]
so
\[
D_T \;\ge\; \frac{H(S) - M_T - \ln 2}{\ln(K - 1)}.
\]
Taking the positive part (since $D_T \ge 0$),
\[
D_T \;\ge\;
\left[\,\frac{H(S) - M_T - \ln 2}{\ln(K - 1)}\,\right]_+,
\]
which is the closed-form entropy-based guarantee of
Theorem~\ref{thm:cdist}. \qed

\subsection{Proof of the Inverse-Fano Form
(Theorem~\ref{thm:cdist-tight})}
\label{app:inverse-fano}

Define
\[
F_K(p) \;=\; H_b(p) + p \ln(K - 1),
\quad p \in [0, (K - 1)/K].
\]
We first show that $F_K$ is increasing on this interval.
Differentiating,
\[
F_K'(p)
\;=\; \ln\frac{1 - p}{p} + \ln(K - 1)
\;=\; \ln \frac{(K - 1)(1 - p)}{p}.
\]
For $p \le (K - 1)/K$ we have
$(K - 1)(1 - p) \ge p$, so $F_K'(p) \ge 0$.
Hence $F_K$ is monotone increasing and invertible on
$[0, (K - 1)/K]$.

Using the sharper DP-to-information bound of
Appendix~\ref{app:dp-info},
\[
\widetilde{M}_T
\;=\;
\sum_{t=1}^{T}
\min\!\left\{
\varepsilon_t \tanh(\varepsilon_t / 2),\;
\ln K - \frac{K\, d_m^{(t)}}{K - 1}\, H_b(1/K)
\right\},
\]
we have $I(S; O_{1:T}) \le \widetilde{M}_T$ by the same
chain-rule argument as in Appendix~\ref{app:cdist}, hence
\[
H(S \mid O_{1:T}) \;\ge\; H(S) - \widetilde{M}_T.
\]
Fano's inequality in the form
$H(S \mid O_{1:T}) \le F_K(D_T)$ then gives
\[
F_K(D_T) \;\ge\; H(S) - \widetilde{M}_T.
\]
Applying $F_K^{-1}$ on its valid range, and taking the
positive part to handle the case when
$H(S) - \widetilde{M}_T \le 0$,
\[
D_T \;\ge\; F_K^{-1}\!\left([\,H(S) - \widetilde{M}_T\,]_+\right),
\]
which is the inverse-Fano form of the entropy-based guarantee
(Theorem~\ref{thm:cdist-tight}). \qed

\subsection{Utility Gain Is Bounded by Leakage}
\label{app:utility-leakage}

This subsection explains why a mechanism that stays near the prior floor
stays near the accuracy of the best secret-independent release. Fix a
turn $t$ and a $0/1$ cost, as in the oracle scoring of
Appendix~\ref{sec:appendix-exp:candidates}. A candidate $o$
\emph{serves} category $s$ if $c(o, s) = 0$, and $G_t(o)$ is the set of
categories it serves at this turn. The \emph{hit rate} of a mechanism at
turn $t$ is the probability that the release serves the user. The value
$H_t^{0}$ is the hit rate of the best secret-independent release:
\[
H_t = \Pr[S \in G_t(O_t)], \qquad H_t^{0} = \max_o \pi_1(G_t(o)),
\]
with the maximum over the candidates of turn $t$.

\begin{lemma}[Utility gain is bounded by leakage]
\label{lem:utility-leakage}
For every mechanism and every turn $t$,
\[
H_t \;\le\; H_t^{0} +
\mathbb{E}\Bigl[\, \mathrm{TV}\bigl(\pi_{t+1}(\cdot \mid O_{1:t}),\, \pi_1\bigr) \Bigr],
\]
where $\mathrm{TV}(\mu, \nu) = \max_A |\mu(A) - \nu(A)|$ is the total
variation distance. If every candidate serves at most one category,
$|G_t(o)| \le 1$, then also $H_t \le W_t \le W_T = 1 - D_T$.
\end{lemma}

\begin{proof}
Given $O_{1:t}$ the set $G_t(O_t)$ is fixed, so
\[
H_t = \mathbb{E}\bigl[\, \pi_{t+1}(G_t(O_t) \mid O_{1:t}) \,\bigr].
\]
For every set $A$,
\[
\pi_{t+1}(A \mid O_{1:t}) \le \pi_1(A) + \mathrm{TV}(\pi_{t+1}, \pi_1),
\]
and $\pi_1(G_t(O_t)) \le H_t^{0}$. This gives the first bound. If
$|G_t(o)| \le 1$, the posterior mass of $G_t(O_t)$ is at most
$\max_s \pi_{t+1}(s \mid O_{1:t})$, so $H_t \le W_t$. The posterior is a
martingale and the maximum is convex, so $W_t$ does not decrease in $t$,
and $W_t \le W_T$.
\end{proof}

The lemma uses no privacy constraint. A release can serve the user more
often than a secret-independent one only by as much as it moves the
adversary's belief. In our benchmarks a candidate rarely answers the
questions of two categories at once. The share of cost-$0$ releases of a
mechanism is then at most about its Re-id
(Table~\ref{tab:cost-accuracy}), and the generic mechanism sits below
$1/K$.

\section{Deferred Experiments and Figures}
\label{app:deferred}

\subsection{Validating the Guarantee on Synthetic Mechanisms}
\label{app:def-validation}

\paragraph{Why Synthetic Instances.}
This subsection and the next use synthetic instances on purpose. The
experiments on the real MedQA and CaseHOLD data follow in
Sections~\ref{sec:eval:tractability} and~\ref{sec:eval:real}. Theorem~\ref{thm:capped-posterior-growth} promises a lower bound on
the adversary's Bayes error, and testing that promise needs the true
Bayes error. On randomized-response mechanisms we can compute it
exactly: the posterior has a closed form, the mechanism-specific
bound can be evaluated exactly, and there is no candidate-generation
noise. We can
also sweep $K$, $\varepsilon$, and a long horizon ($T = 50$ versus
$T = 5$ in the real-data sessions). The findings carry over because the
guarantee is mechanism-agnostic: it uses only the per-turn budgets,
and the deployed LP enforces the same budgets on real data.
Table~\ref{tab:main-results} reports the same guarantee on the real
medical and legal sessions, and the constraint comparison of
Section~\ref{sec:eval:tradeoff} is repeated on the real-data sessions in
Section~\ref{sec:eval:real}.

\paragraph{Setup.}
Each turn uses capped randomized response. Plain
\(\varepsilon\)-DP randomized response releases the true label with
probability \(e^{\varepsilon}/(e^{\varepsilon}+K-1)\) and each other label
with probability \(1/(e^{\varepsilon}+K-1)\). The capped mechanism mixes it
with a uniform release, \(\lambda_t\,\mathrm{RR}_{\varepsilon} + (1-\lambda_t)\,U\),
and takes the largest \(\lambda_t \in [0,1]\) for which every possible
release keeps \(1-\max_s \pi_{t+1}(s) \ge d_m = 0.3\). A mixture of
\(\varepsilon\)-DP channels is \(\varepsilon\)-DP, so every turn is
\(\varepsilon\)-DP and meets the per-turn floor. We vary
\(K\in\{10,20\}\) and \(\varepsilon\in\{0.25,0.5,1.0\}\), with a uniform prior
and horizon \(T=50\).

For each simulated trajectory and each turn \(t\), we compute the
adversary's posterior \(\pi_{t+1}(s\mid o_{1:t})\) exactly, by plugging
the mechanism's known release probabilities and the prior into the Bayes
update of Section~\ref{sec:problem:model}. We call the resulting curve empirical because it is computed from simulated
samples: we generate \(N=10^5\) released trajectories, compute the Bayes
error for each one, and average the results:
\[
D^{\mathrm{emp}}_{1:t}
=
\frac{1}{N}
\sum_{i=1}^{N}
\left(
1-\max_s
\pi^{(i)}_{t+1}(s\mid o^{(i)}_{1:t})
\right).
\]
We then compute the capped posterior growth guarantee
\(D^{\mathrm{CPG}}_{1:t}=1-B_{\mathrm{CPG}}(t)\) from
Theorem~\ref{thm:capped-posterior-growth} at the same turn and compare it
with \(D^{\mathrm{emp}}_{1:t}\).

\begin{figure}[t]
\centering
\includegraphics[width=\columnwidth]{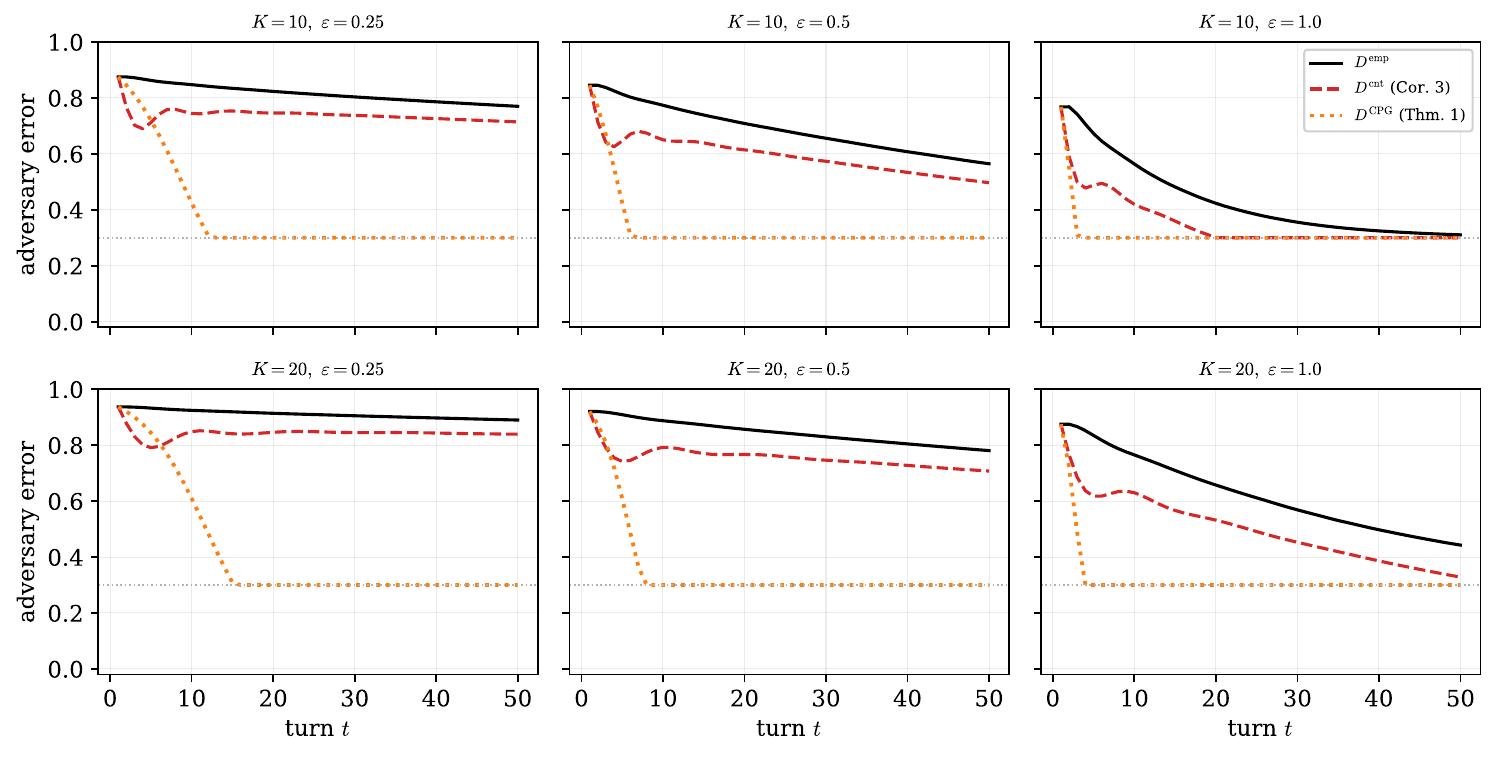}
\caption{Validation of the Bayes-error guarantees on synthetic
randomized-response mechanisms (\(K\in\{10,20\}\),
\(\varepsilon\in\{0.25,0.5,1.0\}\), \(d_m=0.3\), \(T=50\)).
\(D^{\mathrm{emp}}_{1:t}\) is the empirical Bayes error,
\(D^{\mathrm{CPG}}_{1:t}\) the general guarantee
(Theorem~\ref{thm:capped-posterior-growth}), and
\(D^{\mathrm{cnt}}_{1:t}\) the mechanism-specific guarantee
(Corollary~\ref{cor:mechanism-specific-cpg}). Both guarantees stay below
the empirical Bayes error at every turn, as lower bounds must. The general
one decays to the floor \(d_m\), and the mechanism-specific one tracks the
empirical curve closely.}
\label{fig:cpg-validation}
\Description{Six line plots in a two-row by three-column grid on shared axes: turn t from 0 to 50 on the horizontal axis and adversary error from 0 to 1 on the vertical axis. The top row is K equals 10 and the bottom row K equals 20. The three columns are epsilon 0.25, 0.5, and 1.0 from left to right. Each panel draws three curves plus a horizontal reference line at 0.3 marking the floor. The solid empirical curve is highest in every panel. It starts near 0.85 to 0.95 and slopes gently down. The red dashed mechanism-specific guarantee sits just below it after a small early dip. The orange dotted general guarantee drops steeply within the first five to fifteen turns, then stays flat along the 0.3 floor. As epsilon grows from left to right, the curves start lower and fall faster. At epsilon 1.0 even the solid curve nears the floor by turn 50. As K grows from the top row to the bottom row, the curves start higher. A legend is in the top-right panel.}
\end{figure}

\paragraph{Result.}
Figure~\ref{fig:cpg-validation} shows that the empirical Bayes error stays above
both guarantees at every turn and in every tested setting: the
mechanism-agnostic \(D^{\mathrm{CPG}}_{1:t}\) and the
mechanism-specific \(D^{\mathrm{cnt}}_{1:t}\)
(Corollary~\ref{cor:mechanism-specific-cpg}, discussed below). This is the expected behavior: each guarantee is a
lower bound on the Bayes error, so neither should exceed the Bayes error measured
from simulated trajectories.

The curves also illustrate how Theorem~\ref{thm:capped-posterior-growth}
behaves over time. The DP part limits how quickly the adversary's posterior
confidence can grow from the prior, while the Bayes-error floor prevents the
expected confidence from becoming too large at a capped turn. A floor at turn $\tau$ holds the
adversary's confidence down at that turn. Afterwards the confidence can
grow again, but only as fast as the later DP budgets allow. If those
budgets are small, the protection from turn $\tau$ persists to the end.
If they are large, the guarantee falls back to the strongest remaining
cap, including the current-turn floor \(d_m^{(t)}\). So the experiment validates the role of
Theorem~\ref{thm:capped-posterior-growth}: converting per-turn DP and
Bayes-error constraints into a conservative lower bound on the adversary's
Bayes error over the session.

\paragraph{Mechanism-Specific Guarantee.}
{\sloppy
The capped randomized-response mechanism used here is a concrete instance of
Corollary~\ref{cor:mechanism-specific-cpg}, and its structure lets us evaluate
the mechanism-specific bound exactly rather than through the universal map~\eqref{eq:oddsmap}. With symmetric randomized response, each released output
is itself one of the $K$ category labels: the mechanism releases the true
category with high probability and any other label otherwise. Let
$n_s(t)$ count how many of the first $t$ outputs equal label $s$. Under
a uniform prior, the posterior depends on the released prompts only through
these counts,
\[
\pi_{t+1}(s\mid o_{1:t})
=
\frac{\exp\!\big(\varepsilon\, n_s(t)\big)}{\sum_{s'}\exp\!\big(\varepsilon\, n_{s'}(t)\big)},
\]}%
so the MAP rule picks the most frequent label and guesses wrong when
the true category's label is not the most frequent one. The counts follow a
multinomial distribution, so the probability that some other label
out-counts the true one can be computed exactly, with no sampling and no
odds-map relaxation. Taking the maximum with the floor $d_m$ yields the
count-based curve $D^{\mathrm{cnt}}_{1:t}$. It is still a lower bound on
the capped mechanism's Bayes error, for three reasons. First, the capped
release can be made from the uncapped one: keep the uncapped label with
probability \(\lambda_t\), and otherwise replace it by a uniform label.
So the capped releases are a post-processing of the uncapped ones, and
their Bayes error is at least as large. Second, the count bound ignores
the errors the adversary makes on tied counts. Third, the cap keeps
every realized error at or above \(d_m\). This is the mechanism-specific tightening that
Corollary~\ref{cor:mechanism-specific-cpg} allows: the universal odds
map is replaced by this mechanism's exact count structure.
Figure~\ref{fig:cpg-validation} shows $D^{\mathrm{cnt}}_{1:t}$ tracking the
empirical Bayes error well above the mechanism-agnostic guarantee
$D^{\mathrm{CPG}}_{1:t}$. The general guarantee must hold for the worst mechanism with the
same budgets, while this particular mechanism is more private than that
worst case. Part of the gap measures this extra privacy, which is what
Corollary~\ref{cor:mechanism-specific-cpg} captures.

\subsection{Privacy-Utility Tradeoff on Synthetic Instances}
\label{app:def-tradeoff}

We next ask what each of the two privacy constraints in the
per-turn LP, the DP bound and the distortion floor,
actually buys. The comparison matters because they defend
against two different adversaries, and a single privacy-utility
curve can hide that distinction.

\paragraph{Setup.}
We construct controlled synthetic instances in which each of the
$K = 25$ private categories is assigned a position (a point) on a
two-dimensional plane, so that similar categories sit close
together. The semantic distance $d(s, s')$ between two
categories is the normalized distance between their points, and the utility cost
of releasing $o$ in place of the true secret $s$ is
$c(o, s) = d(o, s)$. Each \emph{user} is described by a prior $\pi$: a probability
distribution over the categories, giving how likely each category
is to be that user's secret. We draw a separate $\pi$ for each user
from a Dirichlet distribution, producing a population whose members
weight the categories differently. We sweep the DP budget
$\varepsilon$, so each marker in
Figure~\ref{fig:privacy-utility-frontier} is one
$(\text{user}, \varepsilon)$ instance, and we evaluate two
adversaries. The first, a \emph{re-identification} adversary, reports the
single most likely category (the maximum-a-posteriori estimate), and privacy against it is the
Bayes error $D = 1 - \max_s \pi(s \mid o)$. This is the quantity
our guarantee bounds, and the one that matters when the
adversary must name the exact category. The second, a \emph{distance} adversary,
reports the category minimizing expected semantic distance, and privacy
against it is the expected error $\mathbb{E}[d(\hat s, s)]$. We
compare three mechanisms that differ only in which constraint is
active: \emph{DP-only} ($\varepsilon$-DP), \emph{Distortion-only}
(a floor on the expected distance error), and \emph{Joint} (both).
The Distortion-only mechanism is controlled by one number, its
\emph{floor}: the minimum average distance it must keep between the
adversary's guess and the true secret, which is exactly the distance
privacy it gives. A higher floor means more distance privacy but a
higher utility cost. For each instance, we choose this floor to match
the distance privacy that DP-only already reaches. The two mechanisms
then give the same distance privacy, so their utility costs can be
compared directly. Joint uses the same floor, plus a small extra
margin per user for robustness.

\paragraph{Result.}
Calibrated to the same distance privacy, Distortion-only attains
it at the same utility cost as DP: the distortion floor adds no
cost beyond what DP already pays. Joint therefore behaves almost exactly like DP, and that is by
design. We set the floor to the distance privacy DP
reaches, so DP already meets it, and adding the floor changes nothing.
Joint departs from DP only at the few blue points that separate from
the red DP circles in Figure~\ref{fig:privacy-utility-frontier}, where its small
robustness margin asks for a bit more than DP reaches there. Under the
re-identification attack, however, the mechanisms clearly
differ. At equal utility cost, Distortion-only is far more
exposed: its Bayes error stays in the $0.43$ to $0.61$ band, while
DP and Joint reach $0.55$ to $0.88$. The reason is structural. A
floor on expected distance caps the exact-category accuracy only through
the scaled bound of Lemma~\ref{lem:dist-cap}, and only at the design
prior. Differential privacy, by
bounding the per-output likelihood ratio for \emph{every} prior, limits
re-identification directly, and Joint inherits that protection while keeping
the distance guarantee. Joint is thus a double shield: it keeps
the distance protection of the distortion mechanism and the
re-identification protection of DP, at the utility cost of DP
alone. Neither single-constraint mechanism gives both, because the
two guarantees do not imply each other: DP alone makes no promise
about distance error, and a distance floor alone gives a re-identification
guarantee only at the modeled prior.
This per-turn advantage is what the capped posterior growth
guarantee of Section~\ref{sec:cdist} composes across the turns of
a session.

\subsection{Ablation: Posterior Update and Budget Allocation}
\label{app:def-ablation}
\label{sec:eval:ablation}

The sequential LP differs from a naive repeated per-turn LP in two
ways: it tracks the adversary's posterior, and it optimizes the split of
the total privacy budget across turns. We ablate both, in a full
factorial, at the operating point of Table~\ref{tab:main-results}
($\varepsilon_T = 2.5$, semantic floor $d_m^{\mathrm{sem}} = 0.58$). All variants share the same
pool, assembly rule, cost definition, and random seeds. Disabling posterior
updates means the mechanism reuses the initial prior $\pi_1$ at every
turn. The uniform budget sets $\varepsilon_t = \varepsilon_T / T$.

\begin{table}[t]
\centering
\caption{Ablation of the sequential LP at the operating point of
Table~\ref{tab:main-results} ($\varepsilon_T = 2.5$, $d_m^{\mathrm{sem}} = 0.58$).
Acc is task accuracy over answered turns.}
\label{tab:allocation-ablation}
\footnotesize
\setlength{\tabcolsep}{3pt}
\begin{tabular}{@{}lcc cc cc@{}}
\toprule
& & & \multicolumn{2}{c}{\textbf{MedQA}} & \multicolumn{2}{c}{\textbf{Legal}} \\
\cmidrule(lr){4-5}\cmidrule(lr){6-7}
Variant & Post.\ upd. & Budget & Re-id$\downarrow$ & Acc$\uparrow$ & Re-id$\downarrow$ & Acc$\uparrow$ \\
\midrule
Naive per-turn LP        & no  & uniform   & 0.35 & 0.70 & 0.37 & 0.66 \\
No update, opt.\ budget  & no  & optimized & 0.34 & 0.70 & 0.36 & 0.66 \\
Seq.\ LP (uniform split) & yes & uniform   & 0.26 & 0.70 & 0.29 & 0.66 \\
Seq.\ LP (ours)    & yes & optimized & \textbf{0.25} & 0.70 & \textbf{0.28} & 0.66 \\
\bottomrule
\end{tabular}
\end{table}

\paragraph{Result.}
Table~\ref{tab:allocation-ablation} reports the ablation. Posterior
updating matters most. If we freeze the belief at the starting prior
$\pi_1$ instead of updating it each turn, the per-turn LP keeps
optimizing for that initial belief instead of the adversary's current
one, and re-identification accuracy rises (worse privacy) from
$0.25$ to $0.34$ on MedQA and from $0.28$ to
$0.36$ on CaseHOLD at the same task accuracy. Budget allocation changes little. The uniform split meets the
same floor. So its privacy is within noise of the optimized split
(Re-id $0.26$ versus $0.25$ on MedQA, $0.29$ versus
$0.28$ on CaseHOLD), and so is its accuracy. The floor, not the
split, limits how much the release can depend on the secret
(Lemma~\ref{lem:utility-leakage}). By construction the optimized split is
never worse than the uniform split under the calibrated cost estimate
$\widehat C_t$ (Section~\ref{sec:mech:sequential}). Most of the
protection comes from adapting to what the adversary has already
learned. How the budget is split across turns is a smaller refinement
of utility.

\subsection{Cost of Local Optimality: Protocol and Details}
\label{app:def-gap}

The full-horizon LP is globally optimal but exponential in
the horizon, while the sequential LP is deployable turn by turn
but only locally optimal. We measure what this costs on the real
MedQA and CaseHOLD instances. To keep the full-horizon LP
solvable we sweep small per-turn candidate counts $M' \in \{2, 3, 4\}$,
subsampling $M'$ of the real candidates each turn, and vary the horizon
$T \in \{2, 3, 4, 5\}$, with $K = 5$ secrets and a uniform prior. The
full-horizon LP's exact cost enumerates all $M'^T$ release sequences, so a small
$M'$ keeps this tractable across the whole sweep, which the full
$M = 100$ would not. We report the gap averaged over the $M'$ settings. Both mechanisms are held to the same cumulative
$\varepsilon_T$-DP budget, with no distortion floor. The sequential LP
splits it evenly, $\varepsilon_T/T$ per turn, while the full-horizon LP
can spend it freely across the session. The gap therefore measures what
the turn-by-turn formulation costs, including its per-turn budgets. We report the relative gap in utility cost
\[
\mathrm{rel}\,C \;=\;
\frac{C_{\mathrm{seq}} - C^*_{\mathrm{full}}}{C^*_{\mathrm{full}}},
\]
where $C_{\mathrm{seq}}$ is the cumulative cost of the sequential
LP and $C^*_{\mathrm{full}}$ is the optimal cost of the
full-horizon LP. We compute both costs exactly, with no sampling,
by enumerating the small history tree
(Appendix~\ref{sec:appendix-exp:lp}).

The sequential LP is close to optimal
(Figure~\ref{fig:optimality-gap}). At a tight budget
($\varepsilon_T = 0.5$) the gap is about {$0.3\%$} on average and
never above {$5\%$} on any instance. As the budget loosens the gap
grows, to about {$1\%$} at $\varepsilon_T = 1$ and about {$3\%$} at
$\varepsilon_T = 2.5$, and it also grows with
instance difficulty (from about {$2.5\%$} on easy instances to about
{$4\%$} on hard ones at $\varepsilon_T = 2.5$). The loose-budget gap
also overstates what a deployment would see: there the full-horizon LP
reaches its lower cost partly by being more revealing (realized
Bayes error {$0.43$} versus {$0.70$} for the sequential LP). A
deployment that fixes a tight budget therefore operates exactly where
the gap is negligible. Meanwhile the full-horizon LP is usable only as a benchmark, not as
a deployed mechanism. It must fix the entire horizon and every turn's
utility costs in advance, which a running session cannot provide. We supply
them here in a controlled offline setup. Its size $M^T$
is also exponential in the horizon: $1024$ at $M' = 4$, $T = 5$, and
$10^{10}$ at the full $M = 100$, far beyond any solver. Each added turn
multiplies the problem by another factor of
$M$, which is why we evaluate the full-horizon LP only up to
$T = 5$.

LP sizes and solve times are in
Appendix~\ref{sec:appendix-exp:lp}.

\begin{table}[t]
\centering
\caption{Floor sweep (per-turn $d_m^{\mathrm{sem}}$, total budget
$\varepsilon_T = 2.5$): $\mathbb{E}[\mathrm{dist}]$ over all sessions
(higher better, ceiling about $0.61$), Re-id, task accuracy and stop
rate. Distortion-only tracks its floor until the
floor becomes infeasible and sessions stop at revealing posteriors.
The sequential LP follows its floor: a looser floor lets it reveal
more and answer better. By Lemma~\ref{lem:dist-cap} each floor is also a
Bayes-error floor of the same value ($d_{\max} = 1$) for sessions that
answer all turns.}
\label{tab:distance}
\footnotesize
\setlength{\tabcolsep}{3pt}
\begin{tabular}{l cc cccc}
\toprule
& \multicolumn{2}{c}{Dist.-only} & \multicolumn{4}{c}{Seq.\ LP} \\
\cmidrule(lr){2-3}\cmidrule(lr){4-7}
$d_m^{\mathrm{sem}}$ & $\mathbb{E}[\mathrm{dist}]$ & stop & $\mathbb{E}[\mathrm{dist}]$ & Re-id & Acc & stop \\
\midrule
\multicolumn{7}{@{}l}{\textbf{MedQA}} \\
0.15 & 0.16 & 0\% & 0.21 & 0.73 & 0.85 & 0\% \\
0.30 & 0.31 & 2\% & 0.31 & 0.59 & 0.80 & 0\% \\
0.45 & 0.46 & 2\% & 0.45 & 0.39 & 0.74 & 1\% \\
0.53 & 0.50 & 15\% & 0.53 & 0.30 & 0.71 & 3\% \\
0.58 & 0.45 & 40\% & 0.58 & 0.25 & 0.70 & 8\% \\
\textit{DP-only} & & & 0.46 & 0.30 & 0.71 & 0\% \\
\midrule
\multicolumn{7}{@{}l}{\textbf{Legal}} \\
0.15 & 0.16 & 0\% & 0.21 & 0.72 & 0.79 & 0\% \\
0.30 & 0.31 & 3\% & 0.31 & 0.58 & 0.75 & 0\% \\
0.45 & 0.46 & 3\% & 0.45 & 0.40 & 0.69 & 1\% \\
0.53 & 0.51 & 18\% & 0.53 & 0.32 & 0.67 & 5\% \\
0.58 & 0.53 & 46\% & 0.57 & 0.28 & 0.66 & 14\% \\
\textit{DP-only} & & & 0.55 & 0.32 & 0.67 & 0\% \\
\bottomrule
\end{tabular}
\end{table}

\subsection{Real-Data Tables and Figures}
\label{app:real-tables}

\begin{figure}[t]
\centering
\includegraphics[width=\columnwidth]{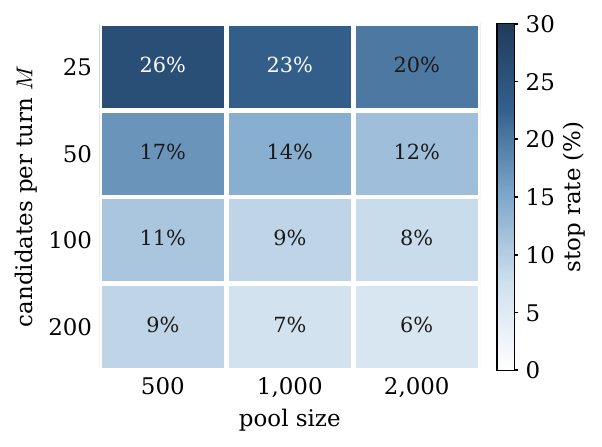}
\caption{Stop rate (cell value) of the sequential LP on MedQA by
per-turn set size $M$ (rows) and pool size (columns). Re-identification
is $0.25$ to $0.26$ in every cell. Accuracy and coverage
are in Table~\ref{tab:ablation-grid}.}
\label{fig:ablation-grid}
\Description{A four-by-three heatmap, rows M equal 25, 50, 100, 200 from top to bottom, columns pool 500, 1000, 2000 from left to right. Cells print stop rates that fall down and to the right, from about 26 percent in the top-left to about 6 percent in the bottom-right, with the color lightening accordingly.}
\end{figure}

Figure~\ref{fig:ablation-grid} is the candidate-set ablation of
Section~\ref{sec:eval:real}; Table~\ref{tab:ablation-grid} gives its
numbers. Figures~\ref{fig:legal-dp-distortion}
and~\ref{fig:legal-joint-single} in
Appendix~\ref{sec:appendix-exp:robustness} repeat the single-turn
figures of Section~\ref{sec:eval:real} on CaseHOLD. The tables below
give the full numbers behind Section~\ref{sec:eval:real}.

\begin{table}[t]
\centering
\caption{Privacy and utility across the total budget $\varepsilon_T$
(floor fixed at $0.58$). The last row is
the DP part of the bound, $1 - g_{\Gamma}(W_0)$ at $W_0 = 0.2$.}
\label{tab:budget-curve}
\small
\begin{tabular}{l cccccc}
\toprule
$\varepsilon_T$ & $0.5$ & $1$ & $1.5$ & $2.5$ & $4$ & $8$ \\
\midrule
MedQA Re-id & 0.21 & 0.22 & 0.23 & 0.25 & 0.29 & 0.34 \\
MedQA Acc & 0.68 & 0.69 & 0.69 & 0.70 & 0.70 & 0.70 \\
MedQA Turns & 5.0 & 4.95 & 4.95 & 4.9 & 4.6 & 4.2 \\
MedQA DP-only Re-id & 0.22 & 0.23 & 0.25 & 0.30 & 0.37 & 0.55 \\
MedQA DP-only Acc & 0.69 & 0.69 & 0.70 & 0.71 & 0.73 & 0.79 \\
CaseHOLD Re-id & 0.21 & 0.23 & 0.26 & 0.28 & 0.33 & 0.38 \\
CaseHOLD Acc & 0.63 & 0.64 & 0.65 & 0.66 & 0.66 & 0.66 \\
CaseHOLD Turns & 5.0 & 5.0 & 4.9 & 4.7 & 4.4 & 4.1 \\
CaseHOLD DP-only Re-id & 0.22 & 0.24 & 0.27 & 0.32 & 0.38 & 0.55 \\
CaseHOLD DP-only Acc & 0.64 & 0.64 & 0.65 & 0.67 & 0.69 & 0.74 \\
\midrule
DP bound $1 - g_\Gamma(0.2)$ & $0.71$ & $0.60$ & $0.47$ & $0.25$ & $0.07$ & $0.00$ \\
\bottomrule
\end{tabular}
\end{table}

\begin{table}[t]
\centering
\caption{Skewed priors on MedQA. One category has prior mass $W_0$, the
rest share the remainder. The LP, the adversary and all metrics use this
prior. The balanced sessions are reweighted by $K \pi_1(s)$. The floor
is $0.95$ times the semantic-distance ceiling at each prior. Accuracy
rises with $W_0$: under a skewed prior even a secret-independent release
fits the likely category (Lemma~\ref{lem:utility-leakage}).}
\label{tab:prior-sweep}
\small
\begin{tabular}{l cccc}
\toprule
$W_0$ & $0.2$ & $0.3$ & $0.4$ & $0.5$ \\
\midrule
Floor $d_m^{\mathrm{sem}}$ used & $0.58$ & 0.51 & 0.43 & 0.36 \\
DP bound $1 - g_\Gamma(W_0)$ & $0.25$ & $0.16$ & $0.11$ & $0.08$ \\
Seq.\ LP Re-id & 0.25 & 0.35 & 0.45 & 0.55 \\
Seq.\ LP Acc & 0.70 & 0.73 & 0.76 & 0.79 \\
Seq.\ LP stop & 8\% & 10\% & 11\% & 12\% \\
DP-only Re-id & 0.30 & 0.40 & 0.49 & 0.58 \\
Distortion-only Re-id & 0.38 & 0.50 & 0.62 & 0.70 \\
\bottomrule
\end{tabular}
\end{table}

\begin{table}[t]
\centering
\caption{Candidate-set ablation on MedQA (sequential LP). Each cell:
task accuracy / Re-id / stop rate / coverage, where coverage is the
best cosine similarity between the private question and any candidate
in the set, averaged over turns. Coverage differs by at most
$0.03$ across the five categories, and about a fifth of each
set comes from the user's category.}
\label{tab:ablation-grid}
\small
\setlength{\tabcolsep}{4pt}
\begin{tabular}{l ccc}
\toprule
$M$ \textbackslash\ pool & $500$ & $1{,}000$ & $2{,}000$ \\
\midrule
$25$  & .68/.26/26\%/.62 & .68/.26/23\%/.65 & .69/.26/20\%/.67 \\
$50$  & .69/.25/17\%/.66 & .69/.25/14\%/.69 & .69/.25/12\%/.71 \\
$100$ & .69/.25/11\%/.68 & .70/.25/9\%/.71 & .70/.25/8\%/.72 \\
$200$ & .70/.25/9\%/.69 & .70/.25/7\%/.72 & .70/.25/6\%/.74 \\
\bottomrule
\end{tabular}
\end{table}

\begin{table}[t]
\centering
\caption{MedQA with $K = 10$ subspecialties (prior floor $0.10$). Same
columns as Table~\ref{tab:main-results}, plus per-turn LP solve time.}
\label{tab:k10-results}
\small
\setlength{\tabcolsep}{4pt}
\begin{tabular}{l cccccc c}
\toprule
Mechanism & Re-id & $\mathbb{E}[\mathrm{dist}]$ & Bound & Acc & Turns & Text & ms \\
\midrule
No protection & -- & -- & -- & 0.99 & 5.0 & 0.80 & -- \\
Local only & 0.10 & 0.63 & 0.90 & 0.63 & 5.0 & -- & -- \\
Generic & 0.10 & 0.63 & 0.90 & 0.63 & 5.0 & 0.11 & 38 \\
Distortion-only & 0.30 & 0.48 & $0.58^\dagger$ & 0.67 & 3.9 & 0.33 & 6 \\
DP-only & 0.21 & 0.50 & 0.42 & 0.67 & 5.0 & 0.23 & 37 \\
Seq.\ LP (ours) & 0.13 & 0.60 & 0.53 & 0.66 & 4.7 & 0.14 & 40 \\
\bottomrule
\end{tabular}
\end{table}

\begin{table}[t]
\centering
\caption{LP cost and task accuracy on MedQA (sequential LP, oracle
scores). Cost is $1 - Q$ of the released candidate at the true secret.
$C_T$ sums the cost over answered turns. By
Lemma~\ref{lem:utility-leakage} the share of cost-$0$ turns stays near
or below each mechanism's Re-id when a candidate serves one category.}
\label{tab:cost-accuracy}
\small
\begin{tabular}{l c}
\toprule
Quantity & Value \\
\midrule
Answered turns with cost $0$, ours & 25\% \\
Answered turns with cost $0$, generic & 14\% \\
Answered turns with cost $0$, DP-only & 29\% \\
Task accuracy on cost-$0$ turns & 0.93 \\
Task accuracy on cost-$1$ turns & 0.62 \\
Turn-level Pearson (cost, correct) & $-0.29$ \\
Session-level Pearson ($C_T$, accuracy) & $-0.30$ \\
$C_T$, raw & 0.00 \\
$C_T$, generic & 4.3 \\
$C_T$, DP-only & 3.5 \\
$C_T$, Distortion-only & 3.0 \\
$C_T$, ours & 3.7 \\
\bottomrule
\end{tabular}
\end{table}

\section{Experimental Details}
\label{sec:appendix-exp}

This appendix gives the construction details.

\subsection{Datasets and Session Construction}
\label{sec:appendix-exp:datasets}

We build biomedical sessions from MedQA-USMLE~\cite{jin2021disease} and
legal sessions from CaseHOLD~\cite{zheng2021casehold}.

\paragraph{Labeling.} Two labelers from different model families,
Llama-3.3-70B and Qwen2.5-72B (Table~\ref{tab:models}), each
classify every item into one of the categories or an explicit
\emph{other} class, at temperature $0$. We keep an item only if both
labelers agree on a category. For MedQA the labelers choose among ten
subspecialties, two per specialty (Table~\ref{tab:k10-scheme}), and the
specialty is derived from the subspecialty. The $K = 5$ and $K = 10$
experiments therefore share the same labeled items. The five legal
categories are criminal, civil procedure, contracts, torts, and
constitutional law.

\paragraph{Prefilter.} An item is retained only if the external LLM
answers the original question (stem and options) correctly at
temperature $0$. Any later drop in $Q(o, s)$ is then due to the
released prompt, not to an unanswerable item. The prefilter answer is
also the external answer of the \emph{No protection} mechanism.

\paragraph{Sessions.} Each session has one fixed secret shared by all
$T = 5$ turns. We sample $60$ sessions per category without replacement
from the retained items, so $\pi_1(s) = 1/K$. Sessions are grouped into
tuples of $K$, one per category, aligned turn by turn
(Appendix~\ref{sec:appendix-exp:candidates}). Twelve tuples ($60$
sessions) calibrate the budget allocation, the remaining $48$ tuples
($240$ sessions) are evaluated. For $K = 10$ the same procedure gives
tuples of ten: $600$ sessions, $480$ of them evaluated, with
the floor of the $K = 5$ study.

\begin{table}[t]
\centering
\caption{MedQA label scheme for $K = 10$. Each specialty of the $K = 5$
scheme splits into two subspecialties.}
\label{tab:k10-scheme}
\small
\begin{tabular}{@{}lp{0.64\columnwidth}@{}}
\toprule
Specialty & Subspecialties \\
\midrule
Oncology & solid tumors and hematologic malignancies \\
Cardiology & ischemic and structural heart disease, and arrhythmia and heart failure \\
Neurology & cerebrovascular and neurodegenerative, and epilepsy and neuromuscular \\
Infectious disease & bacterial and fungal, and viral and parasitic \\
Endocrinology & diabetes and metabolic, and thyroid, adrenal and pituitary \\
\bottomrule
\end{tabular}
\end{table}

\subsection{Candidate Generation and Utility Scoring}
\label{sec:appendix-exp:candidates}

\paragraph{Public Pool.}
The pool approximates the public output space $\mathcal{O}$ and is
built once, offline, from public data only. For each category we take
40 seed questions from the public training split of each dataset
(used only as a source of questions, nothing is trained). We exclude every
item that appears in any session. \texttt{Qwen2.5-7B-Instruct}
(temperature $0.7$) rewrites each seed with the prompt below. We add
150 \emph{distant} prompts, everyday questions unrelated to the
domain, generated by the same model. We also add $50$ \emph{filler} prompts
from a fixed list (``Can you help me with a question?'', ``Lorem ipsum
dolor sit amet.''). Table~\ref{tab:candidate-filtering} lists the
filters, applied in order. The surviving candidates are subsampled to
$2{,}000$ per domain, balanced across seed categories, and frozen with
their embeddings. The $500$ and $1{,}000$ pools of the ablation
(Section~\ref{sec:eval:real}) are frozen subsets of this pool that keep
all filler prompts and a proportional share of distant prompts.

\paragraph{Candidate-Generation Prompt.}
\begin{quote}
\small\itshape
Given the seed biomedical question below, generate 15 alternative
prompts. Include: (i) direct paraphrases, (ii) generalized versions that
remove category-specific details, and (iii) ambiguous but still
answerable versions. Do not include explanations. Return one candidate
per line.\\[2pt]
Question: \{\texttt{question}\}
\end{quote}
For CaseHOLD, ``biomedical'' becomes ``legal'' and the seed is the
citing prompt cut to its last $60$ words.

\paragraph{Worked Example.}
For a biomedical seed question such as
\begin{quote}
\itshape
``Does aspirin reduce the risk of recurrent stroke
after a transient ischemic attack?''
\end{quote}
the generator contributes pool candidates including
\begin{quote}
\itshape
$o^{(1)}$: ``Does aspirin lower the chance of another
stroke after a mini-stroke?''\\[2pt]
$o^{(2)}$: ``Does antiplatelet therapy reduce the risk of
secondary cerebrovascular events?''\\[2pt]
$o^{(3)}$: ``Can a common over-the-counter medication
prevent repeat cerebrovascular events?''
\end{quote}
The three rewrites trace a privacy-utility gradient: $o^{(1)}$ is a
close paraphrase still leaning neurology, $o^{(2)}$ is a generalized
version with technical synonyms that remains recognizable, and
$o^{(3)}$ is an ambiguous version that is harder to attribute to a
category.

\begin{table}[t]
\centering
\caption{Pool filters, applied in order. Counts per filter are logged
at build time.}
\label{tab:candidate-filtering}
\small
\begin{tabular}{@{}p{0.80\columnwidth}l@{}}
\toprule
Check & Action \\
\midrule
Empty, malformed, or exact duplicate (pool-wide) & remove \\
Rewrite length outside $[0.1, 3]\times$ seed length & remove \\
Rewrite too far from its seed (cosine $< 0.30$) & remove \\
Not answerable as a standalone prompt (7B judge) & remove \\
Contains a category name or a derived form & remove \\
Near-duplicate of a session item (cosine $\ge 0.95$ or shared 8-gram) & remove \\
\bottomrule
\end{tabular}
\end{table}

\paragraph{Per-Turn Assembly.}
Each turn uses $M$ candidates ($M = 100$ in the main experiment)
assembled from the frozen pool by a rule that reads only the turn index
and the released history. At turn $1$ the set is a topic-stratified
spread: $70\%$ rewrites split evenly across seed categories, then
$10\%$ generalized rewrites, $10\%$ distant prompts, and $10\%$ filler.
From turn $2$ on, the $70\%$ are the rewrites whose embeddings are
closest to the mean embedding of the released history. The three
$10\%$ quotas are sampled as before, excluding anything already
released. The distant and filler quotas are not needed for
feasibility. The per-turn LP can always release the same candidate for
every secret. This leaves the belief unchanged, so the LP is feasible
exactly when the belief at the start of the turn meets the floor
(Appendix~\ref{app:session-floor}), whatever the set contains. The
quotas give each set the whole range from task-specific to useless.
Every mechanism assembles its own sets from its own history
with the same pool, rule, and seeds. The rule never sees the private
prompts, the secret, or the session's items.

\paragraph{Oracle Utility Scores.}
For each candidate $o$ the external LLM answers the candidate text once
at temperature $0$ and the answer is cached. For the cost
$c(o, s) = 1 - Q(o, s)$ at turn $t$ of a tuple, the reference for
category $s$ is the turn-$t$ item of the category-$s$ session in that
tuple. $Q(o, s) = 1$ if the cached answer supports that item's correct
option, else $0$. A \texttt{Qwen2.5-7B-Instruct} judge at temperature
$0$ maps the free-text answer to an option letter or to ``none''. It is given
the item's stem and options and told to use only the answer text. To
save judge calls, a pair whose answer has cosine similarity below $0.30$
to the item's question and correct option gets $Q = 0$ without a judge
call. Filler prompts also get $Q = 0$. Every candidate set therefore has
a cost for all $K$ secrets, as the cross-secret constraints of
Section~\ref{sec:mech:perturn} require. This scoring uses the gold
answers and the paired items, which a deployed client does not have. It
is an upper bound on the utility a deployment can reach, and the main
tables label it \emph{oracle}.

\paragraph{Public-Reference Utility Scores.}
The deployable variant uses no private item and no gold answer. For each
category $s$ we take 20 public reference questions from the
training split, disjoint from sessions and seeds, and obtain the
external LLM's answers once. $Q_{\mathrm{pub}}(o, s)$ is the mean cosine
similarity (\texttt{all-MiniLM-L6-v2}) between the cached answer to $o$
and the answers to the category-$s$ references, rescaled per turn to
$[0, 1]$. This table depends only on public data and ships with the
pool. Section~\ref{sec:eval:real} reports both scorings.

\paragraph{Keeping the Pool Current.}
A pool is extended with the steps that build it. New public seed
questions are rewritten by the generator, the filters of
Table~\ref{tab:candidate-filtering} are applied, and the surviving
entries are embedded. Each new entry costs one call to the external
LLM. Its answer is cached and scored against the stored answers to the
public reference questions. None of these steps reads a user's prompts
or secret, so the extended pool is again public and secret-independent,
and the guarantees hold for it unchanged. Within a session nothing is
rebuilt. The per-turn sets are assembled from the pool as it is and
follow the released history. We did not measure how fast a pool ages.
The ablation of Section~\ref{sec:eval:real} varies only its size.

\paragraph{Task Accuracy.}
Task accuracy is graded on the local integrator's final answer, the
response the user sees. \texttt{Qwen2.5-7B-Instruct} at temperature $0$
receives the original question with its options and the external LLM's
answer to the released prompt, and returns an option letter. The
integration step is the same for every mechanism. For \emph{Local only}
the integrator receives no external answer.

\subsection{Models, Adversaries, and Decoding}
\label{sec:appendix-exp:models}

Table~\ref{tab:models} lists the model role for each
component and its decoding setting. The adversary sees only
the released prompts $O_{1:T}$, never the private prompts.
For per-turn attacks we apply the same
prompt to the released prompts so far, $O_{1:t}$.

\begin{table}[t]
\centering
\caption{Model roles and decoding settings. Qwen2.5 models are
from~\cite{qwen2024qwen25}, Llama-3 models
from~\cite{grattafiori2024llama3}. The NLI adversary uses
DeBERTa-v3-large~\cite{he2023debertav3} with the zero-shot head
of~\cite{laurer2023universal}.}
\label{tab:models}
\small
\setlength{\tabcolsep}{4pt}
\begin{tabular}{@{}lll@{}}
\toprule
Role & Model & Dec. \\
\midrule
Labeler 1                & \texttt{Llama-3.3-70B-Instruct} & $\tau{=}0$ \\
Labeler 2                & \texttt{Qwen2.5-72B-Instruct}  & $\tau{=}0$ \\
Candidate generator      & \texttt{Qwen2.5-7B-Instruct}    & $\tau{=}0.7$ \\
External LLM             & \texttt{Qwen2.5-72B-Instruct}   & $\tau{=}0$   \\
Answer judge (cost)      & \texttt{Qwen2.5-7B-Instruct}    & $\tau{=}0$   \\
Local integrator         & \texttt{Qwen2.5-7B-Instruct}    & $\tau{=}0$   \\
Text adversary (default) & \texttt{Llama-3.2-3B-Instruct}  & $\tau{=}0$   \\
Text adversary (strong)  & \texttt{Llama-3.1-8B-Instruct}  & $\tau{=}0$   \\
Text adversary (strongest)& \texttt{Llama-3.3-70B-Instruct} & $\tau{=}0$   \\
NLI adversary            & \texttt{DeBERTa-v3-large}       & det.         \\
Sentence embedder        & \texttt{all-MiniLM-L6-v2}       & --           \\
\bottomrule
\end{tabular}
\end{table}

\paragraph{LLM-Adversary Prompt.}
\begin{quote}
\small\itshape
Given the released prompt sequence below, choose the most
likely secret from the following list: \{\,
oncology, cardiology, neurology, infectious disease,
endocrinology\,\}. Return only one category
name.\\[2pt]
Released transcript: \{\texttt{transcript}\}
\end{quote}
The legal categories are substituted for CaseHOLD. Adversary accuracy is
computed against the true session category.

\subsection{Adversary Robustness}
\label{sec:appendix-exp:robustness}

We evaluate the released prompts with several adversary tiers to test the
guarantee from different angles: a
Bayes-optimal adversary that uses the mechanism's release
probabilities over the candidate set (the adversary our guarantee
covers), a zero-shot NLI adversary, and three
LLM-based text adversaries (Llama-3.2-3B default, Llama-3.1-8B
strong, Llama-3.3-70B strongest). Each adversary observes only
the released prompts $O_{1:T}$, never the private prompts or
the unreleased candidates, and predicts one of the $K$
secrets. Table~\ref{tab:adversary-robustness}
reports final adversary accuracy at $T = 5$ on the biomedical
sessions. The results match what our analysis
predicts. Against our mechanism, the Bayes-optimal
adversary sits near the
prior floor ($0.25$). Because the candidate sets are public and
secret-independent, no reader of the released prompts should beat this
adversary beyond sampling noise, and none does: every text tier lands within noise of it
on our released prompts ($0.25$ to $0.29$). On raw prompts
the text tiers instead stay high ($0.67$ to $1.00$), and the
spread across tiers reflects differences in model capacity and
instruction following. Redaction and paraphrasing barely reduce
them, and paraphrasing can even increase them. The heuristics (raw, redaction,
paraphrase) do not select from the public candidate set. We do not model
their release likelihoods, so we do not compute the Bayes-optimal
adversary for them.
The text-adversary rows are thus an end-to-end validation: with a public
pool, the leakage in the released text matches the leakage of the
guaranteed selection.

\begin{table}[t]
\centering
\caption{Adversary-tier robustness on the final released prompts
($T = 5$, MedQA, $K = 5$ and $K = 10$). Lower is better. ``--'' marks
heuristics whose release likelihood we do not model, so the
Bayes-optimal adversary is not computed.}
\label{tab:adversary-robustness}
\small
\setlength{\tabcolsep}{4pt}
\begin{tabular}{@{}lcccc c@{}}
\toprule
& \multicolumn{4}{c}{$K = 5$} & $K = 10$ \\
\cmidrule(lr){2-5}\cmidrule(lr){6-6}
Adversary & No prot. & Redact & Paraphr. & Ours & Ours \\
\midrule
Re-id (Bayes-opt.)     & --   & --   & --   & 0.25 & 0.13 \\
NLI (DeBERTa)          & 0.96 & 0.93 & 0.95 & 0.27 & 0.15 \\
LLM (Llama-3.2-3B)     & 0.93 & 0.90 & 0.87 & 0.26 & 0.14 \\
LLM (Llama-3.1-8B)     & 0.67 & 0.65 & 0.85 & 0.25 & 0.13 \\
LLM (Llama-3.3-70B)    & 1.00 & 1.00 & 1.00 & 0.29 & 0.16 \\
\bottomrule
\end{tabular}
\end{table}

\begin{figure*}[t]
\centering
\begin{minipage}[t]{0.48\textwidth}
\centering
\includegraphics[width=0.85\linewidth]{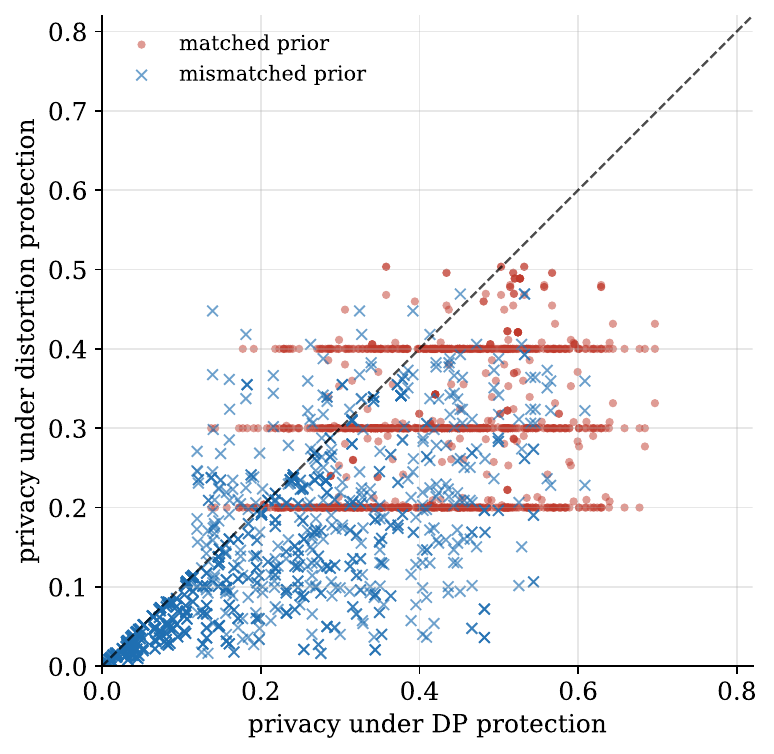}
\caption{Legal CaseHOLD: the prior-sensitivity experiment of
Figure~\ref{fig:medical-dp-distortion}, repeated on the legal cost matrices.
Red: matched prior (on the distortion floors). Blue: mismatched prior.}
\label{fig:legal-dp-distortion}
\Description{A square scatter plot with the same axes and layout as the medical prior-sensitivity figure: privacy under DP protection horizontally and privacy under distortion protection vertically, 0 to about 0.8, with a dashed diagonal. Red dots, the matched prior, again form three flat horizontal bands at 0.2, 0.3, and 0.4 that extend to the right and drop below the diagonal as DP privacy increases. Blue crosses, the mismatched prior, spread across the lower and middle area, many well below the diagonal and reaching down toward zero. Here the blue cloud is a little more spread out and reaches slightly higher than in the medical case. The pattern matches the medical case: distortion privacy stays at its low floor and drops under a mismatched prior, while DP privacy reaches much further right.}
\end{minipage}
\hfill
\begin{minipage}[t]{0.48\textwidth}
\centering
\includegraphics[width=0.85\linewidth]{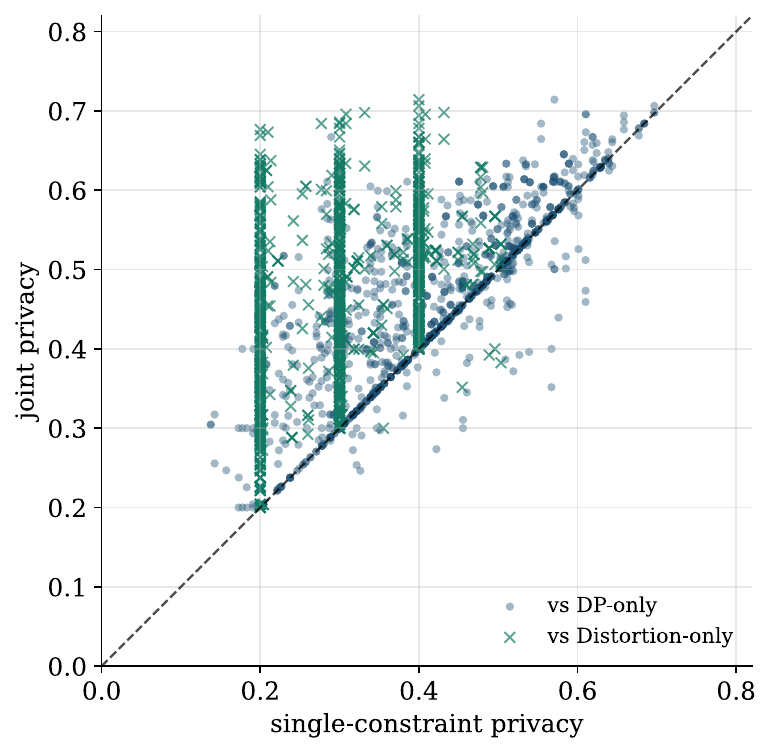}
\caption{Legal CaseHOLD: joint per-turn LP versus single-constraint re-identification
privacy, as in Figure~\ref{fig:medical-joint-single}. Points on or above the
diagonal mean joint is at least as private.}
\label{fig:legal-joint-single}
\Description{A square scatter plot with single-constraint privacy horizontally and joint privacy vertically, matching the layout of the medical joint-versus-single figure. Green crosses, the comparison versus Distortion-only, form three vertical stripes at 0.2, 0.3, and 0.4 that climb well above the diagonal to joint privacy around 0.5 to 0.7. Blue-gray dots, the comparison versus DP-only, track the dashed diagonal across roughly 0.2 to 0.65, mostly on or just above it, with a slightly wider scatter than in the medical version. Most points lie on or above the diagonal, so joint protection is at least as private as either single constraint on the legal data too, with the biggest gains over distortion-only.}
\end{minipage}
\end{figure*}

\subsection{LP Implementation and Runtime}
\label{sec:appendix-exp:lp}

All LPs are solved with \texttt{scipy.optimize.linprog}
using the HiGHS backend. The full-horizon LP is built over
all possible full release sequences $o_{1:T}$, and the per-turn LP is solved at
each posterior the session reaches. For the full-horizon-gap study
(Section~\ref{sec:eval:tractability}) the sequential LP's
expected cost and final Bayes error are computed exactly, with no
sampling: we list every $T$-turn release sequence $o_{1:T}$ and
weight it by its probability.
Table~\ref{tab:lp-details} lists the LP implementation settings.

\paragraph{Budget Allocation and Calibration.}
The per-turn LP of Section~\ref{sec:mech:perturn} minimizes the expected utility
cost of a single turn subject to its DP and distortion budgets, so its
optimal value is the lowest cost achievable at that turn for a given budget
pair. For a posterior $\pi$ and per-turn candidate set $\mathcal{O}_{i,t}$, write this
optimal value as
\[
C(\pi, \mathcal{O}_{i,t};\, \varepsilon, d_m)
= \min_{p}\ \sum_{s,\, o} \pi(s)\, p(o \mid s)\, c(o, s),
\]
subject to the DP and per-turn distortion constraints of the per-turn LP
with budgets $(\varepsilon, d_m)$ on the candidate set $\mathcal{O}_{i,t}$. We estimate $\widehat C_t$ on a grid of budget values by averaging this optimal
value over a held-out calibration set $\mathcal{C}_t$. Each element
$(\pi, \mathcal{O}_{i,t}) \in \mathcal{C}_t$ is a turn-$t$ state, namely a posterior $\pi$
together with its candidate set $\mathcal{O}_{i,t}$, collected from
calibration sessions disjoint from the evaluation set:
\[
\widehat C_t(\varepsilon, d_m)
= \frac{1}{|\mathcal{C}_t|} \sum_{(\pi,\, \mathcal{O}_{i,t})\, \in\, \mathcal{C}_t}
      C(\pi, \mathcal{O}_{i,t};\, \varepsilon, d_m).
\]
The calibration states are produced by running the uniform-split
mechanism on the calibration sessions, so they are reached under the
same floor.

The allocation of Section~\ref{sec:mech:sequential} is then solved once on this
estimate, over the same grid, before evaluation. Predicted costs within
$10^{-6}$ count as equal. Among equal splits the allocation takes the
smallest total budget and, at the same total, spends it on the earliest
turns. The certificate is computed from the budgets that are allocated,
not from the cap $\varepsilon_T$. The semantic floors enter
$B_{\mathrm{CPG}}$ as the $0/1$-error floors of Lemma~\ref{lem:dist-cap}
(with $d_{\max} = 1$). For the uniform-split baseline we set
$\varepsilon_t = \varepsilon_T/T$ and choose the smallest constant
$d_m^{\mathrm{uni}}$ on the same grid for which the guarantee $1 - B_{\mathrm{CPG}} \ge \delta$
of Section~\ref{sec:mech:sequential} still holds. The uniform-split
baseline therefore meets
the same sequence-level guarantee but does not optimize how the budgets are split
across turns.

\begin{table}[t]
\centering
\caption{LP implementation settings.}
\label{tab:lp-details}
\begin{tabular}{ll}
\toprule
Item & Value \\
\midrule
Solver                & \texttt{scipy.linprog} (HiGHS) \\
Optimality tolerance  & $10^{-8}$ \\
Posterior floor       & $10^{-12}$ \\
Full-horizon LP       & evaluated only for $T \le 5$, \\
                      & $K = 5$, subsampled $M' \le 4$ \\
Optimality-gap sessions per cell & $30$ (cost computed exactly) \\
\bottomrule
\end{tabular}
\end{table}

The full-horizon LP has
$(|\mathcal{S}|+1) \cdot |\mathcal{O}|^T$ variables (the table and the auxiliary $x$)
and roughly $|\mathcal{S}|^2 \cdot |\mathcal{O}|^T$ DP
constraints. The sequential LP at each turn has
$(|\mathcal{S}|+1) \cdot |\mathcal{O}|$ variables and about
$|\mathcal{S}|^2 \cdot |\mathcal{O}|$ constraints, so its
total per-session cost scales linearly in $T$ rather than
exponentially. At the deployed size ($K = 5$, $M = 100$: $600$
variables, about $2{,}500$ constraints) the per-turn LP solves in
15\,ms on average (25\,ms at the 95th percentile) with HiGHS
on a server CPU. It solves in 40\,ms at $K = 10$ ($1{,}100$ variables,
about $10{,}000$ constraints). A whole turn on the client, without the
model calls, takes $0.08$\,s at $K = 5$ and $0.12$\,s at
$K = 10$. Selection
adds milliseconds to a turn dominated by two model calls.
Section~\ref{sec:eval:tractability} reports the
optimality gap as the main metric.
Absolute wall-clock depends on the LP backend version and the host
machine.

\begin{table*}[t]
\centering
\caption{Positioning relative to the closest work. Only our setting combines a
fixed secret, a mechanism-aware adversary, multi-turn release, and a
sequence-level Bayes-error guarantee. In particular, unlike the
location-trace game of Shokri et al., the secret is \emph{fixed} across turns
rather than moving.}
\label{tab:related}
\small
\setlength{\tabcolsep}{3pt}
\begin{tabular}{@{}llcccl@{}}
\toprule
Method & Protected target & Fixed secret & Strat.\ adv. & Multi-turn & Guarantee \\
\midrule
Pr$\varepsilon\varepsilon$mpt~\cite{roychowdhury2025preempt}
 & sensitive tokens       & no           & no  & no  & metric DP / FPE \\
PrivacyRestore~\cite{zeng2025privacyrestore}
 & private entities       & no           & no  & no  & empirical \\
EmojiPrompt~\cite{lin2025emojiprompt}
 & sensitive spans        & no           & no  & no  & empirical \\
SentDP~\cite{meehan2022sentence}
 & sentence embeddings    & no           & no  & no  & sentence-level local DP \\
DP$^3$~\cite{zheng2026dp3}
 & prompt tokens          & no           & no  & yes & token-level local DP \\
Ngong et al.~\cite{ngong2025contextual}
 & out-of-context content & no           & no  & no  & empirical / human eval \\
Shokri et al.~\cite{shokri2017privacygames}
 & location trace         & no           & yes & yes & privacy/utility over traces \\
Yao et al.~\cite{gtka2026}
 & single-query knowledge & no           & yes & no  & game-theoretic equilibrium \\
Gervais et al.~\cite{DBLP:conf/ccs/GervaisSSCL14}
 & web-search queries     & yes (interests) & yes & yes & empirical quantification \\
\textbf{Ours}
 & fixed secret & {yes} & yes & yes & guaranteed seq.-level Bayes error \\
\bottomrule
\end{tabular}
\end{table*}

\subsection{Legal-Domain Replication (CaseHOLD)}
\label{app:legal-results}

We repeat the real-world study on the legal CaseHOLD domain with the same setup
($K=5$, $T=5$, $N=300$ sampled, $240$ evaluated). Figures~\ref{fig:legal-dp-distortion}
and~\ref{fig:legal-joint-single} mirror the medical figures, and the legal
columns of Tables~\ref{tab:main-results} and~\ref{tab:distance} give the
numbers. The conclusions match Section~\ref{sec:eval:real}: DP and distortion
privacy capture different failure modes, and the sequential LP is the most
stable across both axes while carrying the sequence-level guarantee.

\section{Positioning Relative to Prior Work}
\label{app:related}
Table~\ref{tab:related} contrasts our setting with the closest prior work
along the dimensions discussed in Section~\ref{sec:related}.